\pdfoutput=1
\PassOptionsToPackage{table}{xcolor}
\documentclass{aero}

\usepackage{longtable}
\usepackage{aas_macros}
\usepackage{xurl}
\usepackage{placeins}

\hypersetup{hidelinks}

\newcommand{\gammatarget}{\gamma}
\newcommand{\gammagate}{\gamma_{\mathrm{gate}}}

\newcommand{\Etot}{E_{\mathrm{tot}}}

\newcolumntype{L}[1]{>{\raggedright\arraybackslash}p{#1}}

\newlength{\figsingle}
\AtBeginDocument{\ifdim\columnwidth<\figsingle\setlength{\figsingle}{\columnwidth}\fi}

\DeclareRobustCommand{\stflown}{\tikz[baseline=-0.6ex]\fill (0,0) circle (0.75ex);}
\DeclareRobustCommand{\stbuilt}{\tikz[baseline=-0.6ex]{\draw[line width=0.6pt] (0,0) circle (0.7ex); \fill (0,-0.7ex) arc (-90:90:0.7ex) -- cycle;}}
\DeclareRobustCommand{\ststudy}{\tikz[baseline=-0.6ex]\draw[line width=0.6pt] (0,0) circle (0.7ex);}
\DeclareRobustCommand{\stconcept}{\tikz[baseline=-0.6ex]\draw[line width=0.6pt, black!45, dash pattern=on 1.1pt off 0.9pt] (0,0) circle (0.7ex);}

\makeatletter
\newcommand{\appendixnumbering}{%
  \renewcommand\thesection{\Alph{section}}%
  \renewcommand\p@section{Appendix~}%
  \renewcommand\p@subsection{Appendix~}%
  \renewcommand\p@subsubsection{Appendix~}%
  \@addtoreset{equation}{section}%
  \@addtoreset{figure}{section}%
  \@addtoreset{table}{section}%
  \renewcommand\theequation{\thesection\arabic{equation}}%
  \renewcommand\thefigure{\thesection\arabic{figure}}%
  \renewcommand\thetable{\thesection\arabic{table}}%
  \renewcommand\@seccntformat[1]{\csname appendix@cnt@##1\endcsname\csname the##1\endcsname\quad}%
  \def\appendix@cnt@section{Appendix~}%
}
\g@addto@macro\appendix{\appendixnumbering}
\makeatother

\ADsetup{
title    = {Sunlight as a service? Designing terminator constellations of solar reflectors for lighting and energy},
author   = {Miles Timpe$^{1,2}$ \cor{}},
address  = {
  1. Department of Evolutionary Biology and Environmental Studies, University of Zurich, Winterthurerstrasse 190,
     8057 Z{\"u}rich, Switzerland \sep
  2. Collegium Helveticum, Semper-Sternwarte (ETH/STW), Schmelzbergstrasse 25, 8006 Z{\"u}rich, Switzerland
},
email    = {miles.timpe@uzh.ch},
abstract = {
Orbital solar reflectors, or space mirrors, have been proposed to illuminate Earth's surface at night and provide energy for solar power and agriculture. To that end, Reflect Orbital plans a general-purpose constellation of 50{,}000 satellites with 54\,m reflectors to provide ``sunlight on demand''. This work assesses whether terminator constellations in low Earth orbit (500--2{,}000\,km) can provide steady illumination, 10\,lx for lighting or 100--1{,}000\,W\,m$^{-2}$ for energy, to targets in a latitude band for 1 or 2\,h after dusk and before dawn every night of the year. One 5--19\,km-wide spot of lighting needs 2{,}688--4{,}000 satellites for 1\,h. A second hour, only possible above 1{,}045\,km, adds 8--58\%. Serving local midnight requires at least 7{,}951--12{,}276\,km at minimum elevations of $45$--$60^\circ$, above sun-synchronous circular orbits. The median city by population, 255\,km$^2$, requires 2--16 spots and 7{,}232--59{,}568 satellites. Below 2{,}000\,km, overlap between neighboring spots subjects parts of cities to large fluctuations in illumination over tens of seconds. Energy requires 0.85--1.97 million satellites at 100\,W\,m$^{-2}$ and 8.5--19.7 million at 1{,}000\,W\,m$^{-2}$. Raising the minimum elevation from $45^\circ$ to $60^\circ$ multiplies the count by 1.7--3.2. Higher orbits and lower minimum elevations result in increased light pollution beyond the intended target. These results raise concerns about lighting cities and doubts about solar power and agriculture, where 50{,}000 reflectors would each need 220--340\,m for 100\,W\,m$^{-2}$ and 710--1{,}070\,m for 1{,}000.

},
keywords = {orbital solar reflector \sep space mirror \sep constellation design \sep sun-synchronous orbit \sep terminator orbit},
}

\begin{document}

\maketitle

\Nomenclature
\begingroup
\renewenvironment{table*}[1][]{}{}%
\let\tabular\longtable
\let\endtabular\endlongtable
\setlength{\LTpre}{0pt}%
\renewcommand{\caption}[2][]{{\raggedright\small #2\par}}%
\renewcommand{\label}[1]{}%
\begin{table*}[tbp]
\centering
\caption{Principal symbols. Values in lux use a luminous efficacy of 98\,lm\,W$^{-1}$ for reflected sunlight.}
\label{tab:nomenclature}
\footnotesize
\begin{tabular}{@{}lL{0.66\linewidth}l@{}}
\toprule
Symbol & Meaning & Unit \\
\midrule
\multicolumn{3}{@{}l}{\textit{Orbits and configuration}}\\*
$h$, $a$ & Orbital altitude; semi-major axis & km \\
$i$ & Inclination (sun-synchronous) & deg \\
$\Omega$, $\dot\Omega$, $\Delta\Omega$ & RAAN; its secular rate; its step between adjacent planes & deg, deg\,s$^{-1}$, deg \\
$\Delta\Omega_{1/2}$, $\Delta\Omega_{\min}$ & Half-width of the constellation in RAAN; floor on $\Delta\Omega$ ($1^\circ$) & deg \\
$\Delta\Omega^\star$ & $\Delta\Omega$ of one train at the robust revisit interval & deg \\
$R_\oplus$ & Earth's equatorial radius in WGS84 & km \\
$J_2$, $J_3$, $\omega_\oplus$ & Earth's zonal harmonics; its sidereal rotation rate & --, --, deg\,s$^{-1}$ \\
$GM_\oplus$ & Earth's gravitational parameter & km$^3$\,s$^{-2}$ \\
$\bar n$ & Mean motion, $(GM_\oplus/a^3)^{1/2}$ & deg\,s$^{-1}$ \\
$u$, $\dot u$ & Argument of latitude; its $J_2$ secular rate & deg, deg\,s$^{-1}$ \\
$\Delta u_0$ & Phase step between adjacent planes & deg \\
$N_{\mathrm{rev}}$, $N_{\mathrm{day}}$ & Revolutions and days in one RGT cycle & -- \\
$N_{\mathrm o}$ & Orbits per mean solar day, $\dot u/(\omega_\oplus-\dot\Omega)$ & -- \\
$T$, $P$, $S$, $C$ & Satellites ($T=PSC$), planes, slots per plane, satellites per cluster (1 or $K$) & -- \\
$\delta$ & Lead in argument of latitude of one satellite over another & deg \\
$\Lambda$, $\delta\Lambda$, $\Delta\Lambda$ & Track phase $u+N_{\mathrm o}\Omega$; its night-to-night shift at a target; target phase & deg \\
$G(\phi)$ & East--west gap between successive revolutions at latitude $\phi$ & km \\
$x_{\mathrm{nearest}}$ & East--west distance of a target from the nearest ground track & km \\
\midrule
\multicolumn{3}{@{}l}{\textit{Reflector, spot, and light}}\\*
$L$, $A_{\mathrm m}$, $\rho$ & Size of a reflector (the side of its square); its area; reflectivity & m, m$^2$, -- \\
$\psi$, $\theta_i$ & Sun--reflector--target angle; angle of incidence, $\psi/2$ & deg \\
$\hat{\mathbf s}$, $\hat{\mathbf t}$, $\hat{\mathbf n}$ & Unit vectors to the Sun and to the target; reflector normal & -- \\
$e$, $\Delta A$ & Reflector elevation; reflector azimuth minus Sun azimuth & deg \\
$d$, $\beta$ & Slant range from target to reflector; Earth-central angle between them & km, deg \\
$\alpha_\odot$, $S_\odot$, $r_\odot$ & Sun's angular diameter ($\approx0.533^\circ$); its irradiance at 1\,AU; its distance & deg, W\,m$^{-2}$, AU \\
$r(e)$, $A_{\mathrm{im}}$ & Image radius normal to the beam, $d\tan(\alpha_\odot/2)$; image area on the ground & km, km$^2$ \\
$r_z$, $R_{\mathrm s}$ & Zenith-spot radius $h\tan(\alpha_\odot/2)$; service-disk radius $0.95\,r_z$ & km \\
$\kappa_1$, $\kappa_2$ & Limb-darkening coefficients of the photopic band & -- \\
$I(\mu)/I(1)$, $\varrho$ & Limb-darkened radiance, $\mu=\sqrt{1-(\varrho/r)^2}$; distance from the aim point & --, km \\
$e_{\min}$, $\lambda$ & Lowest elevation at which a reflector serves; half-angle of its cone, $\beta(e_{\min})$ & deg \\
$\gammatarget$, $\gammagate$ & Solar elevation at the target; service gate ($0^\circ$) & deg \\
$t_{\mathrm s}$ & Service time per target and window, from or to the gate & h \\
$t_{\max}$ & Longest service that Earth's shadow allows on every night & h \\
$\chi(e)$ & Clear-sky transmissivity & -- \\
$E$, $\langle E\rangle$, $E_0$ & Irradiance of one reflector; its average at the aim point over the cone; required level & W\,m$^{-2}$ (lx) \\
$E_{\mathrm{aim}}$, $E_{\mathrm{aim},0}$ & Light at the aim point; its value that puts $E_0$ at the edge of the disk & W\,m$^{-2}$ \\
$D_{\mathrm{aim}}$ & Dynamic range at the aim point, $\max E_{\mathrm{aim}}/E_{\mathrm{aim},0}$ & -- \\
$n_{\mathrm{cone}}$ & Reflectors that must be in the cone at once & -- \\
$n_{\mathcal R}$ & Fewest reflectors in the cone with which energy holds the ripple limit & -- \\
$V$ & Apparent visual magnitude of a reflector & -- \\
\midrule
\multicolumn{3}{@{}l}{\textit{Ripple and hand-off}}\\*
$\Delta t$, $\Delta t^\star_{\mathcal R_0}$ ($\Delta t^\star$) & Revisit interval; largest $\Delta t$ with $\mathcal R\le\mathcal R_0$ (robust) & s \\
$\Etot$, $Q_1$ & Summed irradiance of a train; radiant exposure of one served pass & W\,m$^{-2}$, J\,m$^{-2}$ \\
$\hat E(f)$ & Fourier transform of the light $E(t)$ of one served pass at frequency $f$ & J\,m$^{-2}$ \\
$\mathcal R$, $\mathcal R_0$ & Ripple (Michelson contrast); ripple limit & -- \\
$E_\times$ & Level delivered by reflectors at the ripple-limited interval & W\,m$^{-2}$ (lx) \\
$D$, $n$ & Duration of a pass above $e_{\min}$; reflectors serving a spot at once & s, -- \\
$N_{\mathrm h}$ & Reflectors passing over a spot per hour of service & h$^{-1}$ \\
$\eta$ & Drift allowance, the largest rise of the light through the first hour & -- \\
$\xi$ & Threshold of an equal-light swap & -- \\
$N_{\mathrm{lit}}$ & Fewest lit reflectors above $e_{\min}$ that a spot sees at any instant & -- \\
\midrule
\multicolumn{3}{@{}l}{\textit{Targets and spots}}\\*
$\phi$, $\delta_\odot$ & Target latitude; declination of the Sun & deg \\
$\tau$; $H$, $H_0$ & Time since the gate; Sun's hour angle, at the gate & h; deg \\
$K$ & Number of spots at one target & -- \\
$K(A)$, $K_{\max}(h)$ & Spots that cover an area $A$; those of the design city at altitude $h$ & -- \\
$E_{\max}$, $E_{\min}$ & Irradiance at a point, maximum and minimum in time (or over the disk, $U_0$) & W\,m$^{-2}$ \\
$\mathcal R_{\mathrm{amb}}$, $E_{\mathrm{amb}}$ & Ripple against lighting left on; level of that lighting & --, W\,m$^{-2}$ \\
$U_0$, $\bar E$ & Uniformity $E_{\min}/\bar E$ over the service disk; mean, in time ($Q_1/\Delta t$) or over it & --, W\,m$^{-2}$ \\
\midrule
\multicolumn{3}{@{}l}{\textit{Sizing}}\\*
$T_1$, $T_K$ & Satellites for one spot per target; for the design city & -- \\
$A$, $w_{\mathrm s}$ & Area of a target; width of a strip of targets in their window & km$^2$, deg \\
$s$ & Share of the satellites in view (energy, closed form) & -- \\
$d_{\min}$ & Closest approach of two satellites over all time & km \\
$\Delta F$ & Phase of two satellites from their meeting at the planes' crossing (Eq.~\eqref{eq:closest-approach}) & deg \\
\bottomrule
\end{tabular}
\end{table*}

\endgroup
\setcounter{table}{0}

\section{Introduction}
\label{sec:introduction}

Space-based solar reflectors, often called space mirrors, have been proposed for a wide range of applications, including to light cities and industrial sites at night \cite{Oberth1923, Oberth1929, ehricke1979spacelight, canadyallen1982solarreflectors}, for emergency and disaster-relief lighting \cite{Billman1977energyEcon, Lior2013spacemirrorsustainability, ReflectOrbitalWebsite}, to extend the generating hours of solar power plants \cite{ehricke1977powersoletta, Billman1977energyEcon, Fraas2012osrEnergy, Fraas2013osrEnergy, Celik2022EnhancingSolarPower, Viale2023referenceArchtictureSBSP}, for agriculture \cite{Billman1977energyEcon, ehricke1979spacelight, ehricke1981weathermanipulation, Lior2013spacemirrorsustainability}, and to display advertisements in the night sky \cite{Biktimirov2022spaceadsdesign, Biktimirov2022spaceadsecon}. The idea of reflecting additional sunlight from orbit is more than a century old, first appearing in 1923--1929 with Hermann Oberth's 100--300\,km-wide mirrors \cite{Oberth1923, Oberth1929}. NASA studied reflectors hundreds of meters to tens of kilometers across in high orbits from the 1960s to the 1980s \cite{Nelson1967ReflectingSatellite, GoodyearABLE1966, Buckingham1968OrbitingReflectors, Billman1977energyEcon, canadyallen1982solarreflectors} and Krafft Ehricke proposed fleets of reflectors in sun-synchronous orbits for cities, solar power plants, and crops \cite{ehricke1977powersoletta, ehricke1979spacelight}. The first reflector to fly and illuminate Earth's surface from orbit, Russia's 20\,m Znamya-2, swept a spot 4--5\,km wide across Western Europe in 1993 \cite{Melnikov2020Znamya, mcdowell1993jsr143}, and alongside its tests the Keldysh Research Center and RSC Energia designed a system to light polar cities \cite{Starovoytov2017IlluminationProblems, Starovoytov2018SpaceIllumination}. Reflectors have since shrunk from kilometers to tens of meters \cite{Fraas2012osrEnergy, Celik2022EnhancingSolarPower, Viale2023referenceArchtictureSBSP, Gordon2025Swarms}, and the number proposed for constellations has grown to tens of thousands (\ref{app:reflector-systems}).

More recently, the U.S.-based company Reflect Orbital has announced plans for a general-purpose constellation capable of providing ``sunlight on demand'' from low Earth orbit (LEO) \cite{ReflectOrbitalWebsite}. In July 2026, the U.S. Federal Communications Commission (FCC) granted Reflect Orbital a license to fly a first demonstration satellite with a flat reflector of 18\,m $\times$ 18\,m at 600--650\,km \cite{fcc2026earendil}. The company plans to follow it with a constellation of 50{,}000 reflectors by 2035, each reported to measure 54\,m $\times$ 54\,m \cite{ReflectOrbitalWebsite, kocifaj2026atmospheric, ocallaghan2026mittr}. By 2035, it promises lighting at 100\,lx at all hours and, for solar farms, variously offers 300\,W\,m$^{-2}$ for 3\,h, which it expects to raise their capacity factor by 20\%, and up to 500\,W\,m$^{-2}$ for up to 5\,h, and it states that its technology has the capacity to ``more than triple global solar output'' \cite{ReflectOrbitalWebsite}. Reflect Orbital has not released a design or study of the constellation that would support these figures, so neither its claims nor the effects of its service can yet be assessed. Such an assessment is needed soon, since the service would add light at night just as the practice of outdoor lighting is moving to reduce it \cite{darksky2020principles, cms2024lightpollution, iucn2025res046}. Artificial light at night alters the physiology and behavior of wildlife \cite{sanders2021alanmeta, owens2020insectdeclines} and the circadian rhythm and sleep of humans \cite{zielinska2023nighttime}, and the ecological risks of orbital reflectors in particular have been raised \cite{zhu2026osrEcologicalHarm}. Both questions turn on the design of the full constellation, that is, on how many satellites a service needs, in which orbits, and how much ground they light.

The proposed applications of solar reflectors fall into two classes by how much light they require. I refer to the magnitude of light that a service must provide on the ground as its level, $E_0$. Lighting, of cities, industrial sites, events, and emergencies, is judged by the human eye, so its level is a horizontal illuminance, which weights the light by the eye's sensitivity and is measured in lux. In this work, it is taken to be of the order of 10\,lx, the average that road-lighting standards ask of residential streets and pedestrian areas \cite{en13201-2}. Work sites ask for up to about 200\,lx \cite{en12464-2-2024, nchrp498}, but only over the task, from lamps aimed at it. The reflectors above a target light a whole spot, kilometers across, and cannot single out a task within it, and outdoor-lighting guidance asks for the lowest level that serves the task \cite{darksky2020principles}, so for a city the level of the standards is a target as well as a minimum. Energy, for solar power and agriculture, feeds solar modules and crops, so its level is a horizontal irradiance, the power per unit area of all the light whatever its wavelength, in W\,m$^{-2}$. Its minimum plausible level is of the order of 100\,W\,m$^{-2}$, about a tenth of full sunlight at the ground and the lowest irradiance at which solar modules are rated \cite{iec61853-1}. A general-purpose constellation such as Reflect Orbital's would offer both \cite{ReflectOrbitalWebsite, reflectorbital2025fcc}, in the hours after dusk and before dawn, when a target is dark but a reflector above it is still sunlit. The two services differ in what makes the light acceptable. Lighting must hold its level over all the ground it serves, and the slow rise and fall of its light as reflectors pass overhead, its ripple, must stay small. Energy need only maintain a mean level, from so many reflectors at once that their number alone keeps the light steady. To offer ``sunlight as a service'', a constellation must meet these conditions at the least favorable target of its latitude band on the least favorable night of the year.

To date, most design work has concerned the reflector spacecraft and the economics of deployment \cite{canadyallen1982solarreflectors, Lior2013spacemirrorsustainability, Celik2022EnhancingSolarPower, Oderinwale2022RPG, Oderinwale2022AppliedEnergy}. Recent architectures, mostly for solar power, use circular sun-synchronous orbits near the day--night terminator, often on repeat ground tracks \cite{Fraas2013osrEnergy, Bailet2022osrs, Viale2023referenceArchtictureSBSP, Salazar2026polarEquitorialOrbits}, and \c{C}elik and McInnes phase the planes of such a constellation so that successive planes repeat the same pass over a target \cite{celik2024sbsp}, a phasing that this work adopts. Models exist for the energy reflected by one mirror \cite{Celik2021AnalyticalModel, Celik2023generic3Dmodel}, the effect of pointing errors \cite{Moore2024pointingErrors}, and the sky brightness from a single beam \cite{sidick2025beambrightness, kocifaj2026atmospheric}. Where earlier studies count reflectors, they count them for named sites. The Keldysh and Energia design was sized for towns near $70^\circ$\,N, with 10 of its 100 reflectors over a town at any time \cite{Sizentsev2017SubpolarSafety}, and Oderinwale and McInnes sized 30 reflectors with 1\,km diameters for one solar farm in India \cite{Oderinwale2022AppliedEnergy}. Each of these lights its target with one spot. Russia's Space Regatta Consortium designed a global lighting system in 1993, with 24 to 60 film reflectors 200--600\,m across in each of five planes, but its published description derives neither the spacing of the planes nor how the reflectors are assigned to targets \cite{spaceregattaSKO}. Where \c{C}elik and McInnes serve several solar farms, a reflector whose passes over two nearby farms overlap is counted for both, and the overlap is removed afterward \cite{celik2024sbsp}. To my knowledge, no study has asked how the light of many passing reflectors is distributed over a target larger than one spot, where neighboring spots may overlap and draw on the same reflectors, or how much that light may rise and fall as the reflectors pass. Nor has any study sized a general-purpose constellation that serves many targets, some of them larger than one spot, under these conditions of service.

In this work, I quantify how few satellites a terminator constellation of flat 54\,m reflectors, the size reported for Reflect Orbital's constellation, needs to serve a target for $t_{\mathrm s}=1$ or 2\,h at dusk and at dawn on every night of the year. A terminator constellation consists of sun-synchronous planes grouped in right ascension of the ascending node (RAAN) about the day--night terminator. I count the satellites at three scales. The first is the number that must be in view of a target at any given instant to hold its level. The second is one train, which serves one target from a single ground track. A train is the satellites in the same position of every plane, so they pass over the target in turn. The third is the general constellation, which serves any target of a latitude band. Trains are a relevant component of the design because a large constellation will take years to deploy and, until it has reached sufficient size, the first services would most likely come from trains optimized for specific targets or sets of targets, likely using repeat ground track (RGT) orbits for predictable service. Unlike earlier designs, the general constellation also serves targets larger than one spot. Typical large cities require several spots to cover them, and spots close enough to draw on the same reflectors compete for them, so the constellation must share its satellites among the spots. I address this distribution of the light and its ripple directly. The light at a point is the sum of every reflector that reaches it, and the level and the ripple limit are checked on that sum, within each spot and, for a city, where its spots overlap. I size the general constellation for one spot and for the several spots of a city, with Seattle as the example. I then ask how the count depends on the level, the altitude, the minimum elevation at which a reflector may serve, the length of the window, the ripple limit, and the number of spots per target. The altitude ranges from 500\,km, where drag sets a floor, to 2{,}000\,km, the top of LEO. Last, I size one constellation that serves both lighting and energy.

Cloud cover is the one condition of a service that a constellation cannot control. Earlier studies have assumed a clear sky \cite{Celik2023generic3Dmodel, celik2024sbsp, kocifaj2026atmospheric}, chosen their sites by the weather \cite{Lior2013spacemirrorsustainability, Fraas2012osrEnergy}, or reduced the service by a factor for cloud \cite{Buckingham1968OrbitingReflectors, canadyallen1982solarreflectors, Starovoytov2017IlluminationProblems}. A factor gives the mean light over many nights, but on any one night a target is either clear or not, so I size every constellation for a clear sky and let the cloud over a target in each window decide whether that window is served. Cloud then sets how often a target is served, not how many satellites the constellation needs, as Seattle shows (Section~\ref{sec:results-cities}). Cloud still passes part of the light, about 20--60\% under an overcast of optical depth 10--40 (Section~\ref{sec:cloud-cover}), so holding the level through it would take some two to five times as many reflectors in view.

Section~\ref{sec:methods} describes what the two services share and then sizes lighting and energy. Section~\ref{sec:results} gives the reflectors in view and the width of the constellation (Section~\ref{sec:results-band}), one train (Section~\ref{sec:one-pass}), the general constellation for lighting, for cities, and for energy (Sections~\ref{sec:low-level} to~\ref{sec:high-level}), two hours of service (Section~\ref{sec:two-hours}), and the sensitivities (Section~\ref{sec:results-sensitivities}). Section~\ref{sec:discussion} discusses why the counts are large, the choice of altitude, what the counts mean for the planned constellation, what serving the deep night would take, the effects of a service, and the limits of the model, and Section~\ref{sec:conclusions} concludes.

\section{Methods}
\label{sec:methods}
\label{sec:model}

This paper sizes constellations for two services, lighting and energy. Every satellite carries one 54\,m reflector ($54\times54$\,m, $2{,}916\,\mathrm m^2$), the reported size of Reflect Orbital's planned full-scale reflectors \cite{ReflectOrbitalWebsite, kocifaj2026atmospheric}. With a fixed reflector size, the constellation design chooses how many satellites a constellation has and how they are arranged, not the size of the reflector. For each service, altitude, and service window duration, I seek the fewest satellites $T$ that meet every constraint of Table~\ref{tab:services} at any target in the service's latitude band, and at several spots at once for large-area targets (Section~\ref{sec:k-max}), and call it the general constellation of the service. Sections~\ref{sec:terminator-constellations} to~\ref{sec:service-requirements} describe what the two services share, namely the terminator constellations, the light of one reflector, the configuration of planes and satellites, and the conditions of service with the targets, the width of the constellation, and cloud. Section~\ref{sec:service-lighting} then sizes lighting, from one train of satellites to a real city, and Section~\ref{sec:service-energy} sizes energy, whose count follows in closed form.

\subsection{Terminator constellations}
\label{sec:terminator-constellations}
\label{sec:terminator-orbits}

\begin{figure*}[tbp]
\centering
\includegraphics[width=\textwidth]{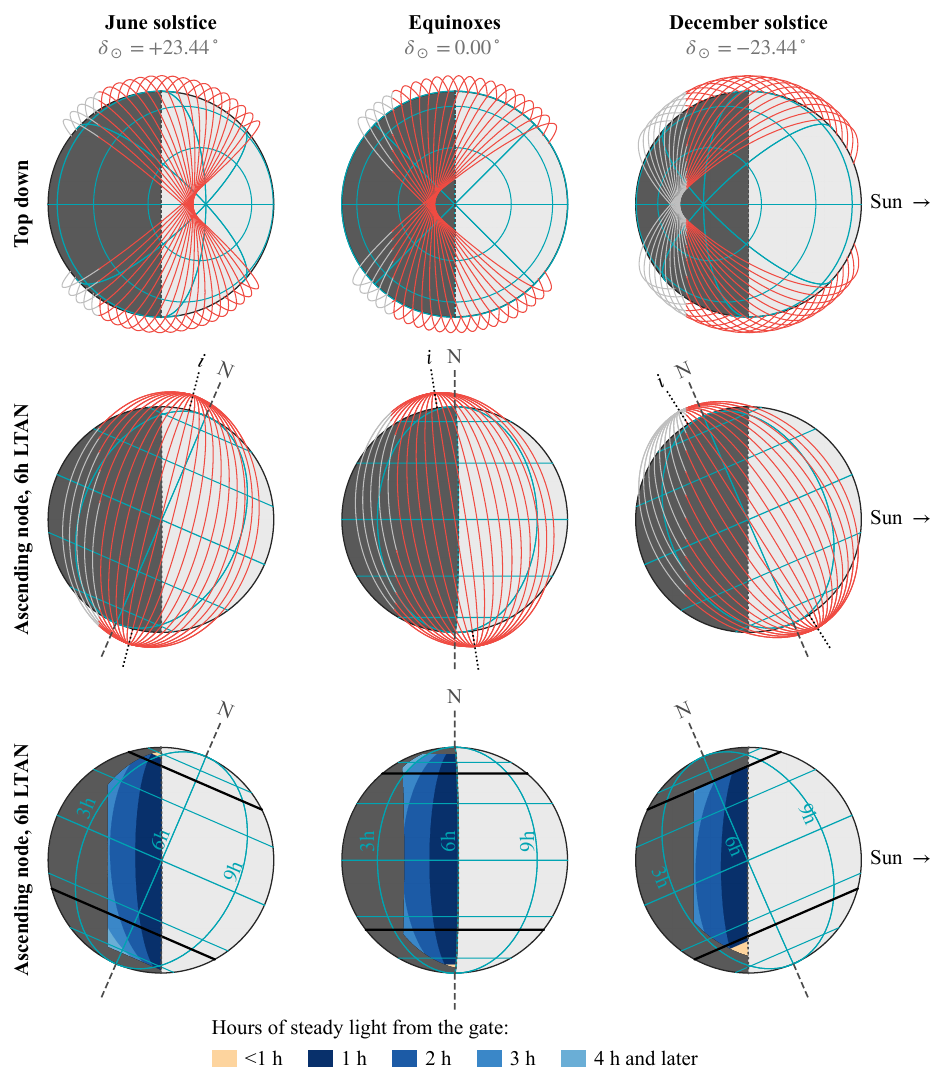}
\caption{Seasonal coverage of the dawn-ascending constellation at 888.3\,km, with the 21 planes, $5.0^\circ$ apart, of the lighting configuration of the 54\,m reflector (Table~\ref{tab:layouts}), $e_{\min}=45^\circ$, and the service gate (Section~\ref{sec:service-common}) at $0^\circ$. The rows show the planes from the north and from the side, and the steady light in the dawn window, shaded by the hours it lasts from the gate, in orange where it lasts less than 1\,h. Wherever it is shaded, the configuration holds 10\,lx within the ripple limit. The width of the constellation is set by $50^\circ$\,N at dusk on 12 December. Planes in sunlight are red and those in Earth's shadow light gray. Dashed lines mark Earth's axis, dotted the central plane, and black the latitude band.}
\label{fig:coverage-seasonal}
\end{figure*}

A reflector can serve a target only while the reflector is sunlit and the target is dark, and both hold at once only near the day--night terminator. A plane far from the terminator crosses its targets near noon, when they need no light, or near midnight, when the reflector is in Earth's shadow (Fig.~\ref{fig:pass-energy}). Only a sun-synchronous plane keeps the same local time all year, so a terminator constellation has only sun-synchronous planes, grouped in RAAN about a central plane or pair of central planes whose local time of the ascending node (LTAN, in mean solar time) is 06:00 or 18:00, rather than spread over $360^\circ$ as in a Walker constellation. The planes reach a half-width $\Delta\Omega_{1/2}$ in RAAN to either side of the central plane, half the width of the constellation, which the service window and the latitude band set (Section~\ref{sec:band}). With 06:00, the constellation is dawn-ascending, crossing the equator northbound on the morning terminator. With 18:00, it is dusk-ascending, its mirror image across the equator. In either configuration, the same planes serve both the dusk and the dawn window. I use dawn-ascending constellations, which are the narrower of the two for a latitude band that reaches farther north than south, as both of this paper's do (Section~\ref{sec:results-width}). Fig.~\ref{fig:coverage-seasonal} shows such a constellation through the year.

For a circular orbit, sun-synchronicity fixes the inclination,
\begin{equation}
  \label{eq:sso-inclination}
  \cos i = -\frac{2\,\dot{\Omega}}{3J_2}\,\frac{a^{7/2}}{R_\oplus^2\sqrt{GM_\oplus}},
\end{equation}
with the RAAN rate $\dot\Omega=360^\circ$ per tropical year, $R_\oplus=6{,}378.137$\,km Earth's equatorial radius in WGS84 \cite{nga2014wgs84}, and $GM_\oplus$ its gravitational parameter. A repeat ground track (RGT) of $N_{\mathrm{rev}}$ revolutions in $N_{\mathrm{day}}$ days requires
\begin{equation}
  \label{eq:rgt-altitude}
  \begin{gathered}
  N_{\mathrm{rev}}\left(\omega_\oplus-\dot{\Omega}\right) = N_{\mathrm{day}}\,\dot u,\\
  \dot u = \bar n\left[1+\frac{3}{2}J_2\left(\frac{R_\oplus}{a}\right)^2\left(4\cos^2 i-1\right)\right],
  \end{gathered}
\end{equation}
where $\bar n=(GM_\oplus/a^3)^{1/2}$ is the mean motion, $\dot u$ the $J_2$ rate of the mean argument of latitude, and $\omega_\oplus$ Earth's sidereal rotation rate. For a sun-synchronous orbit, $\omega_\oplus-\dot\Omega$ is exactly $360^\circ$ per mean solar day, and $N_{\mathrm o}=\dot u/(\omega_\oplus-\dot\Omega)$ is the number of orbits per mean solar day. Between 500 and 2{,}000\,km, there are four one-day RGTs, with 15, 14, 13, and 12 revolutions at 561.0, 888.3, 1{,}257.1, and 1{,}676.5\,km. On these, a ground track over a target passes over it every night (Section~\ref{sec:one-pass}). Three control altitudes, 758.8, 1{,}110.8, and 1{,}509.6\,km ($N_{\mathrm o}=14.382$, 13.382, and 12.382, a fractional part of 0.382, the golden section, as far as possible from every short repeat cycle), show which results depend on the repeat. I computed the light of one train (Section~\ref{sec:baseline-phasing}) at nine altitudes, these seven and the ends of the altitude range, 500 and 2{,}000\,km. I sized the general constellation at only seven of them, leaving out the controls at 758.8 and 1{,}509.6\,km.

\label{sec:methods-frames}Times are UTC. The ripple, the drift, and the sizing use circular orbits at the mean semi-major axis over a rotating spherical Earth of radius $R_\oplus$, the WGS84 equatorial radius, with $J_2$ secular rates only, in which every pass of a train (Section~\ref{sec:layout}) is identical. A reflector's elevation and azimuth are evaluated in the local east--north--up frame of the target on that sphere, and the outlines of cities and the positions of spots are mapped on the WGS84 ellipsoid. The train over Seattle (Section~\ref{sec:demo-one-target}) is propagated from Brouwer--Lyddane mean elements \cite{brouwer1959, lyddane1963} with first-order $J_2$ secular rates and the $J_3$ frozen eccentricity, $-(J_3/2J_2)(R_\oplus/a)\sin i$, with argument of perigee $90^\circ$, in the inertial frame of the mean equator and equinox, which is rotated into Earth-fixed coordinates by Greenwich mean sidereal time without precession, nutation, or polar motion. Drag, solar radiation pressure, and the attraction of the Sun and the Moon are taken as compensated by station-keeping. With the circular orbits, a reflector is in eclipse inside a cylindrical shadow of radius $R_\oplus$. The propagated train is checked against a conical shadow with penumbra, also of radius $R_\oplus$. Neither includes refraction. The limit that the shadow sets on the length of a service is taken with the shadow widened by an atmosphere 50\,km high. The atmosphere dims grazing sunlight before the solid Earth hides the Sun, so a satellite counts as sunlit only if the ray that lights it clears this atmosphere, where the full sunlight of the penumbra model of Robertson et al.\ ends \cite{Robertson2015penumbra}. Refraction carries some light into the geometric shadow, so the limit is cautious (Section~\ref{sec:results-shadow}).

\subsection{Reflector, beam, and spot}
\label{sec:methods-reflector}

\begin{figure*}[tbp]
\centering
\includegraphics[width=\textwidth]{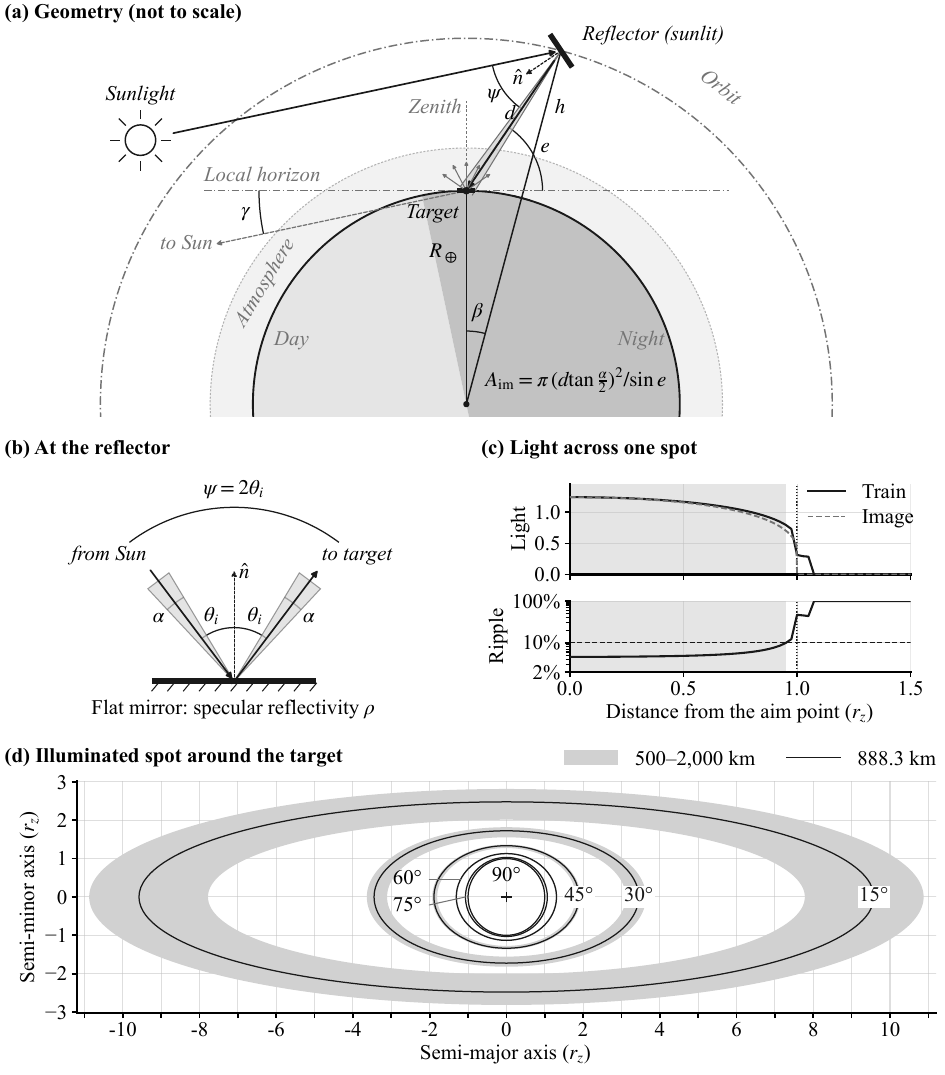}
\caption{Geometry of one reflector. (a) $\beta$ is the Earth-central angle between reflector and target, the half-angle $\lambda$ of the cone at $e=e_{\min}$. (b) A flat, perfectly pointed reflector ($\theta_i=\psi/2$) returns the solar cone, $\alpha_\odot\approx0.533^\circ$ ($\alpha$), as its beam. (c) Light across one spot relative to the aim point's spot average, for one image overhead (dashed) and the lowest light of a train of 54\,m reflectors at the ripple-limited interval at 888.3\,km (solid; Section~\ref{sec:flicker-spatial}), and below, the train's ripple and the limit of 10\% (dashed). Shading marks the service disk, $R_{\mathrm s}=0.95\,r_z$, and the dotted line $r_z$. (d) The image at elevations of $15^\circ$ to $90^\circ$ about the aim point (cross), in units of $r_z$, from 500 to 2{,}000\,km (gray) and at 888.3\,km (line). Its semi-major axis points toward the reflector.}
\label{fig:reflector-geometry}
\end{figure*}

Each reflector is flat and square. I report reflector sizes as $L$, the side of the square, giving an area $A_{\mathrm m}=L^2$, and name a reflector by its size (a 54\,m reflector). A circular reflector of the same area gives the same light and in some places reflector diameters are reported for comparison with previous studies. Each reflector has a reflectivity of $\rho=0.9$ \cite{canadyallen1982solarreflectors}, serves only while it is sunlit, and is steered so that its normal bisects the Sun--reflector--target angle $\psi$, at an angle of incidence $\theta_i=\psi/2$ (Fig.~\ref{fig:reflector-geometry}). Its pointing errors are taken as negligible (\ref{app:pointing-errors}).

\subsubsection{Beam and image} \label{sec:spot-size} The Sun subtends an angle $\alpha_\odot\approx0.533^\circ$, so a flat reflector returns a diverging cone of reflected sunlight of the same opening angle, its beam. The footprint of one beam on the ground is its image. A spot is the ground that the images of its serving beams light about one aim point. Eqs.~\eqref{eq:slant-range}--\eqref{eq:irradiance} follow \c{C}elik and McInnes \cite{Celik2021AnalyticalModel, Celik2023generic3Dmodel}. At elevation $e$, the slant range is
\begin{equation}
  \label{eq:slant-range}
  d(e) = -R_\oplus\sin e + \sqrt{R_\oplus^2\sin^2 e + h\,(2R_\oplus+h)},
\end{equation}
and the beam images the solar disk as a circle of radius $r(e)=d(e)\tan(\alpha_\odot/2)$ normal to the beam, on horizontal ground an ellipse with semi-axes $r$ and $r/\sin e$, of area
\begin{equation}
  \label{eq:spot-area}
  A_{\mathrm{im}}(e) = \frac{\pi r(e)^2}{\sin e}.
\end{equation}
This far-field description holds because $L/(d\,\alpha_\odot)$ is small, at most 1.2\% for the 54\,m reflector (at zenith at 500\,km), so the image is set by altitude and elevation alone, and a larger reflector only makes it brighter. With the reflector at zenith, the image is the zenith spot, of radius $r_z=h\tan(\alpha_\odot/2)$ (Fig.~\ref{fig:reflector-geometry}c, d). For a given altitude, no image can be smaller than this.

\subsubsection{Irradiance and minimum elevation} \label{sec:single-pass} The irradiance on horizontal ground averaged over the image, the spot average, is
\begin{equation}
  \label{eq:irradiance}
  E(e,\gammatarget) = \chi(e)\,\frac{S_\odot A_{\mathrm m}\rho}{A_{\mathrm{im}}(e)}\,\cos\!\left(\frac{\psi}{2}\right),
\end{equation}
where $\gammatarget$ is the solar elevation at the target and $\chi(e)$ the transmissivity of the direct beam through a clear sky, for which I use Hottel's model for a sea-level site with 23\,km visibility \cite{hottel1976},
\begin{equation}
  \label{eq:hottel}
  \chi(e) = 0.1283 + 0.7559\exp\!\left(-\frac{0.3878}{\sin e}\right).
\end{equation}
\label{sec:atmosphere}Light scattered out of the beam is lost to the spot, and aerosols beyond those of this model are not considered. The solar irradiance is $S_\odot=1{,}361$\,W\,m$^{-2}$ at 1\,AU \cite{prsa2016nominal}, at which results without a date are given. On a known date, $S_\odot$ and the area of the image both scale as $(1\,\mathrm{AU}/r_\odot)^2$, so the irradiance is unchanged and only the image's radius changes ($\pm1.7\%$). Illuminance and irradiance are converted at 98\,lm\,W$^{-1}$, the luminous efficacy of the direct solar beam. The factor $\cos(\psi/2)$ is the fold-angle (cosine) loss. The wider the angle between the Sun and the target as seen from the reflector, the more obliquely the sunlight strikes it. With $\hat{\mathbf s}$ toward the Sun and $\hat{\mathbf t}$ from the reflector to the target,
\begin{equation}
  \label{eq:fold-angle}
  \begin{gathered}
  \cos\!\left(\frac{\psi}{2}\right) = \sqrt{\frac{1+\hat{\mathbf s}\cdot\hat{\mathbf t}}{2}},\\
  \hat{\mathbf s}\cdot\hat{\mathbf t} = -\left(\cos e\,\cos\gammatarget\,\cos\Delta A + \sin e\,\sin\gammatarget\right),
  \end{gathered}
\end{equation}
where $\Delta A$ is the azimuth of the reflector minus that of the Sun. For $\Delta A=0$, it reduces to the in-plane form $\sin(|e-\gammatarget|/2)$, which does not hold for the overhead passes of a terminator constellation, whose near-polar ground tracks lie $70^\circ$--$110^\circ$ in azimuth from the Sun, and there it underestimates $\cos(\psi/2)$ by a factor of 1.6 to 2.1 at $e=45^\circ$ and the gate. In this work, trains use the actual direction of the Sun, and results given only against the elevation use $\Delta A=90^\circ$.

\label{sec:emin}A reflector's light weakens as it sinks lower in the sky, because the slant range grows and the image spreads over more ground, more than twice as much at $45^\circ$ as at zenith. A reflector serves a target only above a minimum elevation $e_{\min}$, which the use sets. I size lighting at $e_{\min}$ of $45^\circ$ and $60^\circ$ and no lower, because a lighting service is unlikely to accept low passes, whose elongated images spill light far outside the service disk and whose low light leaves long shadows behind buildings. Energy falls on open ground and has neither restriction, so I size it at $30^\circ$ as well (Section~\ref{sec:service-common}). The part of the sky above $e_{\min}$, as seen from the target, is its cone, a cap on the orbital shell of Earth-central half-angle $\lambda=\arccos[R_\oplus\cos e_{\min}/(R_\oplus+h)]-e_{\min}$, the angle $\beta$ of Fig.~\ref{fig:reflector-geometry}a at $e=e_{\min}$. The light of several beams adds, so the level fixes how many reflectors must be in the cone at once.

\subsubsection{Spot profile and the service disk} \label{sec:limb-darkening} For a reflector much smaller than its image, each ground point sees one point of the solar disk, so the profile across an image is the Sun's limb-darkened radiance, $I(\mu)/I(1)=1-\kappa_1-\kappa_2+\kappa_1\mu+\kappa_2\mu^2$ with $\mu=\sqrt{1-(\varrho/r)^2}$ at a distance $\varrho$ from the aim point \cite{cox2000allen}, where $\kappa_1=0.90$ and $\kappa_2=-0.21$ when averaged over the photopic band. The aim point therefore receives $1/(1-\kappa_1/3-\kappa_2/2)=1.24$ times the spot average and the rim of the image 0.38 times it, for every flat reflector. I call the sum of the spot averages of the beams that serve a spot its aim-point spot average. Since no image is smaller than the zenith spot, a point within $r_z$ of the aim point lies inside every serving image throughout its service, whereas a point beyond $r_z$ drops out of each image as its reflector nears zenith, and its light ripples strongly. I take as the service disk the disk of radius $R_{\mathrm s}=0.95\,r_z$ about the aim point, just inside that edge (Section~\ref{sec:flicker-spatial}), leaving 5\% of $r_z$ in which pointing errors keep the level, though not the ripple (\ref{app:pointing-errors}). Lighting judges the light at nine points (energy at the aim point, Section~\ref{sec:energy-count}), at the aim point, where it is highest, and at eight points on the edge of the service disk, every $45^\circ$ in azimuth, where it is lowest and least steady.

\subsection{Constellation components: planes, slots, and trains}
\label{sec:baseline-phasing}
\label{sec:layout}

A configuration has $P$ sun-synchronous planes, $\Delta\Omega$ apart in RAAN, and each plane carries $S$ slots, $360^\circ/S$ apart in argument of latitude. A constellation for one spot per target (Section~\ref{sec:k-max}), as every count for energy and the count $T_1$ for lighting are, has one satellite in each slot, so $T=PS$. For constellations serving targets with multiple spots, each slot can carry a cluster of $C=K$ satellites, one per spot, in cluster slots a little ahead of or behind it, so that $T=PSC$ (Section~\ref{sec:assignment}). A configuration together with the assignment of its satellites to spots is a design. 

Following \c{C}elik and McInnes \cite{celik2024sbsp}, each plane's RAAN and phase at epoch are offset from those of the preceding plane by
\begin{equation}
  \label{eq:cm-phase}
  \Delta\Omega = \left(\omega_\oplus - \dot\Omega\right)\Delta t, \qquad
  \Delta u_0 = -\dot u\,\Delta t.
\end{equation}
For a sun-synchronous orbit, $\Delta\Omega=\Delta t\times360^\circ\,\mathrm{day}^{-1}$, or $1^\circ$ per 240\,s. Each plane then repeats the passes of the plane before it $\Delta t$ later, over the same Earth-fixed points and in geometrically identical passes (\ref{app:validation}), so the light that a configuration gives a spot is periodic (Eq.~(\ref{S-eq:spot-comb}) in the ESM). The satellites in the same position of every plane form a train. They follow one Earth-fixed ground track, $\Delta t$ apart, like the carriages of a train on one line, and a configuration of $S$ slots has $S$ trains on parallel ground tracks (Section~\ref{sec:track-phase}). Seen at an instant, its satellites lie on a grid of planes $\Delta\Omega$ apart and slots $360^\circ/S$ apart; seen from the ground, they form trains, each of which brings one reflector over a point of its ground track every $\Delta t$. No reflector serves a spot twice within an hour, so a train brings one reflector per plane, and a train that must bring $N_{\mathrm h}$ reflectors per hour over a spot needs $N_{\mathrm h}$ planes per hour of service, $\Delta\Omega=15^\circ/N_{\mathrm h}$ apart. 

A single train is the smallest constellation that provides a target steady light, since it brings every satellite over the target with the same pass geometry, and a fleet too small to span the width of the constellation (Section~\ref{sec:band}) can light a target only in this way. Trains are therefore the build-up case (Section~\ref{sec:one-pass}), and only on a one-day RGT does a train return over its target every night. Some configurations also shift every second plane by half a slot in argument of latitude, a half-slot shift, so that its satellites fly halfway between the ground tracks of the other planes. A train then takes every second plane, whose satellites pass $2\Delta t$ apart, and the configuration has $2S$ trains. A configuration is fixed by $\Delta\Omega$, $S$, and the shift, and for a target of several spots also by $C$. The number of planes $P$ then follows from the width of the constellation (Section~\ref{sec:band}). Eq.~\eqref{eq:cm-phase} is the phasing of a flower constellation \cite{Mortari2004flower, Avendano2013lattice2D}, in which each satellite retraces the Earth-fixed ground track of one in the plane before it, applied here to sun-synchronous planes that span only the width of the constellation about one central plane instead of the full $360^\circ$ of RAAN.

\subsubsection{Closest approach}
\label{sec:closest-approach}

A configuration is only accepted if the closest approach of its nominal orbits is at least 1\,km, a property of the nominal design that station-keeping would have to hold to a fraction of that distance, and a stand-in for a minimum separation, not an estimate of the probability of a collision. Under the full geopotential, the osculating orbits can come closer than the nominal ones \cite{Lifson2024shells}. Two satellites of the constellation share $a$, $i$, and the $J_2$ rates, so their relative geometry repeats every orbit \cite{Arnas2021slotting}, and two satellites in planes $\Delta\Omega$ apart in RAAN, the second $\delta$ ahead in argument of latitude, come no closer than \cite{Speckman1990lineofsight, Arnas2021slotting}
\begin{equation}
  \label{eq:closest-approach}
  \begin{gathered}
  d_{\min}=2a\sqrt{1-\sin^2 i\,\sin^2\frac{\Delta\Omega}{2}}\,\left|\sin\frac{\Delta F}{2}\right|,\\
  \Delta F=\delta+2\arctan\!\left(\cos i\tan\frac{\Delta\Omega}{2}\right).
  \end{gathered}
\end{equation}
A plane $k$ steps away lies $k\Delta\Omega$ away with $\delta=k\Delta u_0+360^\circ\sigma/S$, where $\sigma$ counts the slots, plus $180^\circ/S$ for odd $k$ in a configuration with the half-slot shift. A common rotation in RAAN is rigid, so the closest approach of a configuration is the minimum of Eq.~\eqref{eq:closest-approach} over $k=1,\dots,P-1$ and $\sigma=0,\dots,S-1$. Two satellites meet where $\Delta F=0$, at one of the two antipodal points where their planes cross. Planes close in RAAN cross near the turning latitudes $\pm(180^\circ-i)$, from $\pm82.6^\circ$ at 500\,km to $\pm75.1^\circ$ at 2{,}000\,km, and planes far apart lower, down to $\pm47^\circ$ across the widest constellation for 1\,h, at 2{,}000\,km, so a terminator constellation concentrates its crossings at high latitudes, which other dawn--dusk constellations also use \cite{boley2026rings}. Since $|\sin(\Delta F/2)|$ grows linearly away from a meeting, the closest approach of a configuration varies by orders of magnitude between neighboring configurations, and with the fifth digit of the spacing or tens of meters of altitude. Eq.~\eqref{eq:closest-approach} takes the orbits as circular. Their frozen eccentricity of about $10^{-3}$ shifts where satellites of distant planes meet by up to a few kilometers, a further reason to read the test as a simplified proxy.

Two constraints limit the configuration. As a design choice, the planes must be at least $\Delta\Omega_{\min}=1^\circ$ apart in RAAN. Without a floor, the fewest satellites would lie on hundreds of planes of a few satellites each, and Section~\ref{sec:tradeoff} gives the counts with a wider floor. One train alone, the build-up case (Section~\ref{sec:layout}), is not held to it, since its planes must lie closer (Section~\ref{sec:fast-flicker}). Any two satellites of a lighting configuration must also stay at least 1\,km apart at all times, and 10\,km is tested at 561.0 and 1{,}676.5\,km. Energy's count is a density and takes no closest approach (Section~\ref{sec:energy-count}).

\subsubsection{Ground track phase and the offset bound}
\label{sec:track-phase}

The $S$ trains of a configuration fly $S$ parallel ground tracks, and a target in general lies between two of them. This subsection bounds the target's distance from the nearest ground track. Each satellite has a track phase
\begin{equation}
  \label{eq:track-phase}
  \Lambda = u + N_{\mathrm o}\,\Omega \pmod{360^\circ},
\end{equation}
with $\Omega$ measured from the central plane. From one plane to the next, $\Omega$ grows by $\Delta\Omega$ and, by Eq.~\eqref{eq:cm-phase}, $u$ falls by $N_{\mathrm o}\,\Delta\Omega$, so $\Lambda$ is the same for every satellite of a train. Two satellites fly the same Earth-fixed ground track exactly when they share $\Lambda$, so $\Lambda$ effectively labels the ground tracks, and the $S$ slots place them $360^\circ/S$ apart.

A target is labeled in the same way, by the track phase of the ground track that would pass over it. Its target phase $\Delta\Lambda$ is the offset of that label from the nearest ground track of the configuration, modulo $360^\circ/S$ ($360^\circ/2S$ with a half-slot shift). It is 0 for a target on a ground track and half the period for one halfway between two.

A full turn of $\Lambda$ spans the east--west gap between successive revolutions, $G(\phi)=2\pi R_\oplus\cos\phi/N_{\mathrm o}$ at latitude $\phi$. The ground tracks of the $S$ trains therefore lie $G/S$ apart, and no target is farther than
\begin{equation}
  \label{eq:offset-bound}
  |x_{\mathrm{nearest}}| \le \frac{G(\phi)}{2S}
\end{equation}
from the nearest one. The bound holds on every night and at every altitude, and with a half-slot shift it holds for the even and the odd planes separately. It plays the part of the street of coverage, which bounds the gap between adjacent ground tracks of a polar constellation \cite{Luders1961zonal}.

A train lights ground well beyond its ground track, up to $R_\oplus\lambda$ to either side, so a target also sees the reflectors of neighboring trains. The farther their ground track, the lower they pass in its sky and the shorter they stay above $e_{\min}$. Every lit reflector above $e_{\min}$, from whichever train, can serve. For lighting, the hand-off chooses the $n$ that serve (Section~\ref{sec:handoff}), and for energy all of them serve (Section~\ref{sec:energy-count}). 

\label{sec:nightly-drift}
A sun-synchronous plane returns to the same orientation to the Sun every mean solar day while its satellites advance $N_{\mathrm o}$ orbits, so every target's phase moves each night by
\begin{equation}
  \label{eq:nightly-shift}
  \delta\Lambda = 360^\circ\,\mathrm{frac}(N_{\mathrm o}),
\end{equation}
not at all on a one-day RGT and by 0.382 of the gap $G$ at the controls, where a target passes through every phase within a few nights. Targets at other longitudes take every phase in any case, so the general constellation must serve the least favorable phase, which Eq.~\eqref{eq:offset-bound} limits to $G/(2S)$ from a ground track. Propagated orbits confirm the phases predicted in this way night by night (\ref{app:validation-multi-target}).

\subsection{Service and targets}
\label{sec:service-requirements}
\label{sec:design-parameters}

Section~\ref{sec:layout} gave the configurations and the ground tracks their trains follow. This section gives what a configuration must deliver, and to which targets. A target is served only in its window, by reflectors high in its sky, and with light whose ripple stays below a limit (Section~\ref{sec:service-common}). The targets are cities and solar farms, and those that one reflector can see at once compete for it (Section~\ref{sec:targets}). The planes must reach every target of the latitude band on every night of the year, which sets the width of the constellation (Section~\ref{sec:band}), and cloud decides which windows count (Section~\ref{sec:cloud-cover}). Both services are held to these conditions, and Sections~\ref{sec:service-lighting} and~\ref{sec:service-energy} add each service's level and its own constraints (Table~\ref{tab:services}).

\subsubsection{Service window and ripple}
\label{sec:service-common}

A target is served only while the Sun's elevation $\gammatarget$ at the target is at or below the service gate $\gammagate$, and only by reflectors at least $e_{\min}$ above its horizon (Section~\ref{sec:emin}). The gate depends on the use, and the value I size for, $\gammagate=0^\circ$ (geometric sunset), is chosen to demonstrate the method. I repeated the sizing at $e_{\min}=60^\circ$ for both services and additionally at $30^\circ$ for energy (Section~\ref{sec:results-emin}, and the reflectors in view at all three in Section~\ref{sec:results-in-view}). Lighting is not sized at $30^\circ$, where it would need fewer reflectors per hour (Table~\ref{tab:flicker-sensitivity}), for the reasons of Section~\ref{sec:emin}.

A service window of duration $t_{\mathrm s}$ begins at dusk when $\gammatarget$ sinks to the gate and ends at dawn when it rises to it, so that the reflectors take over from daylight without a gap. I size for $t_{\mathrm s}=1$\,h in each window on every night of the year at every target in the latitude band, under a clear sky, and for 2\,h from 1{,}045\,km, where the satellite overhead stays sunlit for 2\,h on every night (Sections~\ref{sec:results-shadow} and~\ref{sec:two-hours}). Every result is computed for a case: a target latitude, date, window, and target phase (Section~\ref{sec:track-phase}), with the target's Sun held at the gate. A reflector gives more light the lower the target's Sun, so the gate is the dimmest instant of a window. A date sets only the Sun's declination, and lighting bounds the rise of the light after the gate by its drift allowance (Section~\ref{sec:drift}).

I take geometric sunset because it is defined without reference to a level and is the same for both services. A real service would set its gate by its use. Lighting would begin in civil twilight, when the streetlights switch on. Their photocontrols are specified to switch at about 16\,lx \cite{ansi2017c13610, azdot_photocontrols}, and natural light falls below 10\,lx only with the Sun $3^\circ$ to $6^\circ$ below the horizon \cite{ams_civiltwilight}, so a gate for lighting would lie near $-3^\circ$ to $-6^\circ$. Energy, whose light adds to sunlight, would begin before sunset, to supplement the plant's output as demand surges in the evening \cite{Oderinwale2022AppliedEnergy}. Section~\ref{sec:other-checks} gives what a gate of $-3^\circ$ or $-6^\circ$ changes for lighting.

Both services also limit the ripple of the light, the relative depth of the variation that the passing reflectors leave in it. With $\Etot(t)$ the total light at a point from every reflector that reaches it, the ripple is scored by the Michelson contrast, which illumination engineering calls percent flicker \cite{ieee1789},
\begin{equation}
  \label{eq:flicker}
  \mathcal{R} = \frac{\max_t \Etot - \min_t \Etot}{\max_t \Etot + \min_t \Etot}\le\mathcal R_0.
\end{equation}
The light ripples with the passes, once every few tens of seconds to three minutes (Section~\ref{sec:results-ripple}), far more slowly than the flicker for which percent-flicker thresholds were developed \cite{ieee1789}, so the limit of $\mathcal R_0=10\%$ is an assumption of this study. The ripple is scored with the target's Sun held fixed, so it leaves out the slow drift of the level through the window, which the dynamic range bounds (Section~\ref{sec:drift}).

A flat reflector cannot dim its beam, so the light at a spot jumps whenever a reflector joins or leaves the reflectors that serve it. If $n$ reflectors of equal light serve and one leaves before the next joins, the light falls from $n$ to $n-1$ shares, a ripple of $1/(2n-1)$, so the more reflectors serve at once, the less any one of them matters. A hand-off that brings in each reflector as another leaves, at nearly equal light, removes most of this jump (Section~\ref{sec:fast-flicker}). Where many reflectors join and leave at the edge of the cone at once, as for energy, the ripple falls more slowly, about as $n^{-3/4}$ (Section~\ref{sec:results-energy-ripple}). The ripple limit thus asks for a least number of reflectors over a spot that depends on neither the level nor the size of the reflector. The level asks for its own number, in proportion to $E_0/L^2$, and the larger of the two sets the count. A reflector is ripple-limited where the first is larger and level-limited where the second is. From 500 to 2{,}000\,km, lighting at 10\,lx needs 2 to 30 reflectors of 54\,m in the cone (Section~\ref{sec:results-in-view}), few enough that each one matters, judges the light at the edge of the service disk, where it ripples most, and is held below a ceiling, the dynamic range (Section~\ref{sec:drift}), that keeps it from adding reflectors to smooth the light. The ripple limit therefore shapes the service disk, the hand-off, and the configurations of lighting (Section~\ref{sec:service-lighting}). Energy at 100\,W\,m$^{-2}$ needs 1{,}487 to 21{,}967 reflectors in the cone, about 70 to 1{,}400 times the 22 to 16 with which its light holds the limit (Section~\ref{sec:results-energy-ripple}), and has no ceiling, so it meets the limit through its density.

\begin{table*}[tbp]
\centering
\caption{Constraints of the general constellation of each service and the quantity of the design that each sets. Every satellite carries one flat, square 54\,m reflector ($\rho=0.9$), and every constraint holds at every target of the latitude band, at any target phase, on every night of the year. A value across both columns holds for both services. Values in parentheses are also reported. One train (Section~\ref{sec:fast-flicker}) is not held to the plane spacing.}
\label{tab:services}
\footnotesize
\setlength{\tabcolsep}{4pt}
\begin{tabular}{@{}llL{0.2\linewidth}L{0.2\linewidth}L{0.15\linewidth}l@{}}
\toprule
Constraint & & Lighting & Energy & Sets & Section \\
\midrule
\multicolumn{6}{@{}l}{\textit{The light}}\\
Level & $E_0$ & 10\,lx, minimum over the service disk & 100\,W\,m$^{-2}$ (1{,}000), window mean at the aim point & reflectors in view & \ref{sec:lighting-level}, \ref{sec:energy-level} \\
Ripple limit & $\mathcal R_0$ & 10\% over the service disk & 10\% at the aim point & hand-off, $n_{\mathcal R}$ & \ref{sec:service-common} \\
Dynamic range & $D_{\mathrm{aim}}$ & $\le2$ at the aim point, with the drift & none & top of the window of sizes & \ref{sec:drift} \\
\addlinespace
\multicolumn{6}{@{}l}{\textit{The service}}\\
Latitude band & & $38^\circ$\,S to $50^\circ$\,N & $31^\circ$\,S to $45^\circ$\,N & $\Delta\Omega_{1/2}$ & \ref{sec:band} \\
Spots per target & $K$ & 1, or $K_{\max}(h)$ for the design city & 1 (a solar farm) & cluster, $C=K$ & \ref{sec:k-max} \\
Service time & $t_{\mathrm s}$ & \multicolumn{2}{L{0.41\linewidth}}{1\,h from the gate at dusk and up to it at dawn (2\,h where the shadow allows)} & $\Delta\Omega_{1/2}$ & \ref{sec:service-common} \\
Service gate & $\gammagate$ & \multicolumn{2}{l}{$0^\circ$} & start at dusk, end at dawn & \ref{sec:service-common} \\
Minimum elevation & $e_{\min}$ & \multicolumn{2}{l}{$45^\circ$ ($60^\circ$, and $30^\circ$ for energy)} & cone, $\lambda$ & \ref{sec:emin} \\
Sky & & \multicolumn{2}{L{0.41\linewidth}}{clear in the sizing; for Seattle and the solar farms, mean cover $\le2$ oktas over the window} & windows served & \ref{sec:cloud-cover} \\
\addlinespace
\multicolumn{6}{@{}l}{\textit{The configuration}}\\
Plane spacing & $\Delta\Omega$ & $\ge1^\circ$ ($2^\circ$, $3^\circ$) & $\ge1^\circ$ & planes, $P$ & \ref{sec:closest-approach} \\
Closest approach & $d_{\min}$ & $\ge1$\,km (10\,km) & none (a density) & configurations accepted & \ref{sec:closest-approach} \\
\bottomrule
\end{tabular}
\end{table*}

\subsubsection{Targets}
\label{sec:targets}

The targets of lighting are the urban centers of the GHSL Urban Centre Database (GHS-UCDB R2024A, epoch 2025) \cite{ghsl_ucdb2024, melchiorri2024statsinthecity}, contiguous clusters of 1\,km cells with at least 1{,}500 inhabitants\,km$^{-2}$ that hold at least 50{,}000 people, with their residents from the GHS-POP R2023A grid of 100\,m cells for 2025 \cite{ghs_pop_2023}. Within the latitude band, 5{,}598 centers have at least $10^5$ inhabitants, with 3.14 billion people between them. Lighting guarantees the spots of a design city of 254.9\,km$^2$, the median area of these centers when each is weighted by its population, so that half of their people live in centers no larger, and such centers make up 94.0\% of the centers. The City of Seattle is the example of a real city (Section~\ref{sec:demo-one-target}).

The targets of energy are solar power plants (solar farms). Agricultural land, the other use of the class, is not sized here. The outlines of the farms are the panel areas of the global map of Zeng et al.\ \cite{Zeng2025}, and their capacities are those of the operating plants of Mantilla-Guerra et al.\ \cite{MantillaGuerra2026}, each plant assigned to the nearest outline within 1\,km; 826 farms reach 100\,MW, and 19 reach 1\,GW. The solar farm of median panel area among those of at least 100\,MW covers 2.04\,km$^2$ (207\,MW), much smaller than a service disk at every altitude (Table~\ref{tab:glance} and Section~\ref{sec:flicker-spatial}), so each energy target is served by one spot. That among those of at least 1\,GW covers 30.1\,km$^2$ (2{,}116\,MW) in a strip of 17.0 by 5.5\,km, the area of the zenith spot at about 665\,km, and shows what one spot does to a larger target (Section~\ref{sec:high-level}).

\label{sec:k-max}Each satellite carries one reflector and so serves one spot at a time, but only spots that one reflector can see at once compete for it, those within about $2\lambda$ of each other (Section~\ref{sec:emin}), about 1{,}000 to 2{,}400\,km at the one-day RGTs and $e_{\min}=45^\circ$. Spots farther apart can use the same satellites, so a constellation that serves one spot at any target of its band serves at once every target that lies at least $2\lambda$ from the others, and its count does not depend on how many targets the band holds. A solar farm fits within one spot, so energy is sized for one spot per target, whereas the $K$ spots of a city all compete for the same reflectors (Section~\ref{sec:spots}).

\subsubsection{Width of the constellation}
\label{sec:every-night}
\label{sec:multi-target}
\label{sec:band}

One train (Section~\ref{sec:layout}) serves the targets on its own ground track at one local time. A general constellation must also serve every target of its latitude band, at whatever local time the target's window falls on each night of the year (the width of the constellation, this section) and wherever the target lies between two ground tracks (the track phase, Section~\ref{sec:track-phase}).

At dusk, a target is served by the planes whose descending halves pass it during its window (at dawn, the ascending halves), from the plane that passes when it reaches the gate to the one that passes $t_{\mathrm s}$ later, $15^\circ$ of RAAN (1\,h of LTAN) farther per hour, later in mean local time at dusk and earlier at dawn. At any instant, the targets of the latitude band in their dusk window thus fill a strip $w_{\mathrm s}=(15^\circ\,\mathrm h^{-1})\,t_{\mathrm s}$ of longitude wide that moves with the terminator, and those in their dawn window another. The light is steady only while every plane whose satellites can enter the target's cone is in place, so the constellation must also reach beyond these planes. This reach is close to the radius of the cone on the equator and grows, lopsided, toward the poles, where the planes converge. The half-width $\Delta\Omega_{1/2}$ of the constellation is the largest distance in RAAN from the central plane to a plane that a target needs, reach included, over every latitude of the latitude band (every $1^\circ$), both windows, and every night of the year. It is therefore a result of $t_{\mathrm s}$ and the latitude band, not a choice (Fig.~\ref{fig:band}). A propagated constellation of planes $0.1^\circ$ apart gives it to within 0.008\,h (\ref{app:band-share}). The largest need falls at an edge of the latitude band, on the day on which the gate comes earliest or latest in mean local time there, in a dawn-ascending constellation mostly at the northern edge at dusk on about the day of the earliest sunset, which precedes the solstice because of the equation of time (Section~\ref{sec:results-width}). Eight cases, the two edges at dusk and at dawn on the days of the earliest and the latest gate, give the half-width of the full search to within $10^{-4}$\,h. Through the first hour, every reflector in the cone stays sunlit, at every altitude and latitude of the bands. Later, the night side of the cone enters Earth's shadow first, so a service of 2\,h is checked with the shadow at the end of its window (Section~\ref{sec:two-hours}). A configuration's planes lie $\Delta\Omega$ apart, symmetric about the central plane and within the width of the constellation, so that $P=2\lfloor\Delta\Omega_{1/2}/\Delta\Omega\rfloor+1$.

Since the northern edge sets the width of the constellation for $t_{\mathrm s}=1$\,h, except for energy at the lowest altitudes (Section~\ref{sec:results-width}), the southern edge can move outward at little or no cost. For each service, I therefore take the latitude band that needs the narrowest constellation of those that hold 95\% of its targets (Section~\ref{sec:targets}), weighted by residents for lighting and by generating capacity for energy \cite{MantillaGuerra2026}, from $38^\circ$\,S to $50^\circ$\,N for lighting and from $31^\circ$\,S to $45^\circ$\,N for energy (Section~\ref{sec:results-width}). The half-width grows slowly with the share up to about 95\% and steeply beyond it. \ref{app:band-share} gives the shares of 90 and 99\% as sensitivities (Fig.~\ref{S-fig:band}c, d in the ESM).

\subsubsection{Cloud cover}
\label{sec:cloud-cover}

Cloud scatters most of the direct beam into diffuse light beneath it, about 20--60\% of the beam under an overcast of optical depth 10--40 \cite{Stephens1978WaterClouds, Bohren2006AtmosphericRadiation}, but a service cannot rely on that light, since the optical depth ranges from below 1 to more than 100 and varies within one deck, and under broken cloud a spot's reflectors are dimmed unequally, so their sum can ripple beyond the limit. I therefore size every constellation for a clear sky and count a window as served only when its mean ERA5 hourly total cloud cover over the hours it overlaps, at the nearest $0.25^\circ$ cell for 2015--2025 \cite{hersbach2023era5data, hersbach2020era5reanalysis}, is at most 2 oktas, as an operator would decide from a forecast. Since ERA5's cloud cover includes thin cirrus, the test is conservative. I apply it to Seattle and to the solar farms of Section~\ref{sec:targets}.

\subsection{Lighting}
\label{sec:service-lighting}

\subsubsection{Low-level illumination}
\label{sec:lighting-level}

The level for lighting, $E_0=10$\,lx of horizontal illuminance, is a representative level, chosen to show what a lighting service requires of a constellation. The appropriate level depends on the ground-based lighting (e.g., streetlights) that light from orbit would replace and could be lower or higher. 10\,lx is the maintained average of classes P2 and C4 of the European road-lighting standard EN~13201-2 \cite{en13201-2}, which asks for averages of 2 to 15\,lx on residential streets and pedestrian areas and 7.5 to 50\,lx at junctions, and averages of about 10\,lx are also asked of airport aprons and of paths of egress \cite{icaoa14v1, nfpa101}. Reflect Orbital's roadmap for its lighting service rises from 0.1\,lx in 2026 to 100\,lx at all hours by 2035 \cite{ReflectOrbitalWebsite}. The spread of these classes reveals a tension that no single level applied over a wide area can resolve. A spot lights a disk 5 to 19\,km across at one level (Section~\ref{sec:limb-darkening}), whereas a city or an industrial site grades its lighting street by street, from a footway of little traffic to a busy junction. Light from orbit can therefore replace only lighting that asks for one level over a wide area, and finer grades stay with the lighting on the ground. The standard's averages and uniformities describe a steady installation, in which the light varies between luminaires a few tens of meters apart and not in time. Light from orbit is the reverse, varying smoothly over a disk kilometers across but changing at each point as reflectors pass. I therefore take 10\,lx as the minimum in time at every point of the service disk (Section~\ref{sec:limb-darkening}) and bound how the light varies at each point, its ripple, by $\mathcal R_0=10\%$ (Eq.~\eqref{eq:flicker}). The brightest light is capped by the dynamic range (Section~\ref{sec:drift}). These conditions hold on the disk of one spot. For a target of several spots, they hold across the whole target, which the service disks cover without a gap (Section~\ref{sec:spots}), and the ripple there is that of the total light from every reflector that reaches a point, including those that serve other spots (Section~\ref{sec:assignment}). Lighting is guaranteed from $38^\circ$\,S to $50^\circ$\,N (Section~\ref{sec:band}) on every night of the year, for one spot or for the $K_{\max}(h)$ spots of a design city (Sections~\ref{sec:targets} and~\ref{sec:spots}). I report lighting at 10\,lx only. A higher level needs more reflectors in view, and so more satellites. A lower level needs fewer, but only down to the light that the fewest 54\,m reflectors within the ripple limit already give, about 10\,lx at 500\,km, 6.8\,lx at 561.0\,km, and 2.9 to 1.3\,lx from 888.3 to 2{,}000\,km (\ref{app:optimal-low}).

\subsubsection{Ripple and revisit interval of one train}
\label{sec:fast-flicker}
\label{sec:one-spot}
\label{sec:constellation-design}

During a pass, a reflector only stays above $e_{\min}$ for minutes, so steady lighting requires a succession of reflectors over the spot. Until the fleet spans the width of the constellation, a train is the only way to give a single target steady light (Section~\ref{sec:baseline-phasing}), whether for a one-off event or, on an RGT of $N_{\mathrm{day}}$ days, for one that recurs every $N_{\mathrm{day}}$ nights. It serves the target at dusk or at dawn, and at both only where the ground track of the other half of its orbit also passes close enough to light the target. Reflectors deployed in a closely spaced train would presumably be repositioned to more widely spaced configurations in the general constellation as the fleet grows.

For one train, whose passes are identical \cite{celik2024sbsp}, this subsection derives the longest interval between successive reflectors over the spot that the ripple limit allows, its revisit interval $\Delta t^\star$, the reflectors per hour that it implies, and their combined light. Successive reflectors of a train come from adjacent planes, so the interval fixes the plane spacing $\Delta\Omega^\star$ (Eq.~\eqref{eq:cm-phase}), which lies below the floor of $1^\circ$ at every altitude (Section~\ref{sec:results-ripple}). The general constellation (Section~\ref{sec:any-target-sizing}) computes the ripple of each configuration directly and takes from one train only the drift allowance and the ratio of the light at the edge of the service disk to that at the aim point (Section~\ref{sec:drift}).

Since a reflector serves a spot at full light or not at all (i.e., it cannot be dimmed; Section~\ref{sec:service-common}), a hand-off scheme decides at every instant which of the lit reflectors above $e_{\min}$ serve. For one train, it is the scheduled hand-off (Section~\ref{sec:results-ripple}), in which the $n=\lfloor D/\Delta t\rfloor$ reflectors whose passes have their middles nearest the current instant serve, $D$ being the time a pass spends above $e_{\min}$, so each reflector serves for $n\Delta t$ about the middle of its pass. The reflector that begins to serve and the one that ends then lie at mirror points of identical passes, so their light is nearly equal and the light jumps only slightly at each hand-off. The ripple that remains is that of the sum of $n$ cut passes. With $E(t)$ the light that one served pass gives a point of the service disk and successive reflectors $\Delta t$ apart, the steady total is the periodic sum
\begin{equation}
  \label{eq:periodic-total}
  \Etot(t;\Delta t) = \sum_{k=-\infty}^{\infty} E(t - k\Delta t),
\end{equation}
and its ripple $\mathcal R(\Delta t)$ is that of Eq.~\eqref{eq:flicker}, a function of the interval. The Poisson summation formula separates level and ripple,
\begin{equation}
  \label{eq:poisson}
  \begin{gathered}
  \Etot(t;\Delta t) = \frac{1}{\Delta t}\sum_{m=-\infty}^{\infty}
    \hat E\!\left(\frac{m}{\Delta t}\right) e^{2\pi i m t/\Delta t},\\
  \hat E(f) = \int E(t)\,e^{-2\pi i f t}\,\mathrm{d}t.
  \end{gathered}
\end{equation}
The $m=0$ term is the mean level $\bar E=Q_1/\Delta t$, with $Q_1=\int E\,\mathrm dt$ the radiant exposure of one served pass, and to first order $\mathcal R\approx2|\hat E(1/\Delta t)|/Q_1$. The first order is only a guide, since under the hand-off, the light jumps slightly wherever one reflector hands over to the next, and the jumps carry part of the ripple into the higher harmonics, so I took $\mathcal R$ from Eq.~\eqref{eq:flicker} on $\Etot$ itself. Every light scales with the area of the reflector, and the ripple, a ratio, does not. It depends only on the \emph{shape} of the served pass and on $\Delta t$. For one train, a ripple-limited reflector (Section~\ref{sec:service-common}) is bright enough that the ripple limit alone sets the interval between successive reflectors, and a level-limited one must be followed sooner to reach the level. A required level $E_0$ needs $\min_t\Etot\approx(1-\mathcal R)\bar E\geq E_0$ at every point of the service disk, so
\begin{equation}
  \label{eq:dt-bound}
  \Delta t \leq \min\!\left(\Delta t^\star_{\mathcal R_0},\; \frac{(1-\mathcal R_0)\,Q_1}{E_0}\right),
\end{equation}
where $\Delta t^\star_{\mathcal R_0}$ is the largest interval that meets $\mathcal R_0$. Reflectors at this interval give the lowest aim-point spot average (Section~\ref{sec:limb-darkening})
\begin{equation}
  \label{eq:crossover}
  E_\times = \min_t \Etot\!\left(t;\Delta t^\star_{\mathcal R_0}\right),
\end{equation}
which is proportional to the area of the reflector. The edge of the service disk receives 0.80 times it (Section~\ref{sec:flicker-spatial}), so where $E_\times$ falls below $E_0/0.80$, the reflectors must follow each other at the shorter interval of the second term of Eq.~\eqref{eq:dt-bound}, and their number grows in proportion to the level.

I computed $\Delta t^\star$ from the steady state of a train propagated with $J_2$ over a rotating Earth, with the target on its ground track, so that every pass is overhead, and scored the ripple and the level at the nine points of the service disk (Section~\ref{sec:limb-darkening}). $\mathcal R(\Delta t)$ is not monotonic, so an interval can meet the limit although shorter ones do not, in a dip that fails once the timing of the reflectors changes. I therefore scanned 513 logarithmically spaced RAAN steps from $1.5^\circ$ to $0.01^\circ$ and used the robust interval, the longest for which every shorter interval also meets the limit.

\subsubsection{Drift and the dynamic range}
\label{sec:drift}
\label{sec:uncorrected-drift}

After dusk, the solar elevation at the target keeps sinking. At a time $\tau$ after the gate, it is
\begin{equation}
  \label{eq:solar-elevation}
  \begin{gathered}
  \sin\gammatarget(\tau)=\sin\phi\sin\delta_\odot+\cos\phi\cos\delta_\odot\cos H(\tau),\\
  H(\tau)=H_0+15^\circ\,\tau/1\,\mathrm h,
  \end{gathered}
\end{equation}
where $H$ is the Sun's hour angle and $H_0$ its value at the gate. As $\gammatarget$ falls, the term $-\sin e\sin\gammatarget$ of Eq.~\eqref{eq:fold-angle} grows, so the light rises through the servable window (Section~\ref{sec:results-drift}), which ends when the first reflector that serves the target enters Earth's shadow, and before dawn it falls toward the service gate in the same way. A detailed analysis of the drift is given in \ref{S-app:drift-mechanism}, and a prescription for mitigating it in \ref{app:secular-drift}. The mitigation, however, is only possible for a train designed to serve a single target at either dawn or dusk, so it is not applicable to the general constellation where the drift must be accepted. The mitigation is therefore not applied in this work and the drift's contribution to the dynamic range of lighting must be accounted for.

In addition to the drift over the service window, the reflectors that hold the level at the edge of the service disk give its aim point more light. To ensure consistent lighting of targets, I therefore cap the brightest light in the service disk by the dynamic range
\begin{equation}
  \label{eq:dynamic-range}
  D_{\mathrm{aim}}=\frac{\max E_{\mathrm{aim}}}{E_{\mathrm{aim},0}}\le2,
\end{equation}
with $E_{\mathrm{aim}}$ the light at the aim point, where a spot is brightest, maximized over every case that the constellation guarantees (Section~\ref{sec:service-common}), with the drift through the window added (below). $E_{\mathrm{aim},0}$ is the aim-point light at which the edge of the service disk just receives $E_0$. Under one train, at the service gate, the edge receives at least 0.80 times the aim-point spot average and the aim point 1.24 times it (Section~\ref{sec:flicker-spatial}), so $E_{\mathrm{aim},0}=(1.24/0.80)\,E_0\approx E_0/0.64$, and I use this ratio for every configuration. The limit lets the aim point rise to twice that, about 31\,lx ($3.1E_0$), more than the 1.5 times the class value that the P classes allow the average of a fixed installation, to leave room for the spread between cases and the drift through the window.

Every case is scored with the Sun at the service gate, so the drift only adds light, and it is therefore charged to the dynamic range. I bounded it by the drift allowance $\eta$, the largest rise of the peak light through the first hour, computed for one train on its own ground track over the latitudes, dates, and windows of the band (11.1--11.4\%, Section~\ref{sec:results-drift}) and applied to every configuration, so that at the gate the aim point may receive at most $2E_{\mathrm{aim},0}/(1+\eta)\approx1.80\,E_{\mathrm{aim},0}$, about $2.8\,E_0$, in any case.

\subsubsection{Several trains and the hand-off}
\label{sec:handoff}

A single train provides a target the most even lighting service that a configuration can offer. Its reflectors pass overhead in identical passes evenly spaced in time, so the ripple limit holds with relatively few reflectors per hour (Section~\ref{sec:results-ripple}), and the light is the same from pass to pass and, on a one-day RGT, from night to night. It serves only the targets on its ground track at one local time, however, and its planes must lie closer than $1^\circ$. With planes at least $1^\circ$ apart (Section~\ref{sec:closest-approach}), the satellites of one train pass a target at least 240\,s apart, longer than the ripple limit allows at any altitude (Section~\ref{sec:results-ripple}), so the general constellation lights a spot with the reflectors of several adjacent trains, each at its own offset from the target, whose passes interleave in time. This lets it space its planes widely and serve a target anywhere between two ground tracks, at the cost of passes that differ in duration and peak with the offset of each train and are not evenly spaced. Its light therefore varies with the target phase and the latitude, which the dynamic range bounds, and it needs a more sophisticated hand-off that compares the light of the reflectors.

For lighting, a target usually sees more lit reflectors above $e_{\min}$ than it needs, and the dynamic range forbids it to use them all, so a hand-off chooses which reflectors serve at any given instant. Since their passes differ, the reflectors nearest the middle of their pass are often not the brightest. Equal-light swaps compare the light of the reflectors at the aim point instead. The $n$ brightest lit reflectors serve. A serving reflector that sets or enters Earth's shadow gives way to the brightest waiting one, and a waiting reflector more than $1+\xi$ times as bright as the dimmest serving one replaces it. Each reflector serves for at least 10\,s, since each service begins and ends with a slew that sweeps the beam over the ground around the spot, and does not return within the same pass. The settings are $n$ from $N_{\mathrm{lit}}-2$ to $N_{\mathrm{lit}}$, $N_{\mathrm{lit}}$ being the fewest lit reflectors above $e_{\min}$ that the spot sees at any instant over the cases, $\xi$ of 0, 0.1, or 0.25, and reflectors lit for less than 30\,s of their pass kept or left out (\ref{app:layouts}). I take the swaps as perfect, that is, instantaneous and exactly timed, with no lit reflector held in reserve and no plane missing. \ref{app:layouts} compares them with other hand-offs.

\subsubsection{Optimizing configurations for the fewest satellites}
\label{sec:any-target-sizing}
\label{sec:general-constellation}

For each altitude, minimum elevation $e_{\min}$, and service window $t_{\mathrm s}$, I report the fewest satellites that serve one spot per target with the 54\,m reflector, among the candidates that pass a screen and then hold every constraint on a grid of verification cases. Configurations outside those searched (e.g., on a finer grid) may need fewer satellites, and a count can fail between the nodes of the grid (Section~\ref{sec:results-cities}). A test on drawn cities (Section~\ref{sec:drawn-cities}) checks the count between the nodes. 

The light that a configuration gives a spot depends on $\Delta\Omega$, $S$, and the shift, but not on $P$, which only sets how far the planes reach in RAAN (Section~\ref{sec:band}). For lighting, I searched, at each altitude, 15 plane spacings of the form $45^\circ/k$, which put $2k+1$ planes across $\pm45^\circ$, from $15^\circ$ to the floor of $1^\circ$, and 12 numbers of slots from 24 to 512, with and without the half-slot shift, with one satellite per slot, near a first estimate of the count (\ref{app:layouts} lists them).

Each configuration is screened on the cases where its light is lowest, specifically a target on the equator, where the ground tracks lie farthest apart (Eq.~\eqref{eq:offset-bound}), on the four dates of the equinoxes and solstices, at dusk and at dawn, and at two target phases, $\Delta\Lambda=0$ and $\Delta\Lambda=180^\circ/S$ ($90^\circ/S$ with a half-slot shift), halfway between two ground tracks. In each case, the light of every reflector that passes is computed at the nine points of the service disk every second over the steady, periodic pattern of the configuration, and the reflectors are handed over by the equal-light swaps. Each setting of the swaps (Section~\ref{sec:handoff}) makes a separate candidate, so a configuration gives up to 18 candidates. Since the level scales as $L^2$ and the ripple and the choice of serving reflectors do not, one evaluation gives each candidate a window of sizes, from the size at which the lowest light on the edge of the service disk over the cases is just $E_0$ to the size at which the brightest light at the aim point reaches $2E_{\mathrm{aim},0}/(1+\eta)$ (Section~\ref{sec:drift}). Since only the ratio of $L^2$ to $E_0$ enters, the window of sizes at 10\,lx is equally a range of levels that the candidate serves with a reflector of fixed size. A candidate whose ripple exceeds the limit anywhere in the service disk, or whose brightest aim-point light already exceeds that cap at the bottom of its window, has none. As a margin for the cases that it does not see, the screen asks for a ripple of at most 9\% and a level 7\% above $E_0$.

The 54\,m reflector takes the valid candidates whose window contains 54\,m, in order of their number of satellites. The first three whose closest approach is at least 1\,km (Section~\ref{sec:closest-approach}) are verified, in that order and at the full limits, at $38^\circ$\,S and every $10^\circ$ from $30^\circ$\,S to $50^\circ$\,N, on the four dates, at dusk and at dawn, and at eight target phases, with the window of sizes recomputed on this grid, and the final count is that of the first candidate that holds. If none holds, the three leave the search and the next three are verified, for at most five rounds. If no configuration searched holds the 54\,m reflector for 1\,h, it over-lights at that altitude, since it lies above every window, or so little below one that stacking satellites in each slot to reach the level (\ref{app:optimal-low}), which multiplies the light by a whole number, carries it past the upper limit.

For $t_{\mathrm s}=1$\,h, neither the screen nor the verification checks the full hour. Instead, both evaluate an unbroken sequence of planes with the target's Sun at the service gate ($\gamma = 0^{\circ}$ here), where no reflector in the cone is in Earth's shadow. For 2\,h, the night side of the cone enters the shadow late in the window, so the configurations are also checked with the shadow at the end of the window (Section~\ref{sec:two-hours}). The width of the constellation (Section~\ref{sec:band}) sets the planes, the outermost up to $\Delta\Omega$ inside its edge, and $\eta$ carries the drift.

\subsubsection{Testing the count on drawn cities}
\label{sec:drawn-cities}
\label{sec:draw}
\label{sec:tests}
\label{sec:methods-ranking}

I tested the count for one spot on targets that played no part in the sizing, 100 of the 5{,}598 urban centers with at least $10^5$ inhabitants within the lighting band, drawn with a fixed seed in bands of $10^\circ$ of latitude, in proportion to the number of centers in each and uniformly among the centers of each band. The list (Table~\ref{tab:esm-drawn-cities}) includes Seattle's urban center by chance. Each city is evaluated alone, as one spot at its latitude and target phase, under each configuration of Table~\ref{tab:main-low} at the four one-day RGTs and at 2{,}000\,km, on the four dates of the verification, at dusk and at dawn, so the test checks $T_1$ between the nodes of the verification grid. The several spots of a city are the subject of Sections~\ref{sec:spots} and~\ref{sec:assignment}.

\subsubsection{Multiple spots per target}
\label{sec:spots}

The constellation sized so far illuminates a single spot at any target within a latitude band, on every night of the year. Many targets, especially cities, require several spots illuminated at once (Section~\ref{sec:k-max}), and the light of all of the spots together must still meet the ripple limit across its area (Section~\ref{sec:assignment}).

To approximate the number of spots required for a target, I placed the spots for a target on a reference lattice. The aim points of these spots form a hexagonal lattice at the covering spacing $\sqrt3R_{\mathrm s}=1.65\,r_z$, which is the widest at which the service disks leave no gap. A closer lattice would serve nothing more and put more of each disk under the rippling edges of its neighbors (Section~\ref{sec:city-lattice}). Larger spacing is possible but leaves gaps in the coverage of the target. The lattice covers an area $A$ with
\begin{equation}
  \label{eq:k-max}
  K(A)=\left\lceil\frac{1.209\,A}{\pi R_{\mathrm s}^2}\right\rceil
\end{equation}
spots, $1.209=2\pi/3^{3/2}$ being the density of the hexagonal covering. The design city takes $K_{\max}(h)=K(254.9\,\mathrm{km}^2)$ spots. Eq.~\eqref{eq:k-max} is the density of the covering and holds for many spots. A compact target of few spots needs more, since two disks cannot cover a disk larger than either, so for few spots $K(A)$ is a lower bound and the outline of a real target decides, as Seattle's does (Section~\ref{sec:demo-one-target}). A placement that serves a city's population rather than its whole area can need fewer spots, since population concentrates in parts of a city (\ref{app:spot-placement}), as is demonstrated by the Seattle case study (Section~\ref{sec:demo-one-target}).

\subsubsection{Distributing satellites among spots}
\label{sec:assignment}
\label{sec:spot-light}

For targets with multiple spots, I define a scheme by which reflectors are assigned to specific spots. Each satellite carries one reflector and so serves at most one spot at a time. A spot is served during an interval when
\begin{enumerate}
\renewcommand{\labelenumi}{(\roman{enumi})}
\item each reflector serving it does so in one contiguous interval of its pass and stays aimed at it throughout, since re-pointing mid-pass puts a step into the light of two spots;
\item that reflector is above $e_{\min}$ and sunlit, and the spot is within its window ($\gammatarget\le\gammagate$, Section~\ref{sec:service-common});
\item the lowest illuminance is at least $E_0$ at every point of the service disk;
\item the ripple of the total light at a point, from every reflector that reaches it, including those that serve other spots, is at most $\mathcal R_0$ on the target's service disks, and on the rest of the target, ground that no spot serves, where the city's own lighting is taken as left on at the service level, $E_{\mathrm{amb}}=E_0$,
\begin{equation}
  \label{eq:flicker-ambient}
  \mathcal R_{\mathrm{amb}}=\frac{E_{\max}-E_{\min}}{E_{\max}+E_{\min}+2E_{\mathrm{amb}}}\le\mathcal R_0;
\end{equation}
\item the light at the aim point stays within the dynamic range, with the drift allowance; and
\item each spot's service is one contiguous window per dusk and per dawn.
\end{enumerate}

I share the satellites by cluster-slot assignment (Section~\ref{sec:layout}), in which the same cluster slot of every plane serves the same spot of a target. A cluster slot $\delta$ ahead of its slot flies a ground track shifted by $\delta$ in track phase, so each spot sees, through its own cluster slots, the configuration for one spot at a target phase shifted by $\delta$, and a target of $K(A)$ spots takes $T=K(A)\,T_1$ satellites, $T_1$ being the count for one spot. The cluster slots lie a whole number of steps apart on a grid of target phases, the coarsest grid, of at least eight phases per period (17 at 561.0\,km and 32 at 888.3\,km), on which they keep the closest approach of 1\,km. A target on the grid then has every spot on it, and the configuration is verified at every phase of the grid, as one spot is at eight (Section~\ref{sec:results-cities}). Plane interleaving, every $K$-th plane for each spot, would need $K$ times the planes, closer together than the floor allows at most altitudes.

The count $K(A)\,T_1$ judges each spot by its own light, whereas condition (iv) concerns the total. I therefore checked a city (Seattle) on an interior spot of the reference lattice and its six neighbors. An interior spot has the most neighbors, so it is the least favorable spot of any city that the lattice covers. The check runs at Seattle's latitude, at the equinoxes and solstices, at dusk and at dawn. I judged (iii) and (iv) everywhere in the spot's hexagon and (v) at the aim points, at every relative timing of the cluster slots, so that no coordination between spots is assumed. A constellation that passes this check lights without gaps, at that latitude, any city whose spots lie on the lattice. For one that fails, $K(A)\,T_1$ is a floor for a city whose spots have six neighbors, and a city of few spots is checked on its own outline, as Seattle is (Section~\ref{sec:demo-one-target}).

Only light that ripples more than the limit on its own can break it in the total. Light that meets $\mathcal R_0$ on its own cannot break it when added to other light that meets it, because the contrast of a sum of non-negative signals is at most the larger of their contrasts. The edge of a spot is such light, the ring outside its service disk, where the light comes and goes with the passes (Section~\ref{sec:flicker-spatial}). On the reference lattice, the aim points lie $1.65\,r_z$ apart, so part of every service disk lies in the rings of its neighbors at any $e_{\min}$, since an image is never smaller than the zenith spot. How much a neighbor's ring ripples depends on how many reflectors serve the neighbor at once, $n$. Each serving reflector puts one image into the ring, and the images enter and leave about independently, so the excursion of the ring's light grows about as $\sqrt n$ while its level grows as $n$. The ripple that a neighbor adds therefore falls about as $1/\sqrt n$ (Section~\ref{sec:city-lattice}).

\subsection{Energy}
\label{sec:service-energy}

Energy is sized differently from lighting. Lighting holds a minimum in time at every point of the service disk and a ceiling on the brightest light, so a hand-off must choose which reflectors serve, and its count comes from a search over configurations, each propagated and verified case by case (Section~\ref{sec:general-constellation}). Energy holds a mean over the window at the aim point with no ceiling, so every lit reflector above $e_{\min}$ serves, and the mean light grows with the number of reflectors in view. Its count therefore follows in closed form from the density of satellites across the width of the constellation (Section~\ref{sec:energy-count}), and propagated configurations serve only to check it and to find the fewest reflectors in view that hold the ripple limit.

\subsubsection{Level and the gain of a solar farm}
\label{sec:energy-level}

The level for energy, in horizontal irradiance, spans the range from $E_0=100$ to 1{,}000\,W\,m$^{-2}$ that solar power and agriculture can use. The upper end is about full sunlight at the ground and the irradiance of the standard test conditions of photovoltaic modules. The lower end is a tenth of it and the lowest irradiance at which IEC 61853-1 rates their power \cite{iec61853-1}. Below it, a module also converts a smaller fraction of the light \cite{mavromatakis2017lowirradiance}. For crops, nearly half of the energy of 100\,W\,m$^{-2}$ falls in the photosynthetically active band, which at 4.57\,\textmu mol\,J$^{-1}$ \cite{thimijan1983lightunits} gives about 200\,\textmu mol\,m$^{-2}$\,s$^{-1}$ of photons, a tenth of those of full sunlight and within the 50 to 250\,\textmu mol\,m$^{-2}$\,s$^{-1}$ to which greenhouse lamps raise the light when daylight falls short \cite{vaniersel2017adaptive}. Reflect Orbital's roadmap for its energy service plans 50\,W\,m$^{-2}$ for 20\,min in 2030, which it expects to raise the capacity factor of a solar farm by 1\%, and 300\,W\,m$^{-2}$ for 3\,h by 2035, which it expects to raise it by 20\%. Its website offers up to 500\,W\,m$^{-2}$ for up to 5\,h \cite{ReflectOrbitalWebsite}.

At a solar farm, I measure the level by what it adds to the yearly output. The rating of a farm already contains the efficiency of its modules, since 1\,kW of rated panels delivers 1\,kW in 1{,}000\,W\,m$^{-2}$ of sunlight, so 100\,W\,m$^{-2}$ for 1\,h would deliver 0.1\,kWh per rated kW if the plant lost nothing. I take the plant to deliver 0.8 of this, its performance ratio, since a module keeps about 0.95 of its efficiency at 100\,W\,m$^{-2}$ \cite{mavromatakis2017lowirradiance} and the rest of the plant loses about 15\%, and the added energy then grows in proportion to the level. The panels are taken to receive the level itself, whatever their mount and wherever the reflectors stand in the sky, and only clear windows are credited (Section~\ref{sec:cloud-cover}), which at the farms of at least 100\,MW within the band are 44\% of the windows, weighted by capacity. The gain of a farm is this energy as a share of the yearly output that the Photovoltaic Geographical Information System (PVGIS) of the European Commission \cite{pvgis53} gives it, on trackers and on fixed mounts. A reflector serves one target at a time, so of the farms close enough to share a cone, only one is served at once (Section~\ref{sec:high-level}), and I choose the served farms for the most capacity.

I require the level to maintain the mean over each window at the aim point, within the ripple limit of Section~\ref{sec:service-common} and no ceiling, for one spot per target (Section~\ref{sec:k-max}), from $31^\circ$\,S to $45^\circ$\,N (Section~\ref{sec:band}). The count grows in proportion to the level (Section~\ref{sec:energy-count}), so I give it at the two ends of the range, 100 and 1{,}000\,W\,m$^{-2}$ (Table~\ref{tab:glance}), and the count at any level between follows from them.

\subsubsection{Number of satellites required}
\label{sec:energy-count}

The level of energy is a mean with no ceiling, so every lit reflector above $e_{\min}$ serves for the whole of its pass, without a hand-off or a window of sizes, and the mean light at a target is proportional to the number of satellites per degree of RAAN. The count is the density that gives $E_0$, spread evenly across the width of the constellation and along each plane. Each satellite on the equator, where the planes lie farthest apart, stands for an area $\Delta\Omega\sin i$ times its spacing along the ground track, so holding $n_{\mathrm{cone}}$ reflectors in the cap of half-angle $\lambda$ takes
\begin{equation}
  \label{eq:high-closed-form}
  T\approx\frac{n_{\mathrm{cone}}}{s},\qquad s=\frac{2\pi(1-\cos\lambda)}{2\Delta\Omega_{1/2}\cdot2\pi\sin i},
\end{equation}
with $s$ the share of the satellites in view and $\Delta\Omega_{1/2}$ in radians. Every input is known in closed form or by one explicit rule, the inclination of Eq.~\eqref{eq:sso-inclination}, $\lambda$ (Section~\ref{sec:emin}), the width of the constellation (Section~\ref{sec:band}), and the light of one beam. The reflectors needed in the cone at any instant are the level over the light that one beam gives the aim point, averaged over the cap and over every azimuth from the Sun (Section~\ref{sec:results-in-view}), $n_{\mathrm{cone}}=E_0 / \langle E\rangle$, where
\begin{equation}
  \label{eq:n-cone}
  \begin{aligned}
  \langle E\rangle&=\frac{1.24}{1-\cos\lambda}\int_{\cos\lambda}^{1}\chi(e)\,\frac{S_\odot A_{\mathrm m}\rho}{A_{\mathrm{im}}(e)}\\
  &\qquad\times\Bigl\langle\cos\frac{\psi}{2}\Bigr\rangle\,\mathrm d(\cos\beta),
  \end{aligned}
\end{equation}
and the integrand is the spot average of Eq.~\eqref{eq:irradiance} at the elevation $e$ of a reflector at the Earth-central angle $\beta$ (Fig.~\ref{fig:reflector-geometry}a), with its fold factor averaged over every azimuth from the Sun, and 1.24 is the aim point's factor (Section~\ref{sec:limb-darkening}). At the gate, that fold factor is a complete elliptic integral, $\langle\cos(\psi/2)\rangle=(2/\pi)\sqrt{(1+k)/2}\,E\bigl(2k/(1+k)\bigr)$, $E$ the complete elliptic integral of the second kind of parameter $2k/(1+k)$ and $k=\cos e$, and the integral is taken by five-point Gauss--Legendre quadrature, which the script of \ref{app:n-cone-script} carries out for any altitude, $e_{\min}$, level, and size within the scope. The count grows in proportion to the level and as $(54\,\mathrm m/L)^2$ with the size of the reflector, so the reflector area that a level needs, $TL^2/E_0$, does not depend on the size. The counts I report for energy are those of Eq.~\eqref{eq:high-closed-form}. Taken at the service gate, the dimmest instant, they are cautious for a mean over the window (Section~\ref{sec:high-level}). A reference configuration propagated at each altitude, with every lit reflector serving and the Sun at the gate, in its least favorable case at latitudes of $31^\circ$\,S, $15^\circ$\,S, $0^\circ$, $15^\circ$\,N, $30^\circ$\,N, and $45^\circ$\,N, on the four dates, in both windows, and at two target phases, gives counts within 1.2\% of them at $e_{\min}$ of $30^\circ$, $45^\circ$, and $60^\circ$ and for 1 and 2\,h.

For energy, I apply the ripple limit at the aim point as a condition on its lowest light, which must stay at least $1-\mathcal R_0=0.90$ of the mean light there. I call this condition the guard. For a light that varies symmetrically about its mean, it is the same as Eq.~\eqref{eq:flicker}, and whether it holds depends on how evenly the planes and slots fill the cone. Each reflector serves at full light until it sinks below $e_{\min}$, so the light drops as it leaves the cone, and too few reflectors in the cone cannot hold the guard with any configuration. Many reflectors cross the edge of the cone at once, so the $1/(2n-1)$ of Section~\ref{sec:service-common} does not apply, and I took the fewest that hold it, $n_{\mathcal R}$, from propagated configurations of even tiles (the plane spacing across the ground track equal to the spacing of the slots along it, or the hexagonal tile of the half-slot shift) with 4 to 50 reflectors in the cone, in the screens' own cases at eight target phases. The count is then $\max(n_{\mathrm{cone}},n_{\mathcal R})/s$.

The count is a density across the width of the constellation, so it takes neither the spacing of the planes, as long as they keep the guard, nor the closest approach. Unlike for lighting, whose configurations fix the planes and the phasing of their slots and keep a closest approach of 1\,km (Sections~\ref{sec:layout} and~\ref{sec:closest-approach}), I do not construct an operationally plausible constellation for energy beyond the reference configuration that checks the count. The counts take the light of the nominal altitude for every satellite.

\section{Results}
\label{sec:results}

The results follow the order of the Methods, first what both services share, the reflectors in view and the width of the constellation (Section~\ref{sec:results-band}), then lighting, from one train to a constellation (Sections~\ref{sec:one-pass} to~\ref{sec:results-cities}), and energy (Section~\ref{sec:high-level}), followed by two hours of service (Section~\ref{sec:two-hours}) and the sensitivities of the counts (Section~\ref{sec:results-sensitivities}). Table~\ref{tab:glance} collects the main numbers.

\begin{table*}[tbp]
\centering
\caption{Results at a glance and the fewest satellites of the general constellation with the 54\,m reflector, for the service window $t_{\mathrm s}$ of each row (1 or 2\,h) after dusk and before dawn every night, $e_{\min}=45^\circ$, and planes at least $1^\circ$ apart. The shortest window is the longest service that Earth's shadow allows on every night from $38^\circ$\,S to $50^\circ$\,N. Lighting meets the constraints of Table~\ref{tab:services} on the verification grid. The counts of the design city (254.9\,km$^2$) judge each spot by its own light and are floors below 2{,}000\,km (Section~\ref{sec:city-lattice}). Energy is Eq.~\eqref{eq:high-closed-form} and grows in proportion to the level. A reflector of size $L$ needs $(54\,\mathrm m/L)^2$ times the satellites. \ref{app:layouts} gives the configurations of the 1\,h counts of lighting. --, no 2\,h below 1{,}045\,km. $^a$\,54\,m over-lights at 500\,km. $^b$\,No configuration searched holds 2\,h, the night side of the cone being in Earth's shadow late in the window (Section~\ref{sec:two-hours}).}
\label{tab:glance}
\label{tab:main-low}
\label{tab:general-size}
\label{tab:main-high}
\footnotesize
\setlength{\tabcolsep}{3pt}
\begin{tabular}{@{}llrrrrrrrl@{}}
\toprule
 & & \multicolumn{7}{c}{$h$ (km)} & \\
\cmidrule(lr){3-9}
 & & 500 & 561.0 & 888.3 & 1{,}110.8 & 1{,}257.1 & 1{,}676.5 & 2{,}000 & Section \\
\midrule
\multicolumn{10}{@{}l}{\textit{The spot and the window}}\\
\multicolumn{2}{@{}l}{Zenith spot diameter (km)} & 4.7 & 5.2 & 8.3 & 10.3 & 11.7 & 15.6 & 18.6 & \ref{sec:spot-size} \\
\multicolumn{2}{@{}l}{Spots of the design city, $K_{\max}$} & 21 & 16 & 7 & 5 & 4 & 2 & 2 & \ref{sec:k-max} \\
\multicolumn{2}{@{}l}{Shortest window (h)} & 1.39 & 1.48 & 1.85 & 2.06 & 2.18 & 2.47 & 2.66 & \ref{sec:results-band} \\
\addlinespace
\multicolumn{10}{@{}l}{\textit{Lighting, 10\,lx, $38^\circ$\,S to $50^\circ$\,N}}\\
\multicolumn{2}{@{}l}{Reflectors serving at once, $n$} & $^a$ & 3 & 6 & 10 & 14 & 24 & 35 & \ref{sec:low-level} \\
\multirow{2}{*}{Satellites, one spot, $T_1$} & 1\,h & $^a$ & 3{,}723 & 2{,}688 & 2{,}720 & 2{,}944 & 3{,}616 & 4{,}000 & \ref{sec:low-level} \\
 & 2\,h & -- & -- & -- & $^b$ & 4{,}640 & 4{,}128 & 4{,}320 & \ref{sec:low-level} \\
\addlinespace[2pt]
\multirow{2}{*}{Satellites, design city, $T_K$} & 1\,h & $^a$ & 59{,}568 & 18{,}816 & 13{,}600 & 11{,}776 & 7{,}232 & 8{,}000 & \ref{sec:results-cities} \\
 & 2\,h & -- & -- & -- & $^b$ & 18{,}560 & 8{,}256 & 8{,}640 & \ref{sec:two-hours} \\
\addlinespace
\multicolumn{10}{@{}l}{\textit{Energy, millions of satellites, $31^\circ$\,S to $45^\circ$\,N}}\\
\multirow{2}{*}{100\,W\,m$^{-2}$} & 1\,h & 0.85 & 0.88 & 1.08 & 1.23 & 1.33 & 1.67 & 1.97 & \ref{sec:high-level} \\
 & 2\,h & -- & -- & -- & 1.57 & 1.67 & 1.99 & 2.26 & \ref{sec:high-level} \\
\addlinespace[2pt]
\multirow{2}{*}{1{,}000\,W\,m$^{-2}$} & 1\,h & 8.54 & 8.85 & 10.76 & 12.28 & 13.35 & 16.72 & 19.71 & \ref{sec:high-level} \\
 & 2\,h & -- & -- & -- & 15.68 & 16.72 & 19.92 & 22.60 & \ref{sec:high-level} \\
\bottomrule
\end{tabular}
\end{table*}

\subsection{What both services share}
\label{sec:results-band}

\subsubsection{Reflectors in view}
\label{sec:results-in-view}
\label{sec:demo-one-beam}

At zenith, with the target at the gate ($\gammatarget=\gammagate$) and a clear sky, one beam of the 54\,m reflector delivers a spot-average illuminance of 9.3\,lx at 500\,km and 0.58\,lx at 2{,}000\,km (Table~\ref{tab:cone-count}), and 1.24 times that at the aim point. The reflected power of a reflector is fixed while the area of its image grows as $h^2$, so a reflector of fixed size gives less light the higher it flies.

The level fixes how many reflectors must be in view of a target at once. Averaged over the cone above $45^\circ$, a beam gives 0.57--0.61 of its spot average at zenith, and the lowest point on the edge of the service disk receives 0.94--0.96 of this cone average at any instant. Under a train, the edge receives less, since it also loses light between passes (Section~\ref{sec:flicker-spatial}). Lighting requires 2 reflectors of 54\,m in the cone at 500\,km to 30 at 2{,}000\,km, and energy from 1{,}487 to 21{,}967 (Table~\ref{tab:cone-count}, which also gives the counts at zenith and at $e_{\min}$ of $30^\circ$ and $60^\circ$). For a reflector of fixed size, the count grows about as $h^2$.

\begin{table*}[tbp]
\centering
\caption{What both services share, for the 54\,m reflector with the target at the gate ($\gammatarget=\gammagate$), at 1\,AU, under a clear sky, and at $e_{\min}=45^\circ$ unless stated. The coverage of a train is the ground radius of its cone, and one reflector at zenith gives a spot average. The reflectors in view are the fewest that give the level, all at zenith or each with one reflector's light averaged over the cone, judged for energy at the aim point and for lighting at the lowest point on the edge of the service disk, or on the spot average at zenith. $\Delta\Omega_{1/2}$ is the half-width of the constellation (Section~\ref{sec:results-width}), and the planes are the most that lighting's holds at least $1^\circ$ apart (the 4.00\,h at 1{,}257.1\,km is 3.998\,h, just under $60^\circ$). --, no 2\,h below 1{,}045\,km.}
\label{tab:cone-count}
\footnotesize
\setlength{\tabcolsep}{3pt}
\begin{tabular}{@{}ll rrrrrr@{}}
\toprule
 & & \multicolumn{6}{c}{$h$ (km)} \\
\cmidrule(l){3-8}
 & & 500 & 561.0 & 888.3 & 1{,}257.1 & 1{,}676.5 & 2{,}000 \\
\midrule
\multicolumn{2}{@{}l}{Coverage of a train ($\pm$km)} & 448 & 497 & 739 & 979 & 1{,}219 & 1{,}384 \\
\multicolumn{2}{@{}l}{One reflector at zenith (lx)} & 9.3 & 7.4 & 3.0 & 1.5 & 0.83 & 0.58 \\
\addlinespace
\multicolumn{8}{@{}l}{\textit{Reflectors in view}}\\
10\,lx & Zenith & 2 & 2 & 4 & 7 & 13 & 18 \\
 & $e_{\min}=60^\circ$ & 2 & 2 & 5 & 10 & 18 & 25 \\
 & $e_{\min}=45^\circ$ & 2 & 3 & 7 & 12 & 22 & 30 \\
 & $e_{\min}=30^\circ$ & 4 & 4 & 10 & 18 & 31 & 43 \\
\addlinespace
100\,W\,m$^{-2}$ & Zenith & 844 & 1{,}062 & 2{,}662 & 5{,}331 & 9{,}480 & 13{,}492 \\
 & $e_{\min}=60^\circ$ & 1{,}069 & 1{,}343 & 3{,}344 & 6{,}648 & 11{,}740 & 16{,}625 \\
 & $e_{\min}=45^\circ$ & 1{,}487 & 1{,}864 & 4{,}576 & 8{,}976 & 15{,}646 & 21{,}967 \\
 & $e_{\min}=30^\circ$ & 2{,}566 & 3{,}190 & 7{,}548 & 14{,}341 & 24{,}296 & 33{,}506 \\
\addlinespace
1{,}000\,W\,m$^{-2}$ & Zenith & 8{,}432 & 10{,}615 & 26{,}616 & 53{,}302 & 94{,}797 & 134{,}912 \\
 & $e_{\min}=60^\circ$ & 10{,}682 & 13{,}428 & 33{,}431 & 66{,}478 & 117{,}392 & 166{,}247 \\
 & $e_{\min}=45^\circ$ & 14{,}870 & 18{,}638 & 45{,}751 & 89{,}756 & 156{,}458 & 219{,}669 \\
 & $e_{\min}=30^\circ$ & 25{,}652 & 31{,}896 & 75{,}473 & 143{,}401 & 242{,}954 & 335{,}054 \\
\addlinespace
\multicolumn{8}{@{}l}{\textit{Width of the constellation, $\Delta\Omega_{1/2}$ (h of LTAN)}}\\
Lighting & 1\,h & 3.17 & 3.23 & 3.59 & 4.00 & 4.49 & 4.91 \\
 & 2\,h & -- & -- & -- & 4.76 & 5.09 & 5.37 \\
Energy & 1\,h & 2.73 & 2.77 & 3.05 & 3.40 & 3.81 & 4.16 \\
 & 2\,h & -- & -- & -- & 4.26 & 4.54 & 4.77 \\
\addlinespace[2pt]
Planes, lighting & 1\,h & 95 & 97 & 107 & 119 & 135 & 147 \\
 & 2\,h & -- & -- & -- & 143 & 153 & 161 \\
\bottomrule
\end{tabular}
\end{table*}

\subsubsection{Width of the constellation}
\label{sec:results-width}

To serve every target of a latitude band on every night, a constellation needs planes across a width in RAAN, because one train serves only the targets on its own ground track at one local time (Section~\ref{sec:band}). For $t_{\mathrm s}=1$\,h, the half-width grows with altitude, from 3.17 to 4.91\,h of LTAN for lighting and from 2.73 to 4.16\,h for energy between 500 and 2{,}000\,km (Table~\ref{tab:cone-count}). The constellation is as wide as the farthest plane from the central plane that any target needs, and which part of a service needs that plane depends on where the target's gate falls. Where the gate falls before 18:00 in mean local time at dusk or after 06:00 at dawn, the first minutes of service need the farthest plane. The further hours lie closer to the central plane, so the need does not grow with $t_{\mathrm s}$. Where it falls after 18:00 at dusk or before 06:00 at dawn, each further hour needs planes 1\,h of LTAN farther out.

For $t_{\mathrm s}=1$\,h, a target whose gate falls before 18:00 at dusk or after 06:00 at dawn sets the width. It lies on the northern edge of the latitude band at dusk in December, at $50^\circ$\,N on 12 December for lighting and at $45^\circ$\,N on 10 December for energy. At $50^\circ$\,N, the gate then falls 2.14\,h before 18:00, on the day of the earliest sunset in mean local time, which precedes the solstice because of the equation of time. The exception is energy at 500 and 561.0\,km, whose width is set at $31^\circ$\,S at dawn on 3 December, where the gate falls before 06:00. The half-width includes the reach of the cone, 0.27 to 0.86\,h of LTAN on the equator from 500 to 2{,}000\,km and 1.02 to 2.77\,h toward earlier mean local time at $50^\circ$\,N. With planes at least $1^\circ$ apart, lighting's constellation holds at most 95 to 147 planes. For $t_{\mathrm s}=2$\,h, a target whose gate falls before 06:00 at dawn sets the width instead, on the southern edge in the southern summer, and the second hour widens the half-width by 0.5 to 0.9\,h. The latitude bands of 90 and 99\% of the targets (Section~\ref{sec:other-checks} and Fig.~\ref{S-fig:band}c, d in the ESM) move the edges but not the cases. A later gate makes every target's gate later at dusk and earlier at dawn, so that from $-3^\circ$ the southern edge at dawn sets the width already for 1\,h (Section~\ref{sec:results-sensitivities}).

Fig.~\ref{fig:coverage-seasonal} (Section~\ref{sec:terminator-constellations}) shows the steady light of this constellation through the year, shaded by the hour from the gate, its first hour the 1\,h service, with the planes of the chosen lighting configuration at 888.3\,km. \ref{app:seasons-altitudes} shows it at the other altitudes. A target near $50^\circ$\,N, once the constellation reaches it at its gate in December, keeps the steady light for hours, until Earth's shadow ends it, whereas at $38^\circ$\,S, where the gate at dawn falls before 06:00, the steady light barely outlasts the hour. The central planes are eclipsed over the northern high latitudes from about November to February, which does not reduce the service, because any sunlit satellite over a target can serve it, whichever plane it belongs to.

A dusk-ascending constellation would need 0.92--0.97\,h more at each one-day RGT (4.56\,h for lighting at 888.3\,km, against 3.59\,h). In it, the northern edge sets the width at dusk in June, where the gate falls after 18:00 and the reach extends toward later mean local time, so each further hour of service widens the constellation by an hour of LTAN. The dawn-ascending constellation moves this case to the southern edge, which both latitude bands keep 12--14$^\circ$ closer to the equator. No other arrangement that I tried, with the center off 06:00, with separate planes for each window, or for one window alone, narrows the constellation by more than 5\%. Planes tilted with the Sun's declination would narrow the constellation, and with it the count, by 26--35\%. Holding their LTAN, however, costs 52--137\,km\,s$^{-1}$ a year, far more than the 2.4--6.8\,km\,s$^{-1}$ that a reflector of 20\,g\,m$^{-2}$ supplies as a solar sail \cite{Viale2023referenceArchtictureSBSP}, so the planes stay sun-synchronous.

\subsubsection{Duration of the serviceable window}
\label{sec:results-shadow}

Earth's shadow sets a hard limit on $t_{\mathrm s}$. A service can last only while the target is dark and a satellite overhead is still sunlit, and higher orbits stay sunlit longer. With the shadow widened by the atmosphere of Section~\ref{sec:methods-frames}, the shortest such window over the year, counted from the gate, lies on the equator at the equinoxes, where the Sun sinks vertically. It lasts about as long as the Sun takes to sink by the dip of the grazing ray from the orbit, $t_{\max}\approx\arccos[(R_\oplus+50\,\mathrm{km})/(R_\oplus+h)]/(15^\circ\,\mathrm h^{-1})$, from 1.39\,h at 500\,km to 2.66\,h at 2{,}000\,km (Table~\ref{tab:glance}), and it holds for every latitude band that contains the equator. A service of 1\,h is therefore possible at every altitude. One of 2\,h on every night needs $h\ge(R_\oplus+50\,\mathrm{km})\sec30^\circ-R_\oplus=1{,}045$\,km (987\,km without the atmosphere), and one of 3\,h at least 2{,}713\,km, beyond the scope.

These conditions concern the satellite overhead. The reflectors that serve a target fill its cone, whose night-side edge enters the shadow about $\lambda/(15^\circ\,\mathrm h^{-1})$ earlier, 0.27\,h at 500\,km and 0.83\,h at 2{,}000\,km for $e_{\min}=45^\circ$. The whole cone therefore stays sunlit through 1\,h at every altitude, but through 2\,h at none in the scope (Section~\ref{sec:two-hours}). Section~\ref{sec:two-hours} gives what a longer window costs. Away from the equator, the windows are longer (Fig.~\ref{fig:one-train-every-night}b), and 2\,h on every night is possible from 511\,km at $45^\circ$\,N. Both latitude bands hold the equator, however, so it sets their limit.

A service through the whole night needs much higher orbits, whatever the constellation and the latitude band (Section~\ref{sec:deep-night}). On every night, some target of the latitude band lies on the axis of Earth's shadow at local midnight, where only a satellite at the edge of the cone can be lit. Such a satellite is sunlit only from 5{,}585\,km at $e_{\min}=30^\circ$, 7{,}951\,km at $45^\circ$, and 12{,}276\,km at $60^\circ$ (2{,}677\,km on the horizon).

\subsection{One train, one target}
\label{sec:one-pass}

One train of 54\,m reflectors lights one target for an hour with 80 to 225 satellites on the nights whose window falls at its local time, and with 120 to 840 on every night of the year (Sections~\ref{sec:results-level} and~\ref{sec:results-every-night}). One train is the build-up case of Section~\ref{sec:baseline-phasing}. It passes over a target on its own ground track in identical passes, on a one-day RGT at the same local time on every night, so its service is steady from pass to pass and predictable from night to night. A train reaches $\pm448$\,km from its ground track at 500\,km and $\pm1{,}384$\,km at 2{,}000\,km (Table~\ref{tab:cone-count}), so a target between two ground tracks is lit by the trains on both sides (Section~\ref{sec:track-phase}).

A pass above $e_{\min}$ lasts from 2.4\,min at 561.0\,km to 7.3\,min at 1{,}676.5\,km, so an hour of service needs a succession of reflectors. A reflector on the side away from the Sun loses less to the fold (Eq.~\eqref{eq:fold-angle}), so a pass east of the target at dusk, or west of it at dawn, delivers up to 3\% more radiant exposure than an overhead pass (\ref{S-app:sun-side} and Fig.~\ref{fig:sun-side}).

\subsubsection{Ripple and revisit interval}
\label{sec:results-ripple}

At the robust interval, the ripple limit asks for 68.3 reflectors per hour of service over a spot at 561.0\,km and 21.9 at 1{,}676.5\,km (Table~\ref{tab:flicker-spacing}). Under the scheduled hand-off, $n=2$ of them serve at once, and about 2.7 are above $e_{\min}$ at every altitude. The interval is 1.0--2.9\% shorter at $45^\circ$ latitude than on the equator. Each plane of a train adds one satellite that passes over a spot on its ground track. A train that serves that spot for $t_{\mathrm s}$ in one window therefore needs $t_{\mathrm s}N_{\mathrm h}+n$ satellites, those of the window and the $n$ that serve across its start and its end. For 1\,h of ripple-limited reflectors, that is about 70 at 561.0\,km and 24 at 1{,}676.5\,km. Its planes would lie $\Delta\Omega^\star=0.22$--$0.68^\circ$ apart, closer than the general constellation allows (Section~\ref{sec:closest-approach}).

\begin{figure*}[tbp]
\centering
\includegraphics[width=\textwidth]{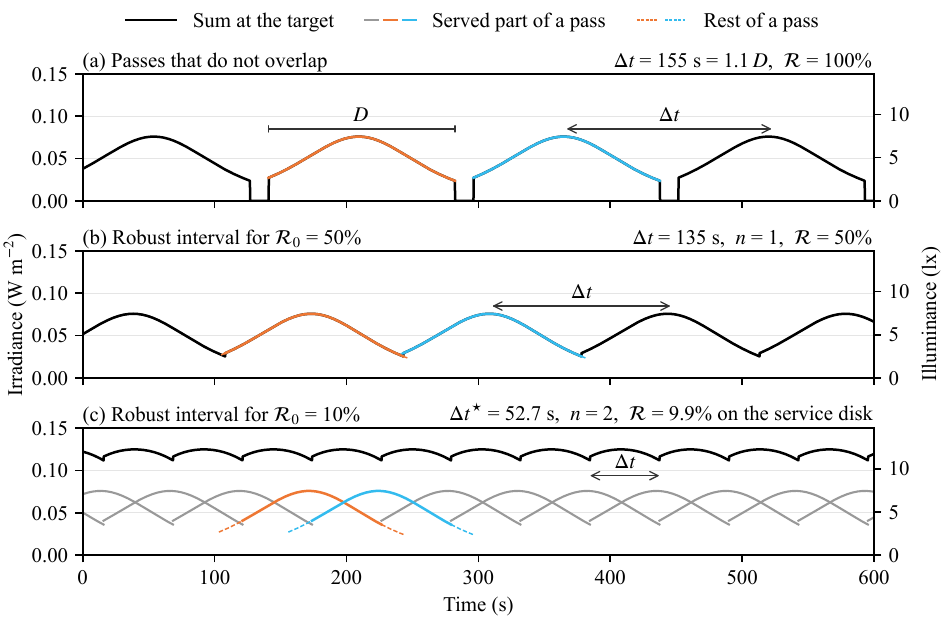}
\caption{Ripple reduction by phasing, for one train of 54\,m reflectors over a target on the equator at 561.0\,km, with overhead passes, $e_{\min}=45^\circ$, and $\gammatarget=\gammagate$ (Table~\ref{tab:flicker-spacing}). Light at the aim point as a spot average, the sum in black and the served part of each pass in gray, with two successive passes in orange and cyan (dashed where they are not served). Here $D$ is the duration of a pass above $e_{\min}$. (a) Passes that do not overlap, each served whole. (b, c) The scheduled hand-off at the robust interval of a ripple limit of 50 and 10\%.}
\label{fig:flicker-reduction}
\end{figure*}

The ripple comes from where each pass is cut, not from the shape of the whole pass. Served whole above $e_{\min}$, each pass begins and ends at its dimmest light (Fig.~\ref{fig:flicker-reduction}a). With each reflector switched at full brightness where it crosses $e_{\min}$, a ripple limit of 10\% at $45^\circ$ needs 77 reflectors per hour at 561.0\,km. Under the schedule, each reflector serves only for $n\Delta t$ about the middle of its pass, where the reflector that joins and the one that leaves give nearly equal light, and 68.3 suffice. The sum of $n$ such cut passes rises and falls once per interval (Fig.~\ref{fig:flicker-reduction}c). The cut is physical. A reflector can only point its spot at a target or away from it, so it enters and leaves service by slewing the spot across the ground. The instantaneous hand-off used here does not model the slews and is the favorable case (Section~\ref{sec:discussion}). The ripple limit and $e_{\min}$ matter as much as the rule of the hand-off. Doubling $\mathcal R_0$ multiplies the reflectors per hour by 0.72, and lowering $e_{\min}$ to $30^\circ$ by 0.69--0.76 (Table~\ref{tab:flicker-sensitivity}; a sensitivity only, since lighting at $30^\circ$ is not sized, Section~\ref{sec:service-common}).

\begin{figure*}[tbp]
\centering
\includegraphics[width=\textwidth]{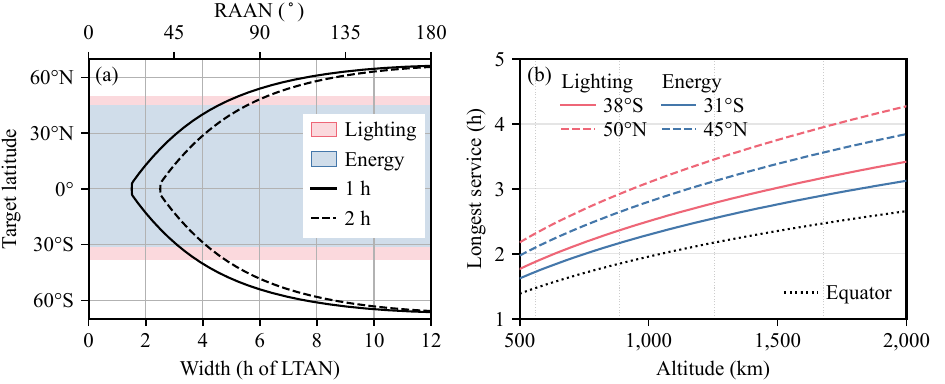}
\caption{(a) Width of the constellation of one train that serves one target for $t_{\mathrm s}=1$\,h (solid) and 2\,h (dashed) on every night of the year, against the target's latitude, over the latitude bands of lighting (red) and energy (blue). The width, the shift of the gate's mean local time over the year plus the window, does not depend on the altitude, and a train needs $T\approx\text{width}\times N_{\mathrm h}+n$ satellites (Table~\ref{tab:flicker-spacing}). The 2\,h curve holds only where Earth's shadow allows 2\,h (b). (b) Longest service on every night against altitude, from the gate until the satellite overhead enters Earth's shadow, with the grazing ray clearing an atmosphere 50\,km high \cite{Robertson2015penumbra}, at the equator (dotted) and the southern (solid) and northern (dashed) edges of both latitude bands. Gray vertical lines mark the one-day RGTs.}
\label{fig:shadow-window}
\label{fig:one-train-every-night}
\end{figure*}

\begin{table*}[tbp]
\centering
\caption{Ripple-limited rate of reflectors over one spot, and that of the 54\,m reflector, for overhead passes on the equator ($e_{\min}=45^\circ$, $\mathcal R_0=10\%$ over the service disk, $\gammatarget=\gammagate$, 1\,AU). $\Delta t^\star$ is the robust revisit interval, $\Delta\Omega^\star$ its RAAN step, $N_{\mathrm h}$ the reflectors per hour of service, and $E_\times$ the lowest aim-point spot average of the 54\,m reflector at $\Delta t^\star$. The 54\,m columns give $N_{\mathrm h}$ and the reflectors serving at once, $n=\lfloor D/\Delta t\rfloor$ (2 at $\Delta t^\star$), of one train that holds 10\,lx over the service disk. The drift is the largest rise of the peak from the gate ($38^\circ$\,S to $50^\circ$\,N, equinoxes and solstices, dusk and dawn) over the first hour, the first 2\,h where Earth's shadow allows them, and the whole servable window.}
\label{tab:flicker-spacing}
\footnotesize
\setlength{\tabcolsep}{4pt}
\begin{tabular}{@{}r rrrr rr rrr@{}}
\toprule
 & & & & & \multicolumn{2}{c}{54\,m} & \multicolumn{3}{c}{Drift (\%)} \\
\cmidrule(lr){6-7}\cmidrule(l){8-10}
$h$ (km) & $\Delta t^\star$ (s) & $\Delta\Omega^\star$ ($^\circ$) & $N_{\mathrm h}$ (h$^{-1}$) & $E_\times$ (lx) & $N_{\mathrm h}$ (h$^{-1}$) & $n$ & 1\,h & 2\,h & Whole \\
\midrule
 500 &  46.8 & 0.195 & 76.9 & 13.8 &  76.9 &  2 & 11.4 & -- & 16.1 \\
 561.0 &  52.7 & 0.220 & 68.3 & 11.0 &  76.9 &  3 & 11.4 & -- & 16.8 \\
 758.8 &  72.1 & 0.300 & 49.9 &  6.00 &  89.9 &  4 & 11.3 & -- & 18.9 \\
 888.3 &  85.2 & 0.355 & 42.3 &  4.37 &  96.3 &  6 & 11.3 & -- & 20.1 \\
1{,}110.8 & 106.7 & 0.445 & 33.7 &  2.81 & 116.0 &  9 & 11.2 & 20.9 & 21.7 \\
1{,}257.1 & 121.2 & 0.505 & 29.7 &  2.20 & 133.1 & 12 & 11.2 & 20.9 & 22.5 \\
1{,}509.6 & 147.5 & 0.615 & 24.4 &  1.52 & 152.7 & 16 & 11.2 & 20.8 & 24.2 \\
1{,}676.5 & 164.3 & 0.685 & 21.9 &  1.24 & 168.4 & 20 & 11.1 & 20.8 & 24.7 \\
2{,}000 & 196.0 & 0.817 & 18.4 &  0.87 & 197.0 & 28 & 11.1 & 20.8 & 26.4 \\
\bottomrule
\end{tabular}
\end{table*}

\subsubsection{The service disk}
\label{sec:flicker-spatial}

The ripple limit and the level hold at the aim point, but not at every distance from it, since a point beyond $r_z$ misses the near-overhead part of every pass (Section~\ref{sec:limb-darkening}). Computed point by point out to $2r_z$ with the limb-darkened profile (Fig.~\ref{fig:reflector-geometry}c), the light is the same at the four one-day RGTs in units of $r_z$, and both the lowest light and the ripple worsen outward. The ripple rises from 4.5--4.8\% at the aim point to 9.9--10.0\% at $0.95\,r_z$ and jumps to 46--47\% at $r_z$. The lowest level is 1.24 times the aim-point spot average at the aim point, equal to it at $0.8\,r_z$, 0.80 times it at $0.95\,r_z$, and 0.31 times it at $r_z$. The highest, which sets the dynamic range, is at the aim point.

The service disk of Section~\ref{sec:limb-darkening}, of radius $R_{\mathrm s}=0.95\,r_z$, is therefore 2.21\,km in radius at 500\,km and 8.84\,km at 2{,}000\,km. It stops short of the jump at $r_z$. It covers 90\% of the zenith-spot area and leaves a margin of 120--470\,m in which pointing errors keep the level. Over the disk, a spot meets the uniformity of the C classes of EN~13201-2, $U_0=E_{\min}/\bar E\ge0.40$. For one train at the four one-day RGTs, $U_0=0.71$ to 0.78, and its mean of 1.29 to $1.41E_0$ stays within the 1.5 times the class value that the P classes allow. Outside the disk, the light of a spot falls on an annulus that reaches about $1.2\,r_z$ across the ground track and 1.5--1.6\,$r_z$ along it, where it comes and goes with the passes. Condition (iv) of Section~\ref{sec:assignment} judges it against the ground's own lighting (Eq.~\eqref{eq:flicker-ambient}).

\subsubsection{Level}
\label{sec:results-level}

Above about 525\,km, and so at every one-day RGT, one train of the 54\,m reflector is level-limited, too dim to pass as sparsely as the ripple limit allows. $E_\times$ is proportional to the area of the reflector. For the 54\,m reflector, it falls from 11.0\,lx at 561.0\,km to 1.24\,lx at 1{,}676.5\,km as the spot grows (Table~\ref{tab:flicker-spacing}), whereas the edge of the service disk, which receives 0.80 times the aim point's spot average (Section~\ref{sec:flicker-spatial}), needs 10\,lx. One train of it therefore needs 1.1 times the ripple-limited reflectors per hour at 561.0\,km and 7.7 times at 1{,}676.5\,km, with more of them serving at once (the 54\,m columns of Table~\ref{tab:flicker-spacing}). With $t_{\mathrm s}N_{\mathrm h}+n$ satellites, a train that serves one target for 1\,h in one window needs about 80 at 561.0\,km and 225 at 2{,}000\,km. For 2\,h, it needs nearly twice as many, where Earth's shadow allows 2\,h at the target's latitude, which at 561.0\,km holds at Seattle's latitude but not on the equator or at $38^\circ$\,S. A larger reflector would need fewer per hour, down to the ripple limit. It reaches that limit at a size that grows in proportion to the altitude, about 10\,m per 100\,km for one train (54\,m at 525\,km, 58\,m at 561.0\,km, and 172\,m at 1{,}676.5\,km). Beyond that size, a larger reflector raises the level but saves no satellites. \ref{app:optimal-reflector} gives this optimal reflector at every altitude, and that of the general constellation with its counts.

\subsubsection{Every night of the year}
\label{sec:results-every-night}

Serving one target for 1\,h on every night of the year takes one train of 54\,m reflectors from about 120 satellites at 561.0\,km on the equator to 840 at 1{,}676.5\,km at Seattle's latitude, and 1.4 to 1.6 times as many at $e_{\min}=60^\circ$. A train serves its target at the same local time every night, whereas the target's gate moves through the year. The train therefore needs planes over the shift of the gate's mean local time through the year plus the window, a width of the constellation that takes $T\approx\text{width}\times N_{\mathrm h}+n$ satellites (Fig.~\ref{fig:one-train-every-night}a). The shift is 0.51\,h on the equator, from the equation of time alone, and grows with latitude to 4.3\,h at $50^\circ$\,N and 11\,h just short of the polar circles. Each further hour of the window adds $N_{\mathrm h}$ satellites, up to the limit that Earth's shadow sets at the target's latitude (Section~\ref{sec:results-shadow}), so that 2\,h every night at Seattle's latitude takes about 460 satellites at 561.0\,km and 1{,}010 at 1{,}676.5\,km. Only on a one-day RGT does one train pass over its target every night. These counts take the revisit interval of a train overhead on the equator (Table~\ref{tab:flicker-spacing}), which is slightly longer than at $45^\circ$ latitude (Section~\ref{sec:results-ripple}), so off the equator they are slightly low. At the ripple-limited interval of the equator, the scheduled hand-off exceeds the ripple limit at $45^\circ$\,N in December, whereas the equal-light swaps hold it (\ref{app:handoff-on-track}).

\begin{figure*}[tbp]
\centering
\includegraphics[width=\textwidth]{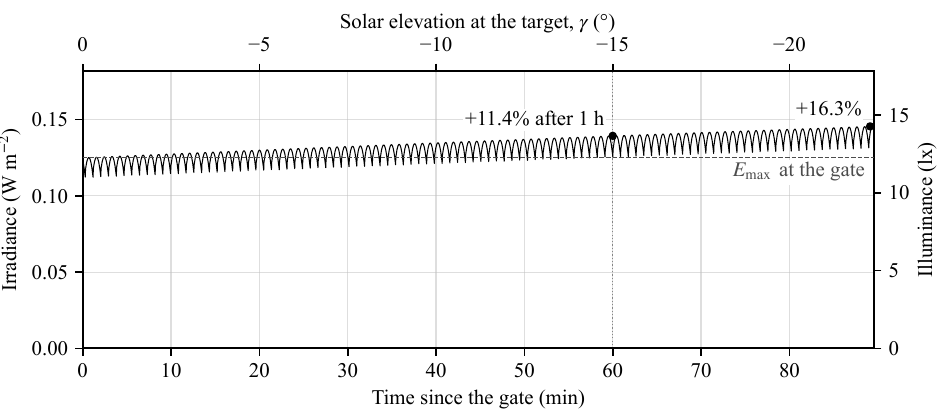}
\caption{Secular drift of one train through its servable window, for the train of Fig.~\ref{fig:flicker-reduction}c (54\,m reflectors at 561.0\,km, $\Delta t^\star=52.7$\,s, $e_{\min}=45^\circ$, scheduled hand-off), over a target on the equator at dusk on the March equinox of 2027, from the gate until a serving reflector enters Earth's shadow (89.6\,min). Light at the aim point as a spot average. The dotted line marks 1\,h of service.}
\label{fig:drift-window}
\end{figure*}

\subsubsection{Drift and the dynamic range}
\label{sec:results-drift}

Through the window, the light at a spot rises after dusk, and falls before dawn, by the drift of Table~\ref{tab:flicker-spacing}. At 561.0\,km, Fig.~\ref{fig:drift-window} follows the train of Fig.~\ref{fig:flicker-reduction}c through its servable window of 90\,min, over which the peak rises by 11.4\% in the first hour and by 16.3\% in all, with the target's Sun at $-22.4^\circ$ at its end. A small, growing ground-track offset per plane removes it for one target and one crossing only (\ref{app:secular-drift}), so a constellation that serves any target carries the full drift at every target and in both windows.

For one train on its own ground track, whose reflectors just give $E_0$ on the edge of the service disk at the ripple-limited interval, the dynamic range is about 1.10 at the gate, 1.22 after the first hour, and up to 1.39 over the whole servable window, well within the limit. The dynamic range limits the general constellation instead, because there the light at the aim point differs from one target, latitude, and season to another (Section~\ref{sec:any-target-sizing}).

\subsection{Lighting}
\label{sec:low-level}

\subsubsection{The count and its checks}
\label{sec:results-lighting-count}

Unlike one train, the general constellation reaches every target of the band, with several trains and the hand-off of Section~\ref{sec:handoff}. With the 54\,m reflector, it lights one spot per target anywhere from $38^\circ$\,S to $50^\circ$\,N for one hour in each window with 3{,}723 satellites at 561.0\,km and 2{,}688 to 4{,}000 from 888.3 to 2{,}000\,km (Table~\ref{tab:main-low}), each constellation at one altitude with 7.8 to 11.7\,km$^2$ of reflector. For 2\,h, one spot needs 8 to 58\% more from 1{,}257.1\,km up, and at 1{,}110.8\,km no configuration searched holds 2\,h (Section~\ref{sec:two-hours}). Every count holds on the verification grid, each with the first of its candidates except at 1{,}257.1\,km (Section~\ref{sec:results-cities}). The largest ripple is 5.9 to 9.2\%, the closest approach at least 1.2\,km, and the dynamic range at the aim point at most 1.63 at the gate, against the 1.80 that the drift allowance leaves (Section~\ref{sec:drift}).

The counts also hold between the nodes of the grid. With the 54\,m reflector, every one of the 100 drawn cities (Section~\ref{sec:drawn-cities}), each tested as one spot, is served in every case at the four one-day RGTs and at 2{,}000\,km. Their lowest light is 1.006 to 1.15 times $E_0$, and their largest ripple 0.73 to 0.98 times its limit.

\subsubsection{The count and the altitude}
\label{sec:results-lighting-altitude}

The reflectors that serve each spot at once in these configurations, from 3 at 561.0\,km to 35 at 2{,}000\,km (Table~\ref{tab:main-low}), lie close to the reflectors in view that the cone-averaged light of Table~\ref{tab:cone-count} asks for, and somewhat above them at the higher altitudes. More are lit above $e_{\min}$, and the swaps choose among them. In none of these configurations do fewer reflectors serve a spot at once than in one train of 54\,m reflectors at the same altitude (Table~\ref{tab:flicker-spacing}).

The count depends only weakly on the altitude, within a factor of 1.5, and not on the repeat ground track. The control at 1{,}110.8\,km needs 2{,}720 satellites, between its neighbors on the one-day RGTs, so the repeat matters only while one train serves one target (Section~\ref{sec:one-pass}). With altitude, the image of a 54\,m reflector grows and the light it gives a spot falls as $h^{-2}$, so more reflectors must serve each spot at once. Each pass, however, also lasts longer, and each satellite sees more of the band, which nearly cancels the larger number serving at once. In the general constellation too, the 54\,m reflector is level-limited from 561.0\,km up (Section~\ref{sec:results-level}), and from 888.3\,km up it lies near the bottom of the window of its configuration (Table~\ref{tab:layouts}). At the low end of the scope, it nears the top of the window. At 561.0\,km, it lies within the window of a single configuration, from 50.4 to 56.7\,m. At 500\,km, no configuration screened holds it under the swaps, since it over-lights the spot in every configuration but one, whose window begins just above it, at 55.1\,m.

\subsubsection{Targets served at once}
\label{sec:results-lighting-targets}

A general constellation serves $K$ spots at each target, and two targets are served independently only if they lie at least $2\lambda$ apart (Section~\ref{sec:k-max}). The targets in their window at any instant fill a strip $15^\circ$ of longitude wide per hour of service (Section~\ref{sec:band}), which holds about 24 targets that far apart at 561.0\,km and 5 at 2{,}000\,km (a greedy packing, so a lower estimate). As the strip sweeps the globe, the constellation serves of the order of 580 such targets in each window at 561.0\,km and 120 at 2{,}000\,km.

\subsection{Urban illumination}
\label{sec:results-cities}

A city needs many spots at the lower altitudes. The design city, of 254.9\,km$^2$, is the median urban center by population (Section~\ref{sec:targets}). It requires $K_{\max}(h)$ spots, from 21 at 500\,km and 16 at 561.0\,km to 2 at 1{,}676.5 and 2{,}000\,km (Table~\ref{tab:glance}). The number falls steeply with the altitude because the area of the service disk grows as $h^2$, from 15.3\,km$^2$ at 500\,km to 245.3\,km$^2$ at 2{,}000\,km. Each further spot of the reference lattice covers another $\pi R_{\mathrm s}^2/1.209$ of a city, 12.7\,km$^2$ at 500\,km and 202.9\,km$^2$ at 2{,}000\,km. The median center by count, of 39\,km$^2$, takes three spots at 561.0\,km and one at each of the other three one-day RGTs.

\begin{figure}[tbp]
\centering
\includegraphics[width=\figsingle]{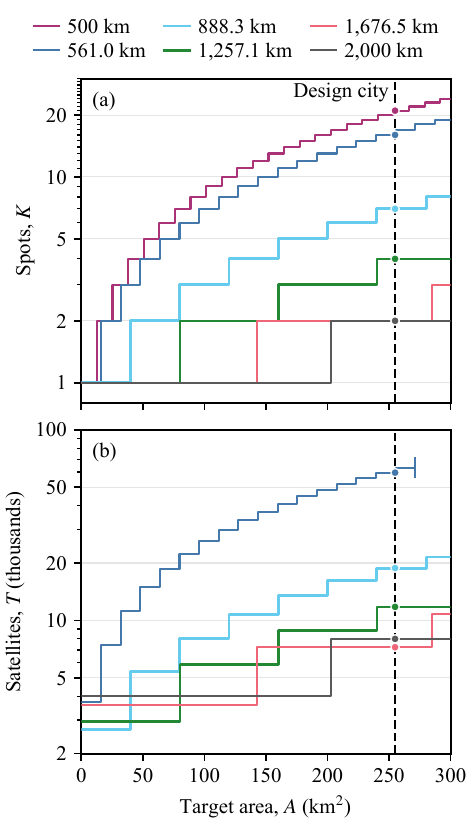}
\caption{Spots (a) and satellites (b), $T=K(A)\,T_1$, for lighting with the 54\,m reflector against the area of the target, otherwise as in Table~\ref{tab:general-size}. Dots mark the design city. (a) Spots of the reference lattice (Eq.~\eqref{eq:k-max}), also at 500\,km, where the 54\,m reflector over-lights. (b) Every configuration drawn keeps a closest approach of 1\,km and holds on its target phases. At 561.0\,km, no spacing searched keeps 1\,km beyond 17 spots. Each spot is judged by its own light, so below 2{,}000\,km the counts are floors for a city (Section~\ref{sec:city-lattice}).}
\label{fig:count-area}
\end{figure}

A city multiplies the count by its spots, $T=K(A)\,T_1$ (Section~\ref{sec:assignment}), and Fig.~\ref{fig:count-area} gives it for every area of a target. The design city needs at least 59{,}568 satellites at 561.0\,km, more than the 50{,}000 that Reflect Orbital plans by 2035, and 7{,}232 and 8{,}000 at 1{,}676.5 and 2{,}000\,km, less than a fifth of them (Table~\ref{tab:glance}). Since $T_1$ changes little with the altitude, what favors the higher altitudes is that a city needs fewer spots there.

The cluster slots of a spot are placed so that the satellites keep the closest approach of 1\,km, which sets the target phases on which their spots lie and on which the configuration must hold. At 561.0\,km, the 16 cluster slots of the design city fit only 1/17 of a slot period, 0.097$^\circ$, apart. The configuration holds on those 17 phases, with a closest approach of 1.37\,km, as it does on the 32 phases of 888.3\,km and the 8 of the higher altitudes. Tested on 16 phases, twice the eight of the verification, the configuration first verified at 1{,}257.1\,km, of 2{,}856 satellites, breaks the ripple limit and the level at one phase between the eight, on the equator at dusk on the June solstice. The count there therefore rests on the next verified configuration, which holds on all 16, as do the configurations of 1{,}676.5 and 2{,}000\,km. Each spot is judged here by its own light. Section~\ref{sec:city-lattice} adds the light of its neighbors.

\subsubsection{Overlap between adjacent spots}
\label{sec:city-lattice}

With the 54\,m reflector, at Seattle's latitude, the light of neighboring spots breaks the ripple limit at every altitude up to 1{,}676.5\,km, so below 2{,}000\,km the counts are floors for a city whose spots have six neighbors. Only the rippling ring outside each neighbor's service disk can raise a spot's ripple, and less so the more reflectors serve that neighbor at once, about as $1/\sqrt n$ (Section~\ref{sec:assignment}). To test this scaling, I served the same reflectors $n$ at a time on the reference lattice of the 54\,m configuration at 1{,}676.5\,km, with Seattle's first spot at dawn on the June solstice. The largest ripple in a spot's hexagon, under the bound over every relative timing, falls from 36\% at $n=3$ to 9.4\% at $n=24$, and its product with $\sqrt n$ stays between 0.46 and 0.66. The light that serves a spot at once is fixed by the level and the altitude, so $nL^2$ is about the same for every size of reflector. At 1{,}676.5\,km, three reflectors of 150.8\,m and 24 of 54\,m give the same light. The size of the reflector therefore sets $n$. A reflector of the size at which it becomes ripple-limited (\ref{app:optimal-reflector}) would keep $n$ at 2 to 4 at every altitude. With the 54\,m reflector, $n$ grows from 3 at 561.0\,km to 35 at 2{,}000\,km (Table~\ref{tab:glance}), since its image grows as $h^2$ and its size does not.

The check of a city (Section~\ref{sec:assignment}) fails in the rings of the neighbors. The level and the dynamic range hold everywhere, the light at an aim point reaching at most $1.63\,E_{\mathrm{aim},0}$ against $1.80\,E_{\mathrm{aim},0}$ (Section~\ref{sec:drift}). At 561.0\,km, where 3 reflectors serve each spot, the ripple reaches 29--32\% and 70--83\% of the hexagon is unserved. At 888.3, 1{,}110.8, and 1{,}257.1\,km, with 6 to 14 serving, it reaches 12--22\%, with 13--66\% unserved. At 1{,}676.5\,km, with 24 serving, the check is a near miss. Three of the eight cases hold, and in the other five the ripple reaches 10.0--10.8\% on at most 0.9\% of the hexagon, an excess within the uncertainty of a limit that is itself an assumption (Section~\ref{sec:service-common}). At 2{,}000\,km, with 35 serving, the check holds in all eight cases. The ripple reaches 7.2--9.0\%, and every point of the hexagon is served.

The ripple falls with the altitude as $n$ grows. Over all six configurations, its product with $\sqrt n$ lies between 0.43 and 0.58, so the ripple limit of 10\% would need some 20 to 35 reflectors serving each spot at once. At 2{,}000\,km, a city whose spots lie on the lattice is lit without gaps at this latitude, with no coordination between its spots. A city of few spots has fewer neighbors, and Seattle, with two, is lit at 1{,}676.5\,km (Section~\ref{sec:demo-one-target}). More satellites raise $n$ at a given size only until the aim point reaches the dynamic range, to which the configurations come close. Below 2{,}000\,km, a city could be lit without gaps only by smaller reflectors, served many at a time and so in more satellites, or by a hand-off that schedules the reflectors of neighboring spots together, which this paper does not design.

\subsubsection{Seattle as a (cloudy) case study}
\label{sec:demo-one-target}

\begin{figure*}[tbp]
\centering
\includegraphics[width=\textwidth]{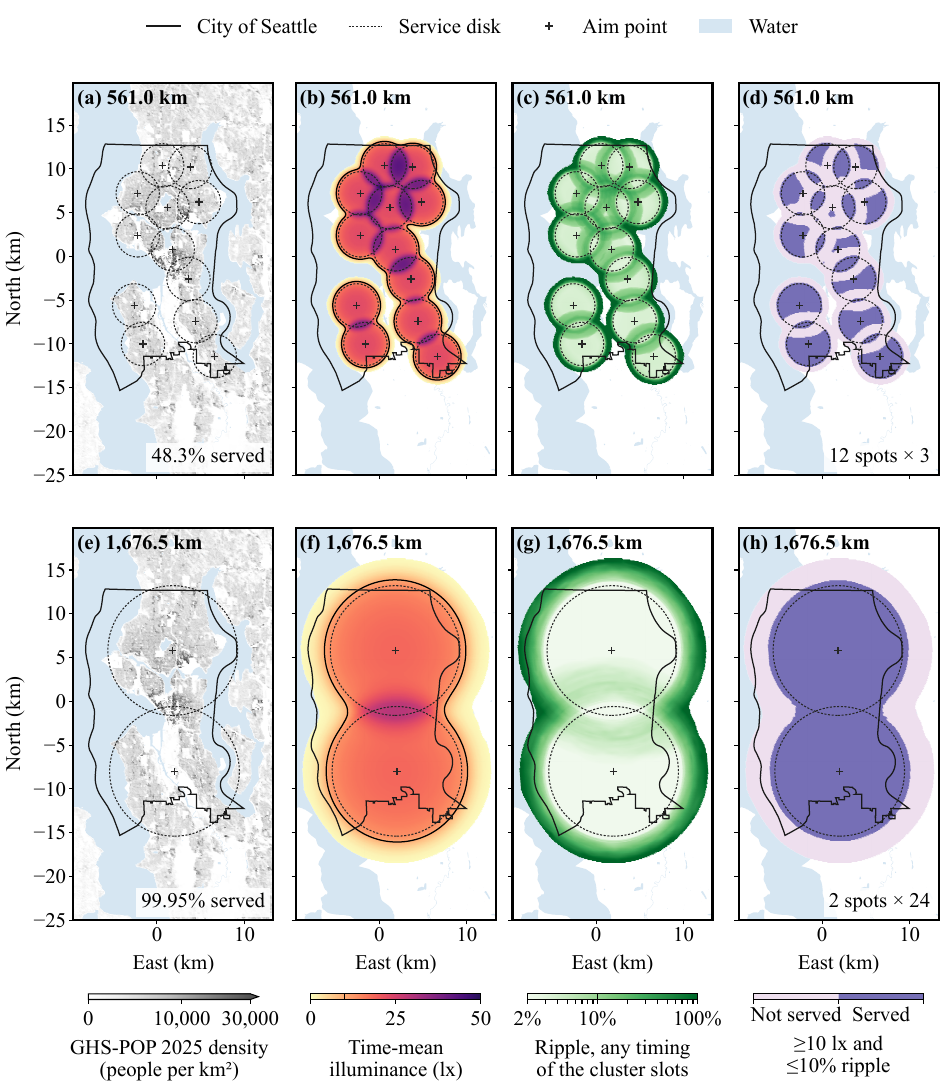}
\caption{The City of Seattle under the lighting constellation of the 54\,m reflector at 561.0 and 1{,}676.5\,km (rows), with 12 and 2 spots placed by population to hold 95\% of its residents (\ref{app:spot-placement}). (a, e) Residents in 100\,m cells \cite{ghs_pop_2023} and the share served. (b, f) Time-mean illuminance, the lowest of the eight cases (four dates, dusk and dawn); line, 10\,lx. (c, g) Ripple of all spots together, the largest over the cases and every relative timing of the cluster slots. (d, h) Ground with at least 10\,lx at every instant and at most 10\% ripple in every case, and the spots $\times$ the reflectors serving each.}
\label{fig:one-target}
\end{figure*}

The City of Seattle demonstrates what a real deployment would require (Fig.~\ref{fig:one-target}). Its 217.6\,km$^2$ of land is close to the area of the design city (254.9\,km$^2$), though the urban center that holds it covers 1{,}123\,km$^2$ (\ref{app:drawn-cities}). Its boundary holds 712{,}179 residents, concentrated in distinct neighborhoods divided by water.

Equation~\eqref{eq:k-max} assumes that a target fills whole hexagons of the reference lattice, whereas Seattle's outline cuts through the hexagons at its edge, and the spots there light partly off its land. To hold 95\% of its residents, the lattice therefore takes 15 spots at 561.0\,km, against 14 for its area alone, and spots placed by population (\ref{app:spot-placement}) hold the same 95\% with 12. At 1{,}676.5\,km, each takes 2. The placement saves spots where the city's margins are sparse, but it packs some aim points closer together than the 1.65\,$r_z$ of the lattice, down to 1.23\,$r_z$ at 561.0\,km and 0.97\,$r_z$ at 1{,}257.1\,km. Each of these aim points then lies deeper in the ring of its neighbor.

Figure~\ref{fig:one-target} shows how these spots light Seattle at 561.0 and 1{,}676.5\,km, with the light of all spots added, at every relative timing of their cluster slots, and on the four dates of the verification at dusk and at dawn (Section~\ref{sec:any-target-sizing}). A resident is served if the ground there receives at least 10\,lx within the ripple limit in all eight cases. At 561.0\,km, only 48.3\% of the residents are served. The ripple in the rings of the neighbors reaches 43\%, and where aim points lie close together, each also lies in the ring of its neighbor. At the least favorable timing, the light at an aim point then reaches $2.24\,E_{\mathrm{aim},0}$, above the $1.80\,E_{\mathrm{aim},0}$ of the drift allowance, whereas on the lattice it stays at most $1.63\,E_{\mathrm{aim},0}$ (Section~\ref{sec:city-lattice}). At 1{,}676.5\,km, 99.95\% of the residents are served, the ripple in the service disks reaches at most 6.7\%, and 390\,km$^2$ is lit steadily, against the city's 217.6\,km$^2$ of land. Seattle thus holds at the altitude at which the lattice fails narrowly (Section~\ref{sec:city-lattice}), because each of its two spots has a single neighbor, whereas an interior spot of the lattice has six.

Clouds limit the service further. The mean cloud fraction in Seattle's dusk and dawn windows is 0.65, and 22\% of these windows are clear, so the clear-sky test (Section~\ref{sec:cloud-cover}) lets a service reach the city in about one window in five. The clear share follows the seasons, from 11\% in winter (December to February) to 39\% in summer, and from 9\% in December to 47\% in July.

\subsection{Energy}
\label{sec:high-level}

\subsubsection{The count and its area}
\label{sec:results-energy-count}

\begin{figure*}[tbp]
\centering
\includegraphics[width=\textwidth]{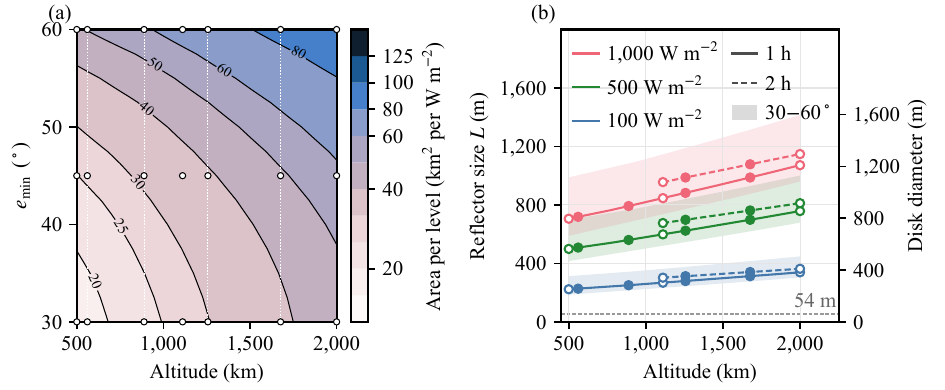}
\caption{Energy, from $31^\circ$\,S to $45^\circ$\,N at dusk and at dawn every night, by Eq.~\eqref{eq:high-closed-form}. (a) Reflector area per W\,m$^{-2}$ of the level for 1\,h against altitude and $e_{\min}$, each $e_{\min}$ with its own width of the constellation. Reflectors of size $L$ at the level $E_0$ need this area times $E_0/L^2$ satellites. Dots mark the cells of Tables~\ref{tab:main-high} and~\ref{tab:emin}, and dotted lines the one-day RGTs. (b) Size $L$ with which 50{,}000 satellites hold 100, 500, and 1{,}000\,W\,m$^{-2}$ at $e_{\min}=45^\circ$ for 1\,h (solid) and 2\,h (dashed, from 1{,}110.8\,km), with the diameter $2L/\sqrt\pi$ of a disk of the same area on the right. Circles mark the computed altitudes, filled at the one-day RGTs, shading the sizes for 1\,h from $e_{\min}=30^\circ$ (lower edge) to $60^\circ$ (upper edge), and the gray dashed line 54\,m.}
\label{fig:energy-area}
\end{figure*}

Energy needs far more satellites than lighting, 0.85 to 1.97 million 54\,m reflectors at 100\,W\,m$^{-2}$ from 500 to 2{,}000\,km, and ten times as many at 1{,}000\,W\,m$^{-2}$ (Table~\ref{tab:main-high}). The count for the energy service is a density across the width of the constellation, given by Eq.~\eqref{eq:high-closed-form} (Section~\ref{sec:energy-count}). It is proportional to the level and to $(54\,\mathrm m/L)^2$, so what a level needs is an area of reflector, which Fig.~\ref{fig:energy-area} gives per unit of level against altitude and $e_{\min}$. The count has two factors that pull against each other with altitude. The 54\,m reflectors needed in the cone rise about fifteenfold from 500 to 2{,}000\,km, as the spot grows, but the share in view rises 6.4 times, as the cone widens, so $T$ rises only by a factor of 2.3. A solar farm is much smaller than a spot. The solar farm of median panel area receives about 13\% of the light on the service disk at 500\,km and about 0.8\% at 2{,}000\,km, so the power that one reflector delivers to a solar farm falls about as $h^{-2}$. A city that fills its spots, by contrast, receives about the same power per reflector at every altitude.

For 1\,h from $31^\circ$\,S to $45^\circ$\,N, these counts take 2{,}489\,km$^2$ of reflector at 500\,km, growing to 5{,}747\,km$^2$ at 2{,}000\,km, since the reflectors needed in the cone grow faster than the share in view. For 2\,h, energy needs 15 to 28\% more from 1{,}110.8\,km up (Section~\ref{sec:two-hours}). Since energy has no ceiling and meets its ripple limit through the density, no size over-lights, and the largest reflector is set by what can be built.

Most of this count is due to the width of the constellation. Since the planes stay sun-synchronous (Section~\ref{sec:results-width}), they span $2\Delta\Omega_{1/2}$ on every night, from 500 to 2{,}000\,km 5.5 to 8.3 times the width $w_{\mathrm s}$ of the strip that the targets of each window fill at any instant (Section~\ref{sec:band}). \ref{app:optimal-high} gives this and the other factors.

\subsubsection{Spatial distribution of the delivered light}
\label{sec:results-energy-light}

\begin{figure*}[tbp]
\centering
\includegraphics[width=\textwidth]{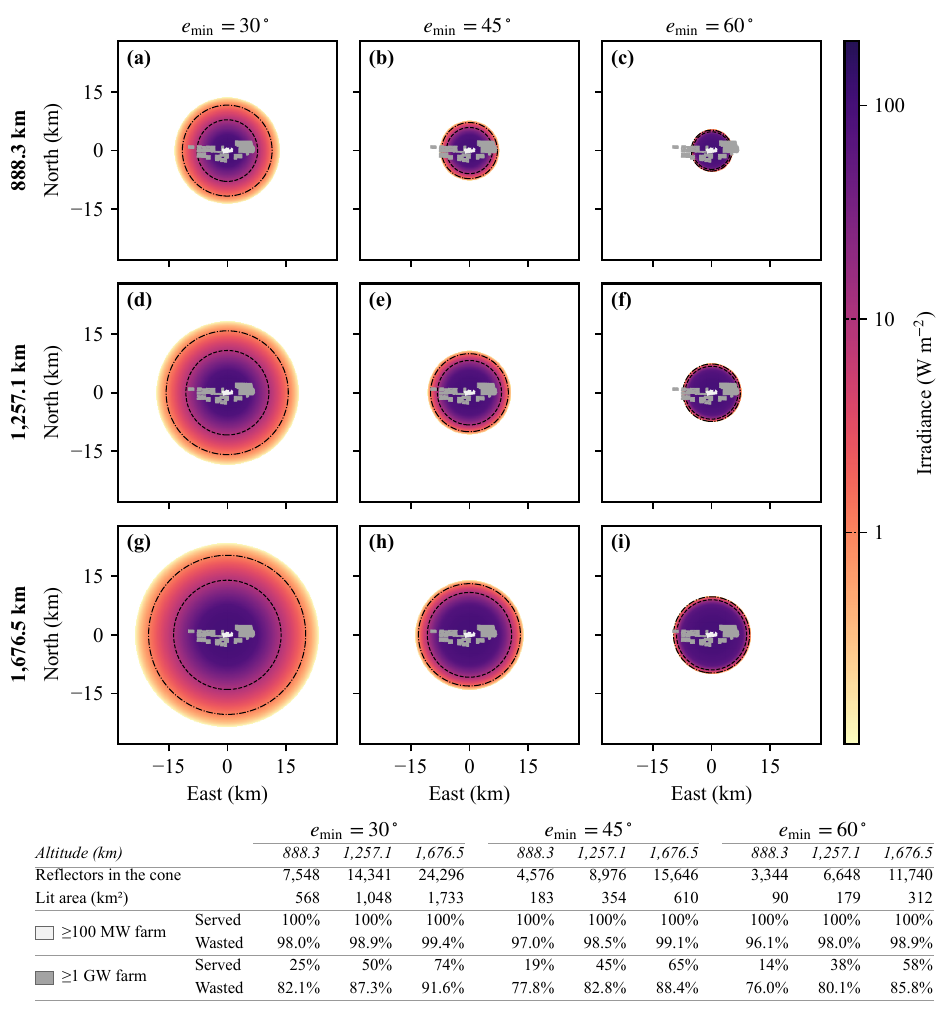}
\caption{Where the reflected light falls around a solar farm at 888.3\,km (a--c), 1{,}257.1\,km (d--f), and 1{,}676.5\,km (g--i) for $e_{\min}$ of $30^\circ$, $45^\circ$, and $60^\circ$, with every reflector in the cone serving the aim point at 100\,W\,m$^{-2}$ (time mean, gate, 1\,AU, clear sky, direct light). The pattern does not depend on the level or the size of the reflector. The color ends at 10\,lx (0.10\,W\,m$^{-2}$), and dash-dotted and dashed lines mark 1\,W\,m$^{-2}$ and 10\,W\,m$^{-2}$. Gray shows the solar farms of median panel area of at least 100\,MW (light, 2.04\,km$^2$) and 1\,GW (dark, 30.1\,km$^2$) \cite{Zeng2025, MantillaGuerra2026}, north up. Served is the share of a farm's panels with at least 90\% of the level, and wasted the share of the light outside the farm. Fig.~\ref{fig:esm-energy-footprint} gives the other altitudes.}
\label{fig:energy-footprint}
\end{figure*}

Fig.~\ref{fig:energy-footprint} shows where this light falls. Every reflector in the cone aims at the target, and each image is stretched toward its own reflector, so together they light a disk about the aim point whose edge is the long semi-axis of an image at $e_{\min}$. The light exceeds 10\,lx, the level of lighting, on 183 to 610\,km$^2$ from 888.3 to 1{,}676.5\,km for $e_{\min}=45^\circ$, and on 5.5 to 6.3 times as much ground at $30^\circ$ as at $60^\circ$. The median solar farm of at least 100\,MW receives at least 90\% of the level on all of its panels, yet 96 to 99\% of the light falls outside it. The median farm of at least 1\,GW receives 90\% of the level on only 14 to 74\% of its panels. A target of its size would need aim points spread over it, or more reflectors, which are not sized here. Even on this farm, 76 to 92\% of the light falls outside. A higher altitude serves the larger farm better and wastes more of the light on the smaller one. A higher $e_{\min}$ narrows the disk and wastes less of the light, at the cost in satellites of Table~\ref{tab:emin}.

\subsubsection{Ripple and drift}
\label{sec:results-energy-ripple}

At $e_{\min}=45^\circ$, the fewest reflectors in the cone that hold the guard, $n_{\mathcal R}$, lie between 16 and 22 (22 at 500\,km and 16 at 2{,}000\,km), against the 1{,}487 to 21{,}967 that the level needs (Table~\ref{tab:cone-count}). Reflectors cross the edge of the cone at many points at once, and their joins and leaves do not pair up, so the ripple falls only about as $n^{-3/4}$, not as the $1/(2n-1)$ of one reflector that leaves alone (Section~\ref{sec:service-common}). The light between planes would therefore break the ripple limit at 100\,W\,m$^{-2}$ only for reflectors of about 0.4\,km at 500\,km and 2.0\,km at 2{,}000\,km, and every reflector considered here is level-limited for energy.

The drift does not limit the energy service, whose level is a mean with no ceiling and whose count is also computed at the gate (Section~\ref{sec:energy-count}). Its light rises by about 11\% over the hour, and its mean over the hour lies about 6\% above the light at the gate (Section~\ref{sec:two-hours} gives 2\,h). Where its light should stay at the level, the surplus can be withheld by leaving some of the lit reflectors in the cone unscheduled while the target's Sun is below the gate. With 1{,}487 to 21{,}967 reflectors of 54\,m in the cone, each one withheld lowers the light by at most 0.07\% on average, and by about 0.12\% for one near zenith at 500\,km. Unlike a ground-track offset (Section~\ref{sec:results-drift}), this choice is made at each target and instant, so it holds at every target and in both windows and costs no satellites.

\subsubsection{Solar farms served and their added output}
\label{sec:results-energy-targets}

A single spot is enough to cover nearly every solar farm, since 94\% of the 773 farms of at least 100\,MW from $31^\circ$\,S to $45^\circ$\,N cover less than a service disk at 500\,km, and 99\% from 888.3\,km up. With $K=1$, the constellation holds the level at any one target of its band on any night. It holds it at as many targets at once as there are cones that do not overlap, about 24 in the strip of each window at 500\,km and 4 at 2{,}000\,km (a greedy packing, as for lighting, Section~\ref{sec:low-level}). Two targets within about $2\lambda$ of each other, 897 to 2{,}768\,km from 500 to 2{,}000\,km at $e_{\min}=45^\circ$, share reflectors. Since each reflector serves one target at a time, $K$ targets within one cone would need up to $K$ times the satellites, and exactly $K$ times when their cones coincide, as for the cluster slots of lighting. This case is not sized here.

One hour at dusk and one at dawn at 100\,W\,m$^{-2}$ would add 1.1 to 1.5\% to the yearly output of a served farm on trackers and 1.4 to 1.9\% to one on fixed mounts, from 500 to 2{,}000\,km, and 11 to 15\% and 14 to 19\% at 1{,}000\,W\,m$^{-2}$ (Section~\ref{sec:energy-level}). The reflected light adds the same energy to a farm on trackers as to one on fixed mounts, but a smaller share of its yearly output, since a tracker yields more by day. With one farm served in each cone, 46 of the 773 farms of at least 100\,MW in the band can be served in each window, as it sweeps the globe, at 500\,km and 13 at 2{,}000\,km. The farms of the band together would then gain 0.11 to 0.14\% of their yearly output on trackers and 0.14 to 0.18\% on fixed mounts at 100\,W\,m$^{-2}$, and 1.1 to 1.4\% and 1.4 to 1.8\% at 1{,}000\,W\,m$^{-2}$.

\subsubsection{A constellation for both services}
\label{sec:results-both}

Lighting's constellation is wider than energy's (Section~\ref{sec:results-width}), so the energy constellation does not reach every target of lighting on every night. Deployed beside it as a constellation of its own, the general constellation of lighting adds $T_1$ (Table~\ref{tab:main-low}), 0.20 to 0.42\% of the energy constellation. Spreading energy's density across the width of lighting's constellation instead, so that one configuration reaches both latitude bands, would need 17 to 18\% more than energy alone, 39 to 90 times the satellites that light one spot. Within its own band, the energy constellation brings far more than 10\,lx into every cone, but whether its reflectors can hold the ripple limit and the dynamic range of lighting is not checked here. Energy, and not lighting, therefore sets the size of a constellation that serves both.

\subsection{Two hours of service}
\label{sec:two-hours}

\begin{table*}[tbp]
\centering
\caption{Satellites with the 54\,m reflector against $e_{\min}$ and the service window $t_{\mathrm s}$, for lighting (one spot per target) and energy, otherwise as in Table~\ref{tab:general-size}. Energy takes the width of the constellation of each $e_{\min}$, lighting that of $45^\circ$. --, no 2\,h below 1{,}045\,km. $^a$\,54\,m over-lights at 500\,km at $45^\circ$. $^b$\,No configuration searched holds 2\,h (Section~\ref{sec:two-hours}).}
\label{tab:emin}
\label{tab:hours}
\footnotesize
\setlength{\tabcolsep}{4pt}
\begin{tabular}{@{}r rrrr rrr rrr@{}}
\toprule
 & \multicolumn{4}{c}{Lighting} & \multicolumn{6}{c}{Energy (millions)} \\
\cmidrule(lr){2-5}\cmidrule(l){6-11}
 & \multicolumn{2}{c}{1\,h} & \multicolumn{2}{c}{2\,h} & \multicolumn{3}{c}{1\,h} & \multicolumn{3}{c}{2\,h} \\
\cmidrule(lr){2-3}\cmidrule(lr){4-5}\cmidrule(lr){6-8}\cmidrule(l){9-11}
$h$ (km) & $45^\circ$ & $60^\circ$ & $45^\circ$ & $60^\circ$ & $30^\circ$ & $45^\circ$ & $60^\circ$ & $30^\circ$ & $45^\circ$ & $60^\circ$ \\
\midrule
500 & $^a$ & 10{,}368 & -- & -- & 0.59 & 0.85 & 1.68 & -- & -- & -- \\
561.0 & 3{,}723 & 11{,}136 & -- & -- & 0.62 & 0.88 & 1.73 & -- & -- & -- \\
888.3 & 2{,}688 & 8{,}064 & -- & -- & 0.80 & 1.08 & 2.01 & -- & -- & -- \\
1{,}110.8 & 2{,}720 & 8{,}832 & $^b$ & $^b$ & 0.93 & 1.23 & 2.25 & 1.13 & 1.57 & 2.99 \\
1{,}257.1 & 2{,}944 & 7{,}424 & 4{,}640 & 10{,}720 & 1.02 & 1.33 & 2.42 & 1.22 & 1.67 & 3.17 \\
1{,}676.5 & 3{,}616 & 8{,}448 & 4{,}128 & 9{,}472 & 1.32 & 1.67 & 2.96 & 1.48 & 1.99 & 3.70 \\
2{,}000 & 4{,}000 & 9{,}408 & 4{,}320 & 10{,}304 & 1.58 & 1.97 & 3.44 & 1.70 & 2.26 & 4.14 \\
\bottomrule
\end{tabular}
\end{table*}

From 1{,}045\,km up, the satellite overhead stays sunlit for 2\,h in each window on every night (Section~\ref{sec:results-shadow}), and I size the constellations for 2\,h at the altitudes of Table~\ref{tab:hours} from 1{,}110.8\,km up, with the same latitude bands. The second hour widens the constellation by 9 to 21\% for lighting and by 15 to 28\% for energy, the less the higher the orbit, and energy's count grows with it, in proportion to the half-width (Eq.~\eqref{eq:high-closed-form}).

The configurations are sized with the target's Sun at the gate, whereas late in a 2\,h window the night side of the cone is in Earth's shadow. On the equator at the equinoxes, where the Sun sinks fastest, from 41\% of the passes through the cone at 1{,}110.8\,km to 4\% at 2{,}000\,km are dark at the end of the window at $e_{\min}=45^\circ$. Evaluated there with the shadow, the lighting configurations of 1{,}676.5 and 2{,}000\,km still hold, needing reflectors of at most 48.9\,m for 10\,lx with a ripple of at most 8.4\%, as do those of $e_{\min}=60^\circ$. Those of 1{,}110.8 and 1{,}257.1\,km fail, with ripples of 22 and 14\% (19 and 13\% at $60^\circ$), although they hold 1.5\,h after the gate, before any reflector in their cone is dark.

Screened again with the shadow at the end of the window, every configuration whose window holds the 54\,m reflector at 1{,}110.8\,km still breaks the ripple limit there, at both minimum elevations, so no configuration searched holds 2\,h at that altitude. At 1{,}257.1\,km, denser configurations hold, on the verification grid and with the shadow at the end of the window, with 4{,}640 satellites at $45^\circ$ (a ripple of at most 9.7\% late in the window) and 10{,}720 at $60^\circ$. Lighting one spot for 2\,h thus needs 8 to 58\% more satellites than for 1\,h, and 10 to 44\% more at $e_{\min}=60^\circ$, most at 1{,}257.1\,km (Table~\ref{tab:hours}). The second hour costs most where the shadow cuts into the cone. Energy, a mean over the window, loses light in its last quarter hour, down to 0.66 of the light at the gate at 1{,}110.8\,km. Its mean over 2\,h, however, stays 1.06 to 1.11 times the light at the gate, at which its counts are sized, so they hold.

A shorter window than 1\,h saves almost nothing, since from 561.0\,km up the width at 0.5\,h is that of 1\,h, except for energy at 561.0\,km, where it is 1.4\% narrower. Each minimum elevation takes its own width of the constellation for energy, and from 1{,}110.8 to 2{,}000\,km the second hour costs 8 to 21\% at $30^\circ$ and 20 to 33\% at $60^\circ$.

For 2\,h, the drift allowance is the rise over the whole servable window, 22 to 26\% from 1{,}257.1 to 2{,}000\,km (Section~\ref{sec:drift}), which lets the light at the aim point vary at the gate by a factor of only 1.58 to 1.63 instead of 1.80. This allowance is cautious, since the rise is largest at the end of the window, after the 2\,h of service, but the rise over the first 2\,h alone, 21\%, leaves the counts unchanged.

For 2\,h, the design city needs $K_{\max}$ times the satellites of one spot (Table~\ref{tab:glance}), as for 1\,h, since its cluster slots fit on the target phases of the verification with a closest approach of at least 1.2\,km. The drawn cities are served under the 2\,h configurations as under those of 1\,h, all 100 at 1{,}676.5 and 2{,}000\,km. The configuration of 1{,}257.1\,km was not tested on them. The reference lattice of Section~\ref{sec:city-lattice} was checked for 1\,h only.

\subsection{Sensitivity analysis}
\label{sec:results-sensitivities}

\subsubsection{The minimum elevation}
\label{sec:results-emin}

For lighting, raising the minimum elevation to $60^\circ$ takes more satellites, since each serves from a smaller cone. With the 54\,m reflector, it needs 7{,}424 to 11{,}136 satellites, 2.3 to 3.2 times the counts at $45^\circ$ from 561.0\,km up (Table~\ref{tab:emin}), each holding on the verification grid with a largest ripple of 6.2 to 9.8\%. The count then varies with the altitude, highest at 561.0\,km, lowest at 1{,}257.1\,km, and rising again above it. At 561.0\,km, the 54\,m reflector again lies at the top of its configuration's window, 44.9 to 54.4\,m, whereas at 500\,km, where it over-lights at $45^\circ$, it lies within the window of its configuration, 48.8 to 59.7\,m, with 10{,}368 satellites.

For energy, Table~\ref{tab:emin} gives the counts at $e_{\min}$ of $30^\circ$ and $60^\circ$, each with a constellation of its own width, wider at $30^\circ$, where the cone reaches farther, and narrower at $60^\circ$. At $30^\circ$, they are 0.70 to 0.80 times those at $45^\circ$, and at $60^\circ$ 1.74 to 1.96 times, for every size of reflector (Fig.~\ref{fig:energy-area}a gives the area of reflector). A regulator that fixes the minimum elevation therefore changes the size of the energy constellation by a factor of 2.2 to 2.8 between $30^\circ$ and $60^\circ$, and that of lighting by about as much between $45^\circ$ and $60^\circ$.

\subsubsection{The ripple limit and the level}
\label{sec:results-ripple-level}

Raising the ripple limit to 20\% lowers the count at 561.0\,km to 2{,}720, 0.73 times, and leaves it at 3{,}616 at 1{,}676.5\,km, where the level alone sets the count. At 561.0\,km, close to the altitude at which the 54\,m reflector becomes ripple-limited, the ripple limit matters too. Lowering it to 5\% raises the count at 1{,}676.5\,km to 3{,}680, whereas at 561.0\,km no configuration holds the 54\,m reflector, since the reflectors that a ripple of 5\% needs there over-light the spot.

The level enters the sizing only through the ratio $L^2/E_0$ (Section~\ref{sec:any-target-sizing}), so each count of the 54\,m reflector holds over a range of levels, from 9.1 to 11.5\,lx at 561.0\,km, and from 6.5--7.1 to 10.1--11.2\,lx from 888.3\,km up. Read the other way, a count holds if the light falls short of the model, from a lower reflectivity or a hazier sky, by up to 1.4\% at 888.3\,km and up to 13\% at 561.0\,km. The bottom of its configuration's window of sizes sets that margin (Table~\ref{tab:layouts}), and beyond it the count moves to its next configuration. At lower levels, the same reflectors need fewer satellites, but only down to the level at which the 54\,m reflector becomes ripple-limited (\ref{app:optimal-low}). That level is 6.8\,lx at 561.0\,km and 2.9 to 1.3\,lx from 888.3 to 2{,}000\,km, where the count is 2{,}400 at 561.0\,km and 1{,}056 to 576 above it. Below that level, the count falls no further. A higher level needs more satellites, as a smaller reflector would at 10\,lx.

\subsubsection{The plane spacing and the closest approach}
\label{sec:tradeoff}

For lighting, a closest approach of 10\,km in place of 1\,km changes the counts of the 54\,m reflector by less than 2\% (3{,}723 at 561.0\,km unchanged, 3{,}616 to 3{,}680 at 1{,}676.5\,km). Floors of 2 and $3^\circ$ on the plane spacing leave the configurations at 561.0 and 888.3\,km unchanged, since their planes are already 5.6 and $5.0^\circ$ apart. At 1{,}676.5\,km, whose configuration spaces its planes $1.18^\circ$ apart, the next verified configuration, with planes $5.6^\circ$ apart, needs 3{,}680 satellites, 1.8\% more. At 2{,}000\,km, a wider floor was not sized.

The closest approach of a lighting configuration is that of its nominal orbits, and it is sensitive to them. I therefore also took it as the tenth percentile of the closest approach over 40 designs near the configuration, with the plane spacing within $\pm0.2\%$, the altitude within $\pm1$\,km, and the half-width of the constellation within $\pm0.5^\circ$. A test of 1\,km on that percentile changes the count for one spot at two altitudes only. It raises that at 1{,}110.8\,km from 2{,}720 to 2{,}784, and it leaves 1{,}676.5\,km with no verified configuration, whose three candidates keep only 0.20 to 0.68\,km. Elsewhere, the count stays, at 561.0 and 2{,}000\,km with another verified configuration of the same count. The cluster slots of a city are more fragile. One in ten of the designs near each city configuration comes within 33 to 172\,m, and 45 to 100\% within 1\,km, so a city's constellation would have to be held far more tightly than one for single spots.

For energy, Eq.~\eqref{eq:high-closed-form} takes neither the spacing of the planes, as long as they keep the guard (Section~\ref{sec:energy-count}), nor the closest approach, so neither choice changes the count.

\subsubsection{Other checks}
\label{sec:other-checks}

The ceiling of 2.0 on the dynamic range (Eq.~\eqref{eq:dynamic-range}) is a choice. The top of every window of sizes scales as the square root of the ceiling. The verified configurations therefore show that a stricter ceiling changes no count from 888.3\,km up, down to a ceiling of 1.30 to 1.43. At 561.0\,km, the count of 3{,}723 holds down to 1.82, and the next verified configuration, of 3{,}888 satellites, down to 1.74. A looser ceiling could lower a count only through configurations that the screen set aside, which were not verified.

Holding one lit reflector in reserve, so that the swaps never use the last eligible one, leaves the counts of the 54\,m reflector at 561.0 and 1{,}676.5\,km unchanged. There the configurations keep the level and the ripple limit with one lit reflector fewer to choose from at every instant, which suggests that they absorb a failed satellite in view. The counts include no spares.

For lighting from gates of $-3^\circ$ and $-6^\circ$ (Section~\ref{sec:service-common}), I computed the inputs at 561.0 and 1{,}676.5\,km, not the counts. A beam is 2.4 and 4.7\% brighter, averaged over the cone, and the 54\,m reflector stays inside the window of sizes at 561.0\,km. The case that sets the width of the constellation, however, moves to a long summer twilight, which widens it at 561.0\,km. There the constellation holds 105 and 115 planes $1^\circ$ apart instead of 97. At 1{,}676.5\,km, it holds 131 and 141 instead of 135. The gate of $0^\circ$ is therefore not conservative for the number of satellites of lighting.

A latitude band that holds 90\% of the urban population, from $28^\circ$\,S to $44^\circ$\,N, needs 12 to 19\% fewer satellites for lighting than that of 95\%. One that holds 99\%, from $48^\circ$\,S to $56^\circ$\,N, needs 24 to 35\% more. At 888.3\,km, the two bands need 2{,}176 and 3{,}456 satellites, against 2{,}688. Since the light of a configuration does not depend on its number of planes (Section~\ref{sec:any-target-sizing}), each configuration of Table~\ref{tab:layouts} serves the other bands with planes added or removed at the same spacing. At 99\%, I checked it at $48^\circ$\,S, $40^\circ$\,S, and $56^\circ$\,N, and its closest approach stays above 1\,km.

\section{Discussion}
\label{sec:discussion}

\subsection{Why the counts are large}
\label{sec:demo-train}With the 54\,m reflector, one train lights one target for an hour with 80 to 225 satellites on the nights whose window falls at its local time, and on every night of the year with 120 to 840 (Section~\ref{sec:one-pass}). These counts are of the order of the earlier ones, which were made for named sites and came to tens or hundreds of reflectors, 100 for the Russian system for towns near $70^\circ$\,N \cite{Sizentsev2017SubpolarSafety} and 30 for one solar farm in India \cite{Oderinwale2022AppliedEnergy}. A general constellation needs far more, 2{,}688 to 4{,}000 satellites for one spot anywhere in the band of lighting and 0.85 to 1.97 million for energy (Table~\ref{tab:glance}), mainly because it must serve any target of a band on every night, so its planes span a width that for energy is 5.5 to 8.3 times that of the strip of targets that each window serves at any instant (Section~\ref{sec:high-level}). Two further reasons hold for every count here, the train's included. Above about 525\,km for one train and from 561.0\,km for the general constellation, the 54\,m reflector is level-limited, too dim to pass as sparsely as the ripple limit allows, so its level sets how many reflectors serve a spot at once, from 3 at 561.0\,km to 35 at 2{,}000\,km (Sections~\ref{sec:one-pass} and~\ref{sec:low-level}). And since the ripple depends only on the shape of a served pass (Section~\ref{sec:fast-flicker}), the ripple limit sets a floor on how often reflectors pass over a spot under the scheduled hand-off of a train, and no flat reflector, however large, needs fewer per hour of service. A larger reflector only serves a higher level with them. This floor holds for the 200--600\,m film reflectors of the 1993 design for a global space lighting system \cite{spaceregattaSKO} as much as for the reflectors considered here.

Even so, a general constellation cannot serve every target of its band at once. In each window, a lighting constellation serves of the order of 580 targets, each at least $2\lambda$ from the others, at 561.0\,km and 120 at 2{,}000\,km (Section~\ref{sec:low-level}), against the 5{,}598 urban centers of at least $10^5$ inhabitants in its band, so one spot reaches about one center in ten at 561.0\,km and one in fifty at 2{,}000\,km, and fewer if each takes the several spots of a city. An energy constellation holds the level at about 24 targets at once in the strip of each window at 500\,km and 4 at 2{,}000\,km (Section~\ref{sec:high-level}), against the 773 solar farms of at least 100\,MW in its band (Section~\ref{sec:results-energy-targets}). Which targets are served when more ask than fit is outside this paper.

\subsection{Altitude}
Within low Earth orbit, the altitude trades the size of a spot against the number of spots, and the brightness of the satellites against how long they stay in orbit. For one spot, the count of lighting depends only weakly on it (Section~\ref{sec:low-level}). For a city, the altitude trades how closely the light follows the city's outline against how steady it is, as Fig.~\ref{fig:one-target} shows for Seattle. Small spots provide finer control of the spatial distribution of the light. At 561.0\,km, 12 spots more closely follow the city's outline, but spots packed that closely lie in the rippling rings of their neighbors, and only 48.3\% of the residents receive steady light. Large spots overlap less. At 1{,}676.5\,km, two spots, each with one neighbor, serve 99.95\% of the residents, but together they light 390\,km$^2$ steadily, against the city's 217.6\,km$^2$ of land, so much of the light falls on water and on ground beyond the boundary (Section~\ref{sec:demo-one-target}). Finer control of the area lit thus costs steady light between spots, and steadier light costs light beyond the target. On the reference lattice, a city is lit without gaps only at 2{,}000\,km, with 35 reflectors serving each spot (Section~\ref{sec:city-lattice}). A low constellation also needs few satellites per train (Section~\ref{sec:one-pass}), but its reflectors are brighter, and a second hour of lighting holds only from 1{,}257.1\,km of the altitudes sized (Section~\ref{sec:two-hours}). A high constellation needs more reflector area for energy (Table~\ref{tab:main-high}), and a satellite that fails there stays in orbit. The shells near 500--600\,km already carry the most traffic \cite{Turyshev2026Debris}, and long-term projections find debris growing fastest from 1{,}200 to 1{,}500\,km \cite{Lewis2020DebrisDynamics}, which holds the one-day RGT at 1{,}257.1\,km. No altitude suits every use. The lowest follow a target's outline and keep the debris small, and the highest light a city steadily but create light pollution far beyond it.

\subsection{Reflect Orbital}
\label{sec:feasibility}Reflect Orbital plans 50{,}000 satellites with 54\,m reflectors by 2035 \cite{ReflectOrbitalWebsite, kocifaj2026atmospheric, ocallaghan2026mittr}, and Table~\ref{tab:reflector-systems} places this reflector among earlier designs. Against that plan, the reflector suits lighting from 561.0\,km up since, at 500\,km, it over-lights a spot. Serving 10\,lx to a single spot needs less than a tenth of the planned fleet (Table~\ref{tab:main-low}). Serving the multiple spots of the design city needs more than the entire fleet at 561.0\,km and less than half from 888.3\,km up (Fig.~\ref{fig:count-area}), but below 2{,}000\,km these counts are floors (Section~\ref{sec:city-lattice}). The 54\,m reflector does not suit solar power or agricultural applications, which require at least 17 to 39 times the planned fleet (Table~\ref{tab:main-high}), a fleet too large to deploy as a constellation under any realistic constraint. If Reflect Orbital keeps to its stated number of 50{,}000 satellites, it would need reflectors of 223 to 339\,m from 500 to 2{,}000\,km at 100\,W\,m$^{-2}$ and 706 to 1{,}072\,m at 1{,}000\,W\,m$^{-2}$ (Fig.~\ref{fig:energy-area}b), within the far field at the aim point (\ref{app:energy-size}). Neither of the company's goals for 2035 \cite{ReflectOrbitalWebsite}, 100\,lx at all hours for lighting and 300\,W\,m$^{-2}$ for 3\,h for energy, fits within the low Earth orbits considered here. For lighting, all hours include local midnight, which needs a reflector at 7{,}951\,km or higher (Section~\ref{sec:deep-night}). For energy, 300\,W\,m$^{-2}$ is three times the lower end of the range, and the count grows in proportion to the level (Section~\ref{sec:energy-count}). Even 1\,h after dusk and before dawn then takes 2.6 to 5.9 million satellites from 500 to 2{,}000\,km (Table~\ref{tab:main-high}), and the 3\,h, presumed to mean 1.5\,h at dusk and 1.5\,h at dawn, take more. The claim of 500\,W\,m$^{-2}$ for up to 5\,h (Section~\ref{sec:introduction}), presumed to mean 2.5\,h at dusk and 2.5\,h at dawn, is possible on every night only above 1{,}724\,km, by the condition of Section~\ref{sec:results-shadow} for 2.5\,h, and at 2{,}000\,km it would take 12.5 million 54\,m reflectors, or 50{,}000 of about 850\,m. Even then, it would not triple the output of a solar farm, a gain of 200\%. At 2{,}000\,km, 100\,W\,m$^{-2}$ for 1\,h in each window, in the clear windows of the cloud gate, adds 1.5\% to the yearly output of a served farm on trackers and 1.9\% to one on fixed mounts (Section~\ref{sec:high-level}). The gain grows in proportion to the level and the hours, so 500\,W\,m$^{-2}$ for 2.5\,h in each window, 12.5 times the light, would raise these to 19 and 24\%, and to 45 and 55\% even if every window were clear. Of the farms that share a cone, only one is served, which leaves 13 of the 773 farms of at least 100\,MW in the band, so the yearly output of all of them together would grow by 1.6 and 1.9\%. For 2030, the company promises to raise the capacity factor of a farm, and with it its yearly output, by 1\% from 50\,W\,m$^{-2}$ for 20\,min \cite{ReflectOrbitalWebsite}. Under the assumptions of Section~\ref{sec:energy-level}, 20\,min at dusk and at dawn would add 0.4 to 0.7\% to the yearly output of a served farm from 500 to 2{,}000\,km even if every window were clear, and 0.2 to 0.3\% with the clear windows of the cloud gate. This level still takes 0.42 to 0.99 million 54\,m reflectors, against the 5{,}000 satellites the company plans for 2030.

\subsection{The deep night}
\label{sec:deep-night}Between 500 and 2{,}000\,km, the planes of a lighting constellation reach up to 3.17 to 4.91\,h of local time into the night, and those of energy up to 2.73 to 4.16\,h (Section~\ref{sec:results-width}). Yet Earth's shadow limits a service on every night to 1.39 to 2.66\,h after dusk and before dawn (Section~\ref{sec:results-shadow}), since a satellite over a target later in its night is in shadow. Local midnight needs a reflector that is sunlit while some target of the latitude band lies on the axis of Earth's shadow, from 7{,}951\,km at $e_{\min}=45^\circ$ (Section~\ref{sec:results-shadow}), above the 5{,}974\,km to which $J_2$ keeps a circular orbit sun-synchronous. Above that limit, the planes drift through local time, and only those near midnight serve at once. From 7{,}951\,km, the zenith spot is 74\,km across, and from the 12{,}276\,km that $e_{\min}=60^\circ$ needs, 114\,km, against 4.7\,km at 500\,km. Non-circular, non-sun-synchronous orbits, such as Molniya orbits, have been discussed for deep night service. Molniya orbits keep their apogee at one latitude, however, where the satellite dwells for hours \cite{Kidder1990Molniya}, but their planes do not follow the Sun, so the apogee goes round the clock in local time every 318 days, and a service on every night needs planes spread over all local times. From the apogee, the spot is 370\,km across, and some 6{,}800 54\,m reflectors would have to serve it at once. This suggests that any attempt to serve deep night would result in substantially increased light pollution beyond the intended targets. \ref{app:deep-night} gives the altitudes by latitude, the orbits that are both critically inclined and sun-synchronous, and the light from 7{,}951\,km and from the apogee of a Molniya orbit.

\subsection{Effects}

\subsubsection{Light trespass beyond the target}
\label{sec:lighting-practice}The quantities that size a constellation also set what it lights. Every spot is the projected solar disk, 4.7--18.6\,km across at zenith from 500 to 2{,}000\,km whatever the size of the reflector, and its light is steady only within 0.95 of its radius, so a service always lights more ground than it serves. For energy, most of the light misses its target and falls on the land around it (Section~\ref{sec:high-level}), at 100\,W\,m$^{-2}$ or 9{,}800\,lx at the efficacy used here, a thousand times the level of lighting. Around one target, this light exceeds the level of lighting over 60\,km$^2$ at 500\,km and 848\,km$^2$ at 2{,}000\,km for $e_{\min}=45^\circ$ (Figs.~\ref{fig:energy-footprint} and~\ref{fig:esm-energy-footprint}). A lighting service meets few of the principles that now guide outdoor lighting, which start from natural darkness and add light only for a defined purpose, only where and when it is needed, at the lowest level that serves the task, aimed and shielded so that none spills beyond the area intended, and with little blue light \cite{darksky2020principles, cms2024lightpollution}. It adds 10\,lx, the level of a lit street, across the whole spot, over streets, parks, rivers, and habitats alike, and its spill and the spots of an energy service put such light where the night would otherwise be dark. Its light comes from above and cannot be aimed at a site or shielded, aerosols scatter part of each beam across the sky \cite{kocifaj2026atmospheric}, and its spectrum is close to that of direct sunlight, rich in the blue light that the guidance asks to limit. Only control in time can be met.

\subsubsection{Impacts on the biosphere}
Artificial light at night changes the hormone levels, daily activity, and life histories of wild organisms \cite{sanders2021alanmeta, gaston2013ecological}, even below 5\,lx, with no level or spectrum yet known to be safe \cite{czarnecka2025colours}. It contributes to the decline of insects \cite{owens2020insectdeclines}, and a single intense installation alters the flight of nocturnally migrating birds \cite{vandoren2017migration}. In people, it suppresses melatonin, shifts the circadian rhythm, and disturbs sleep \cite{cho2015alanhealth, zielinska2023nighttime}. The spectrum of reflected sunlight is close to that of the daylight on which the melanopic equivalent daylight illuminance (EDI) of these effects is defined, so 10\,lx of it outdoors is a melanopic EDI of the order of 10\,lx, the most that expert recommendations allow at the eye in the three hours before sleep and ten times what they allow during it \cite{brown2022melanopic}, and in the range at which light at night has drawn a circadian response through closed eyelids \cite{tahkamo2019circadian}. The dawn window ends at sunrise, so on many nights it lights a city while most of it sleeps. Conservation bodies call for natural darkness to be restored and for zones free of artificial light along the routes of migratory species \cite{iucn2025res046, cms2024lightpollution}. Nothing in the orbit or the reflector keeps a spot away from such environments, only the choice of targets made by the operator.

\subsubsection{Brightness of the reflectors}
\label{sec:satellite-brightness}Seen from inside its spot, a 54\,m reflector is a point of reflected sunlight at $V=-16.6$ at zenith from 500\,km to $-12.9$ at $e_{\min}$ from 2{,}000\,km, from as bright as the full Moon ($-12.7$) to 37 times brighter \cite{kocifaj2026atmospheric}, and the larger reflectors with which 50{,}000 satellites would serve energy are at $V=-17.6$ to $-22.2$ at zenith (\ref{app:magnitude}). An observer in a lit spot sees 3 to 35 such points at once, and an energy target thousands of 54\,m reflectors or 87 to 557 of the larger ones, which together fill 0.13 (100\,W\,m$^{-2}$) to 1.27 (1{,}000\,W\,m$^{-2}$) times the Sun's disk at 0.9 of the Sun's surface brightness. Each reflector thus returns sunlight at nearly the Sun's radiance. Limits of exposure for the retina \cite{icnirp2013visible} bound how long such a source may be viewed, more tightly through binoculars or a telescope, which gather more of its light. Whether the reflectors stay within them is not assessed here. Outside its beam, it is seen only by the light it scatters, which is not modeled here. If it scatters a tenth, a 57\,m reflector is $V=-4.3$ from 550\,km \cite{hainaut2026constellations}. Either way, every reflector is far brighter than the $V=7$ recommended for satellites at 550\,km \cite{walker2020satcon1, hainaut2026constellations}, and the brightness of the sky that the beams and the satellites produce is beyond this paper. The constellation is in orbit and sunlit near the terminator on every night, so on every night it can be seen from wherever the sky is clear, whereas its light reaches a cloudy city such as Seattle in about one window in nine in winter and two in five in summer (Section~\ref{sec:demo-one-target}).

\subsubsection{Launches and reentries}
The number of satellites in a constellation, the mass of each spacecraft, and their lifetime together set the number of launches that are required to deploy and maintain the constellation. Each launch emits black carbon, chlorine, and other pollutants into every layer of the atmosphere \cite{Ryan2022RocketOzone, Barker2024LaunchReentryInventory, Barker2026MegaconstellationForcing}, and each reentry injects aluminum and other metals that reach the stratosphere and may deplete ozone \cite{Schulz2021AnthropogenicInjection, Murphy2023ReentryMetals, Ferreira2024ReentryOzone}. Given the large number of satellites in proposed fleets, a full life-cycle analysis and an environmental impact statement are warranted.

\subsection{Limitations}

\subsubsection{The sizing}
The general constellation is sized under an idealized hand-off, equal-light swaps taken as perfect, i.e., swaps timed to a fraction of a second, with no lit reflector held in reserve (Section~\ref{sec:handoff}). Holding one in reserve changed no count at 561.0 and 1{,}676.5\,km (Section~\ref{sec:other-checks}). Each reflector serves a spot for at least 10\,s. The slews onto and off a spot are not modeled, nor the light they put outside the target area, which grows as the dwell shortens. A city is checked on an interior spot of the reference lattice at Seattle's latitude and in Seattle itself, whose spots, placed by population, pack closer than the lattice and at 561.0\,km raise the light at an aim point to $2.24\,E_{\mathrm{aim},0}$, above the ceiling (Section~\ref{sec:demo-one-target}). Condition (iv) credits the unserved ground of a city with its own lighting at the service level. Ground beyond the city, such as Seattle's water, has none, and the ripple there is larger. Service is counted only under a clear sky. The gate of $0^\circ$ is not conservative for lighting, since a later gate moves the case that sets the width of the constellation into a long summer twilight and widens it (Section~\ref{sec:other-checks}). The minimum elevation of $45^\circ$ demonstrates the method, and a regulation that fixes another changes the counts as Table~\ref{tab:emin} shows. Lighting is sized at $60^\circ$ but not at $30^\circ$.

\subsubsection{The orbits}
The counts assume that no plane is missing. Whether a configuration survives the loss of a whole plane is not tested, and hardware would exceed the counts by the spares that an operator keeps. The closest approach of 1\,km is that of the nominal orbits. Over designs near them, it still holds for one spot at most altitudes, but not at 1{,}676.5\,km, and the cluster slots of a city come within 33 to 172\,m in one design in ten, so a city's constellation would have to be held far more tightly than one for single spots (Section~\ref{sec:tradeoff}). Drag and solar radiation pressure are assumed compensated and the RGT maintained, although neither force is small for a membrane, and the phasing of the planes must be held to a fraction of a second, i.e., to a few kilometers along the ground track. A budget for this, with the reflector's mass and attitude through the orbit, is outside this study.

\subsubsection{The model of the light}
The model takes the reflectors as flat and perfectly pointed. Slope errors, membrane deformation, and thermal distortion, which would widen and soften the spot, are outside this study. Pointing errors under active attitude control \cite{Moore2024pointingErrors} move a spot by meters, well within the margin that the service disk leaves, but a bias common to the reflectors of a train would raise the ripple at the edge of the disk above its limit, by 0.8 percentage points at $5''$ (\ref{app:pointing-errors}). Errors that differ between the reflectors serving a spot remain outside this study. The atmosphere is clear-sky transmission at a sea-level site, and aerosols and terrain would reduce or broaden the light.

\subsection{Outlook}
The configurations sized here carry the same slots in every plane of the constellation, although the planes far from the terminator serve only high latitudes, where the ground tracks converge and the light is brightest. A configuration thinned away from the terminator, whose outer planes carry fewer slots, would need fewer satellites and have a lower dynamic range. The width of the constellation, too, is set by a few cases, at an edge of the latitude band in the weeks around the December solstice (Section~\ref{sec:results-width}). The latitude bands already leave out the 5\% of targets that widen it most, and an operator could go further and accept a later or shorter service, or none, near the edges of the band in those weeks, for a narrower constellation and fewer satellites. Leaving these latitudes out for the whole year, as the latitude band of 90\% does, saves 12 to 19\% of the satellites of lighting (Section~\ref{sec:results-sensitivities}). Leaving them out only for some weeks keeps most of their service, and what it saves is not computed here. Smaller reflectors served many at a time, or a hand-off that schedules the reflectors of neighboring spots together, might be able to provide more even lighting to a target without gaps below 2{,}000\,km. These are left to future work. Beyond the design, four kinds of work are needed before such a service flies. Collision risk and the traffic management that thousands to millions of reflectors would demand must be assessed together with the other satellites and the debris at the same altitudes. The light pollution of a service must be accounted for as a whole, from the reflectors themselves, from the scattering of their beams in the atmosphere, and from the light that the lit ground and buildings reflect to the sky, which together set the brightness of the night sky over and around each spot. The cost of building and replacing a constellation must be weighed against the worth of what it serves. And the demonstrator can be measured: its spot and its profile on the ground, its pointing, and its brightness from inside and outside the beam would test the models of light used here and in the studies of sky brightness \cite{fcc2026earendil}.

\section{Conclusions}
\label{sec:conclusions}

This work designed terminator constellations of solar reflectors, whose orbits are clustered around the day--night terminator, from 500 to 2{,}000\,km, for lighting at 10\,lx and for energy at 100 to 1{,}000\,W\,m$^{-2}$. Both services are sized for 1\,h after dusk and 1\,h before dawn on every night of the year, with every serving reflector at least $45^\circ$ above the horizon (the minimum elevation) and light that rises and falls by no more than 10\% as reflectors pass.

\begin{itemize}
\item Lighting a single spot per target at 10\,lx, 5.2 to 18.6\,km across, with 54\,m reflectors, anywhere from $38^\circ$\,S to $50^\circ$\,N takes the fewest satellites, 2{,}688, at 888.3\,km. Below that altitude, the 54\,m reflector nearly over-lights the spot and fits only one configuration, of 3{,}723 satellites, at 561.0\,km, and none at 500\,km. Above it, more reflectors must serve each spot at once, 35 at 2{,}000\,km against 3 at 561.0\,km, and the count rises to 4{,}000 at 2{,}000\,km.

\item Serving a target of several spots multiplies the count by the number of spots. The median city by population, 255\,km$^2$, takes 16 spots and 59{,}568 satellites at 561.0\,km, and 2 spots and 7{,}232 and 8{,}000 satellites at 1{,}676.5 and 2{,}000\,km. Below 2{,}000\,km, these counts are lower bounds.

\item Steady light across several spots is hard to provide. Each spot spills onto its neighbors a ring of light that rises and falls with every pass, and it stays within the 10\% limit only when some 20 to 35 reflectors serve each spot at once. With 54\,m reflectors, that holds only at 2{,}000\,km, where 35 serve each spot. Below it, a city on a regular grid of spots, checked at Seattle's latitude, is not lit steadily, and at 561.0\,km only 48\% of Seattle's residents receive steady light, although Seattle, with two spots, is lit from 1{,}676.5\,km. Below 2{,}000\,km, a city could be lit steadily only by smaller reflectors, served many at a time and so in more satellites, or by a hand-off that schedules neighboring spots together, which this work does not design.

\item Serving 100\,W\,m$^{-2}$ with 54\,m reflectors, anywhere from $31^\circ$\,S to $45^\circ$\,N, requires 0.85 to 1.97 million satellites from 500 to 2{,}000\,km, and ten times as many at 1{,}000\,W\,m$^{-2}$. One spot covers nearly every solar farm, and lighting flown as a constellation of its own beside it adds less than 0.5\%.

\item Earth's shadow allows a second hour only above 1{,}045\,km, where it adds 15 to 28\% to energy and, from 1{,}257.1\,km, 8 to 58\% to lighting. Local midnight needs orbits of 7{,}951 to 12{,}276\,km at minimum elevations of $45^\circ$ to $60^\circ$, beyond the 5{,}974\,km up to which a circular orbit stays sun-synchronous, with spots 74 to 114\,km across.

\item Raising the minimum elevation from $45^\circ$ to $60^\circ$ multiplies the count by 1.7 to 2.0 for energy and 2.3 to 3.2 for lighting, while lower elevations and higher orbits spread more light beyond the target.
\end{itemize}

Reflect Orbital's planned 50{,}000 satellites with 54\,m reflectors could light a single spot with less than a tenth of the fleet, and the median city with, by the lower bounds above, less than half of it from 888.3\,km up, but whether that light stays steady across a city without spilling beyond it is doubtful. Energy would take 17 to 39 times the fleet at 100\,W\,m$^{-2}$ and ten times that at 1{,}000\,W\,m$^{-2}$, or, with 50{,}000 satellites, reflectors of 223 to 339\,m and 706 to 1{,}072\,m. Before such a constellation is deployed, its impact on space traffic management, the night sky, the atmosphere, wildlife and people, and its cost against the service it provides must be assessed.

\FloatBarrier
\subsection*{Acknowledgements}
The author would like to acknowledge Prof. Dr. Gabriela Schaepman-Strub for her support of this project, as well as Dr. Nitin Bathla and Dr. Cengiz Akandil for helpful comments about urban and industrial lighting, respectively.

\section*{Declarations}

\subsection*{Funding}
This work was supported by an Early-Career Fellowship at the Collegium Helveticum for the project ``Under a False Moon: The Celestial Sphere in the Anthropocene''.

\subsection*{Competing interests}
The author has no competing interests to declare that are relevant to the content of this article.

\subsection*{Data, material and code availability}
The code for this analysis, with which the constellations are designed, is available from the author upon reasonable request. A script in Python that needs only its standard library and computes the count for energy, Eqs.~\eqref{eq:high-closed-form} and \eqref{eq:n-cone}, is given in \ref{app:n-cone-script} and as a separate file of the Electronic Supplementary Material. The input data are public. The cloud cover is ERA5 for 2015--2025 \cite{hersbach2023era5data}, the cities are those of the GHS Urban Centre Database (R2024A) \cite{ghsl_ucdb2024} with their residents from the GHS-POP grid (R2023A) \cite{ghs_pop_2023}, and the solar farms combine the outlines of Zeng et al.\ \cite{Zeng2025} with the capacities of Mantilla-Guerra et al.\ \cite{MantillaGuerra2026}. A manifest that comes with the code lists the version of each input, with its SHA-256, and the script that produced each output. The color maps devon (Fig.~\ref{fig:one-target}) and oslo (Fig.~\ref{fig:energy-area}) are from the Scientific Colour Maps of Crameri et al.\ \cite{crameri2020misuse}.

\subsection*{Author contributions}
\textbf{Miles Timpe:} Conceptualization, Methodology, Software, Formal analysis, Data curation, Visualization, Writing -- original draft, Writing -- review \& editing.

\subsection*{Electronic Supplementary Material}
The Electronic Supplementary Material (ESM), Sections S1 to S13, gives the proposed and flown reflector systems, the optimal reflector, supporting derivations, validation, the width of the constellation against the latitude band, with its coverage through the year at the other altitudes, the 100 drawn cities, spots placed by population, the configurations behind the counts, sensitivities, where the reflected light falls around an energy target at other altitudes, what serving the deep night would take, the brightness of the reflectors, and energy's count against an ideal constellation, for a fixed fleet, and as a script, and is available as an ancillary file with this preprint.

\section*{References}
\bibliographystyle{astrobib}
\bibliography{references}

\begin{thebibliography}{100}
\expandafter\ifx\csname urlstyle\endcsname\relax
  \providecommand{\doi}[1]{doi:\discretionary{}{}{}#1}\else
  \providecommand{\doi}{doi:\discretionary{}{}{}\begingroup
  \urlstyle{rm}\Url}\fi

\bibitem{Oberth1923}
Oberth H. \emph{Die Rakete zu den Planetenr{\"a}umen}. M{\"u}nchen \& Berlin:
  R. Oldenbourg, 1923.

\bibitem{Oberth1929}
Oberth H. \emph{Wege zur Raumschiffahrt}. M{\"u}nchen \& Berlin: R. Oldenbourg,
  1929.

\bibitem{ehricke1979spacelight}
{Ehricke} KA. {Space light: space industrial enhancement of the solar option}.
  \emph{Acta Astronautica}, 1979, 6(12): 1515--1633,
  \doi{10.1016/0094-5765(79)90003-1}.

\bibitem{canadyallen1982solarreflectors}
{Canady} JE Jr, {Allen} JL Jr. {Illumination from space with orbiting
  solar-reflector spacecraft}. NASA Technical Paper TP-2065, NASA Langley
  Research Center, Hampton, VA, 1982, {NTRS} 19820025545,
  \url{https://ntrs.nasa.gov/citations/19820025545}.

\bibitem{Billman1977energyEcon}
Billman KW, Gilbreath WP, Bowen SW. Introductory assessment of orbiting
  reflectors for terrestrial power generation. NASA Technical Memorandum TM
  X-73230, NASA Ames Research Center, Moffett Field, CA, 1977, {NTRS}
  19790014444, \url{https://ntrs.nasa.gov/citations/19790014444}.

\bibitem{Lior2013spacemirrorsustainability}
Lior N. Mirrors in the sky: Status, sustainability, and some supporting
  materials experiments. \emph{Renewable and Sustainable Energy Reviews}, 2013,
  18: 401--415, \doi{10.1016/j.rser.2012.09.008}.

\bibitem{ReflectOrbitalWebsite}
{Reflect Orbital}. Reflect Orbital. \url{https://www.reflectorbital.com}, 2026,
  archived 8 December 2026 at
  \url{https://web.archive.org/web/20261208214236/https://www.reflectorbital.com/}
  (calculator at
  \url{https://web.archive.org/web/20261208214254/https://www.reflectorbital.com/energy}).
  Accessed 8 December 2026.

\bibitem{ehricke1977powersoletta}
{Ehricke} KA. {Power Soletta: An industrial sun for Europe: Possibilities for
  an economically feasible supply with solar energy}. \emph{Astronautik}, 1977,
  14(3): 85--87.

\bibitem{Fraas2012osrEnergy}
Fraas LM. Mirrors in space for low-cost terrestrial solar electric power at
  night. In \emph{2012 38th IEEE Photovoltaic Specialists Conference}, 2012,
  002862--002867, \doi{10.1109/pvsc.2012.6318186}.

\bibitem{Fraas2013osrEnergy}
Fraas LM, Palisoc A, Derbes B. Mirrors in Dawn Dusk Orbit for Low-Cost
  Terrestrial Solar Electric Power in the Evening. In \emph{51st {AIAA}
  Aerospace Sciences Meeting}, 2013, \doi{10.2514/6.2013-1191}.

\bibitem{Celik2022EnhancingSolarPower}
{\c{C}}elik O, Viale A, Oderinwale T, Sulbhewar LN, McInnes CR. Enhancing
  terrestrial solar power using orbiting solar reflectors. \emph{Acta
  Astronautica}, 2022, 195: 276--286, \doi{10.1016/j.actaastro.2022.03.015}.

\bibitem{Viale2023referenceArchtictureSBSP}
Viale A, {\c{C}}elik O, Oderinwale T, Sulbhewar LN, McInnes CR. A reference
  architecture for orbiting solar reflectors to enhance terrestrial solar power
  plant output. \emph{Advances in Space Research}, 2023, 72(4): 1304--1348,
  \doi{10.1016/j.asr.2023.05.037}.

\bibitem{ehricke1981weathermanipulation}
{Ehricke} KA. {Contributions of Space Reflector Technology to Food Production,
  Local Weather Manipulation and Energy Supply, 1985--2020}. \emph{Journal of
  the British Interplanetary Society}, 1981, 34: 511--518.

\bibitem{Biktimirov2022spaceadsdesign}
{Biktimirov} S, {Ivanov} D, {Pritykin} D. {A satellite formation to display
  pixel images from the sky: Mission design and control algorithms}.
  \emph{Advances in Space Research}, 2022, 69(11): 4026--4044,
  \doi{10.1016/j.asr.2022.03.018}.

\bibitem{Biktimirov2022spaceadsecon}
Biktimirov S, Belyj G, Pritykin D. Satellite Formation Flying for Space
  Advertising: From Technically Feasible to Economically Viable.
  \emph{Aerospace}, 2022, 9(8): 419, \doi{10.3390/aerospace9080419}.

\bibitem{Nelson1967ReflectingSatellite}
Nelson B. Reflecting Satellite: {NASA} Study Causes Concern among Astronomers.
  \emph{Science}, 1967, 155(3760): 304--306,
  \doi{10.1126/science.155.3760.304}.

\bibitem{GoodyearABLE1966}
{Goodyear Aerospace Corporation}. Project {ABLE} Final Report, Volume {I}:
  Summary. Report GER-12885, Goodyear Aerospace Corporation, Akron, OH, 1966,
  prepared for NASA Marshall Space Flight Center under contract NAS8-20668.
  NASA CR-149530, NTRS 19770071989,
  \url{https://ntrs.nasa.gov/citations/19770071989}.

\bibitem{Buckingham1968OrbitingReflectors}
Buckingham AG, Watson HM. Basic concepts of orbiting reflectors. \emph{Journal
  of Spacecraft and Rockets}, 1968, 5(7): 851--854, \doi{10.2514/3.29370},
  presented as AIAA Paper 67-786, October 1967.

\bibitem{Melnikov2020Znamya}
Melnikov VM, Koshelev VA. Development of Space-Based Film Reflector of 20 m
  Diameter ({Znamya-2} Experiment). In \emph{Large Space Structures Formed by
  Centrifugal Forces}, CRC Press, 2020, 121--132,
  \doi{10.1201/9781003078203-7}, first published 1998 by Gordon and Breach.

\bibitem{mcdowell1993jsr143}
McDowell J. Jonathan's Space Report, No. 143.
  \url{https://planet4589.org/space/jsr/back/news.143.txt}, 1993, issue of 10
  February 1993. Accessed 25 October 2026.

\bibitem{Starovoytov2017IlluminationProblems}
Starovoytov EI, Poklad MN. Problems in the {Earth}'s surface orbital
  illumination systems implementation. \emph{Engineering Journal: Science and
  Innovation}, 2017, (5), \doi{10.18698/2308-6033-2017-5-1622}, in Russian.

\bibitem{Starovoytov2018SpaceIllumination}
Starovoytov EI. Possible Uses of Equipment in Space to Control Earth Surface
  Illumination. \emph{Light \& Engineering}, 2018, 26(1): 32--39,
  \doi{10.33383/2017-059}.

\bibitem{Gordon2025Swarms}
Gordon RAD, McInnes CR. Formation-flying for orbital reflector swarms. In
  \emph{76th International Astronautical Congress}, Sydney, Australia, 2025,
  paper IAC-25,C1,9,9,x98303.

\bibitem{fcc2026earendil}
{Federal Communications Commission, Space Bureau}. Reflect Orbital Inc.,
  Application for Authority to Construct, Launch, and Operate a
  Non-Geostationary Orbit Satellite in the Space Operation and Space Research
  Services: Order and Authorization. DA 26-706, ICFS File No.\
  SAT-LOA-20250701-00129, Call Sign S00711, adopted and released 9 July 2026,
  \url{https://docs.fcc.gov/public/attachments/DA-26-706A1.pdf}, 2026, reissued
  with a deferred surety-bond deadline by Order on Reconsideration DA 26-1101,
  9 October 2026. Accessed 16 November 2026.

\bibitem{kocifaj2026atmospheric}
Kocifaj M, Bakos G{\'A}, Kundracik F. Atmospheric Light Pollution by Proposed
  Reflect Orbital Space Mirrors. \emph{The Astrophysical Journal Letters},
  2026, 1008(1): L25, \doi{10.3847/2041-8213/ae9551}.

\bibitem{ocallaghan2026mittr}
O'Callaghan J. This company's plans to deploy space mirrors could jeopardize
  the night sky for many. MIT Technology Review, 21 August 2026,
  \url{https://www.technologyreview.com/2026/08/21/1142755/space-mirrors-night-sky/},
  2026, accessed 25 October 2026.

\bibitem{darksky2020principles}
{DarkSky International}, {Illuminating Engineering Society}. Five Principles
  for Responsible Outdoor Lighting.
  \url{https://darksky.org/resources/guides-and-how-tos/lighting-principles/},
  2020, accessed 3 December 2026.

\bibitem{cms2024lightpollution}
{Convention on the Conservation of Migratory Species of Wild Animals}.
  International Light Pollution Guidelines for Migratory Species.
  \url{https://www.cms.int/publication/international-light-pollution-guidelines-migratory-species},
  2024, accessed 3 December 2026.

\bibitem{iucn2025res046}
{IUCN World Conservation Congress}. Resolution 8.046: Global strategy for
  natural darkness restoration: protecting key habitats and mitigating light
  pollution.
  \url{https://portals.iucn.org/library/sites/library/files/resrecfiles/WCC_2025_RES_046_EN.pdf},
  2025, accessed 3 December 2026.

\bibitem{sanders2021alanmeta}
Sanders D, Frago E, Kehoe R, Patterson C, Gaston KJ. A meta-analysis of
  biological impacts of artificial light at night. \emph{Nature Ecology \&
  Evolution}, 2021, 5(1): 74--81, \doi{10.1038/s41559-020-01322-x}.

\bibitem{owens2020insectdeclines}
Owens AC, Cochard P, Durrant J, Farnworth B, Perkin EK, Seymoure B. Light
  pollution is a driver of insect declines. \emph{Biological Conservation},
  2020, 241: 108259, \doi{10.1016/j.biocon.2019.108259}.

\bibitem{zielinska2023nighttime}
Zielinska-Dabkowska KM, Schernhammer ES, Hanifin JP, Brainard GC. Reducing
  nighttime light exposure in the urban environment to benefit human health and
  society. \emph{Science}, 2023, 380(6650): 1130--1135,
  \doi{10.1126/science.adg5277}.

\bibitem{zhu2026osrEcologicalHarm}
Zhu J, Fu L. Ecological risks of orbital solar reflectors. \emph{Science},
  2026, 392(6803): 1132, \doi{10.1126/science.aeh6580}.

\bibitem{en13201-2}
{CEN}. {EN} 13201-2:2015 Road lighting -- Part 2: Performance requirements.
  {European Standard}, European Committee for Standardization, Brussels, 2015.

\bibitem{en12464-2-2024}
{CEN}. {EN} 12464-2:2024 Light and lighting - Lighting of work places - Part 2:
  Outdoor work places. European standard, European Committee for
  Standardization, Brussels, 2024, supersedes EN 12464-2:2014.

\bibitem{nchrp498}
Ellis RD, Amos S, Kumar A. Illumination Guidelines for Nighttime Highway Work.
  NCHRP Report 498, Transportation Research Board, Washington, DC, 2003.

\bibitem{iec61853-1}
{IEC}. {IEC} 61853-1:2011 Photovoltaic ({PV}) module performance testing and
  energy rating -- Part 1: Irradiance and temperature performance measurements
  and power rating. {International Standard}, International Electrotechnical
  Commission, Geneva, 2011.

\bibitem{reflectorbital2025fcc}
{Reflect Orbital, Inc}. Application for Authority to Construct, Launch, and
  Operate a Non-Geostationary Orbit Satellite in the Space Operation, Space
  Research, and Earth Exploration Satellite Services. FCC International
  Communications Filing System, File No.\ SAT-LOA-20250701-00129, 2025,
  available at
  \url{https://fccprod.servicenowservices.com/icfs?id=ibfs\_application\_summary\&number=SAT-LOA-20250701-00129}.

\bibitem{Oderinwale2022RPG}
Oderinwale T, McInnes CR. Economic feasibility of alternative technological
  concepts to harness renewable energy from space. In \emph{11th International
  Conference on Renewable Power Generation (RPG 2022)}, IET Conference
  Proceedings, 2022, 130--134, \doi{10.1049/icp.2022.1687}.

\bibitem{Oderinwale2022AppliedEnergy}
Oderinwale T, McInnes CR. Enhancing solar energy generation and usage: Orbiting
  solar reflectors as alternative to energy storage. \emph{Applied Energy},
  2022, 317: 119154, \doi{10.1016/j.apenergy.2022.119154}.

\bibitem{Bailet2022osrs}
Viale A, {\c{C}}elik O, Oderinwale T, Sulbhewar LN, Bailet G, McInnes CR.
  Towards the commercial development of orbiting reflectors: a technology
  demonstration roadmap. In \emph{73rd International Astronautical Congress},
  Paris, France, 2022, paper IAC-22,C3,2,1,x70070.

\bibitem{Salazar2026polarEquitorialOrbits}
Salazar FJT, de~Almeida~Prado AFB, de~Moraes RV. Sun-synchronous Solar
  Reflector Orbits designed for Illumination from Space. \emph{Revista Mexicana
  de Astronom{\'i}a y Astrof{\'i}sica}, 2026, 62(1): 28--38,
  \doi{10.22201/ia.30618649e.2026.62.01.7468}.

\bibitem{celik2024sbsp}
{{\c{C}}elik} O, {McInnes} CR. {A constellation design for orbiting solar
  reflectors to enhance terrestrial solar energy}. \emph{Acta Astronautica},
  2024, 217: 145--161, \doi{10.1016/j.actaastro.2024.01.031}.

\bibitem{Celik2021AnalyticalModel}
{\c{C}}elik O, McInnes CR. An Analytical Model for Solar Energy Reflected from
  Space with Selected Applications. \emph{Advances in Space Research}, 2022,
  69(1): 647--663, \doi{10.1016/j.asr.2021.10.033}.

\bibitem{Celik2023generic3Dmodel}
{\c{C}}elik O, McInnes CR. A generic three-dimensional model for solar energy
  reflected from mirrors in circular orbits. \emph{Advances in Space Research},
  2023, 72(11): 5047--5069, \doi{10.1016/j.asr.2023.09.046}.

\bibitem{Moore2024pointingErrors}
Moore I, Sulbhewar LN, {\c{C}}elik O, McInnes CR. The effects of pointing error
  sources on energy delivery from orbiting solar reflectors. \emph{Acta
  Astronautica}, 2024, 222: 563--572, \doi{10.1016/j.actaastro.2024.06.020}.

\bibitem{sidick2025beambrightness}
Sidick E, Nowack B, Semmelhack T. Night Sky Brightness Caused by Orbital
  Reflectors. In \emph{39th Annual Small Satellite Conference}, Salt Lake City,
  UT, 2025, paper SSC25-P2-61,
  \url{https://digitalcommons.usu.edu/smallsat/2025/all2025/98}.

\bibitem{Sizentsev2017SubpolarSafety}
Sizentsev GA. Evaluating the safety of systems for lighting subpolar towns from
  orbit. \emph{Space Engineering and Technology}, 2017, (3(18)), in Russian;
  \url{https://sciup.org/143164943}.

\bibitem{spaceregattaSKO}
{Space Regatta Consortium}. Sistemy kosmicheskogo osveshcheniya gorodov i
  vysokoshirotnykh rayonov [{S}pace lighting systems for cities and
  high-latitude regions].
  \url{http://www.space-regatta.ru/index.php/sistema-kosmicheskogo-osveshcheniya},
  2023, in Russian. Undated page; archived 16 January 2023 at
  \url{https://web.archive.org/web/20230116224948/http://www.space-regatta.ru/index.php/sistema-kosmicheskogo-osveshcheniya}.
  Accessed 16 November 2026.

\bibitem{nga2014wgs84}
{National Geospatial-Intelligence Agency}. World Geodetic System 1984: Its
  Definition and Relationships with Local Geodetic Systems. Technical Report
  NGA.STND.0036\_1.0.0\_WGS84, National Geospatial-Intelligence Agency, 2014,
  version 1.0.0.

\bibitem{brouwer1959}
Brouwer D. Solution of the problem of artificial satellite theory without drag.
  \emph{The Astronomical Journal}, 1959, 64: 378--397, \doi{10.1086/107958}.

\bibitem{lyddane1963}
Lyddane RH. Small eccentricities or inclinations in the {Brouwer} theory of the
  artificial satellite. \emph{The Astronomical Journal}, 1963, 68: 555--558,
  \doi{10.1086/109179}.

\bibitem{Robertson2015penumbra}
Robertson R, Flury J, Bandikova T, Schilling M. Highly physical penumbra solar
  radiation pressure modeling with atmospheric effects. \emph{Celestial
  Mechanics and Dynamical Astronomy}, 2015, 123(2): 169--202,
  \doi{10.1007/s10569-015-9637-0}.

\bibitem{hottel1976}
Hottel HC. A simple model for estimating the transmittance of direct solar
  radiation through clear atmospheres. \emph{Solar Energy}, 1976, 18(2):
  129--134, \doi{10.1016/0038-092X(76)90045-1}.

\bibitem{prsa2016nominal}
{Pr{\v{s}}a} A, {Harmanec} P, {Torres} G, {Mamajek} E, {Asplund} M, {Capitaine}
  N, {Christensen-Dalsgaard} J, {Depagne} {\'E}, {Haberreiter} M, {Hekker} S,
  {Hilton} J, {Kopp} G, {Kostov} V, {Kurtz} DW, {Laskar} J, {Mason} BD,
  {Milone} EF, {Montgomery} M, {Richards} M, {Schmutz} W, {Schou} J, {Stewart}
  SG. {Nominal Values for Selected Solar and Planetary Quantities: IAU 2015
  Resolution B3}. \emph{The Astronomical Journal}, 2016, 152(2): 41,
  \doi{10.3847/0004-6256/152/2/41}.

\bibitem{cox2000allen}
Cox AN, editor. \emph{Allen's Astrophysical Quantities}. 4th edition, New York:
  AIP Press and Springer, 2000, solar limb darkening: Sect.~14.7.

\bibitem{Mortari2004flower}
Mortari D, Wilkins MP, Bruccoleri C. The Flower Constellations. \emph{The
  Journal of the Astronautical Sciences}, 2004, 52(1--2): 107--127,
  \doi{10.1007/BF03546424}.

\bibitem{Avendano2013lattice2D}
Avenda{\~n}o ME, Davis JJ, Mortari D. The {2-D} lattice theory of {Flower
  Constellations}. \emph{Celestial Mechanics and Dynamical Astronomy}, 2013,
  116(4): 325--337, \doi{10.1007/s10569-013-9493-8}.

\bibitem{Lifson2024shells}
Lifson M, Arnas D, Avenda{\~n}o ME, Linares R. Method for Generating Closely
  Packed Orbital Shells and Orbital Capacity Implications. \emph{Journal of
  Guidance, Control, and Dynamics}, 2024, 47(9): 1759--1777,
  \doi{10.2514/1.G008301}.

\bibitem{Arnas2021slotting}
Arnas D, Lifson M, Linares R, Avenda{\~n}o ME. Definition of Low Earth Orbit
  slotting architectures using {2D} lattice flower constellations.
  \emph{Advances in Space Research}, 2021, 67(11): 3696--3711,
  \doi{10.1016/j.asr.2020.04.021}.

\bibitem{Speckman1990lineofsight}
Speckman LE, Lang TJ, Boyce WH. An analysis of the line of sight vector between
  two satellites in common altitude circular orbits. In \emph{Astrodynamics
  Conference}, Portland, OR: American Institute of Aeronautics and
  Astronautics, 1990, 866--874, \doi{10.2514/6.1990-2988}, {AIAA} Paper
  90-2988.

\bibitem{boley2026rings}
{Boley} AC, {Lawler} SM, {Rein} H. {Rings in the Sky: Orbital Data Centres and
  Potential Impacts to Astronomy and the Sky}. \emph{The Astronomical Journal},
  2026, 172(6): 346, \doi{10.3847/1538-3881/aebbbb}.

\bibitem{Luders1961zonal}
L{\"u}ders RD. Satellite Networks for Continuous Zonal Coverage. \emph{ARS
  Journal}, 1961, 31(2): 179--184, \doi{10.2514/8.5422}.

\bibitem{ansi2017c13610}
{American National Standards Institute}. {ANSI C136.10-2017}: American National
  Standard for Roadway and Area Lighting Equipment -- Locking-Type Photocontrol
  Devices and Mating Receptacles -- Physical and Electrical Interchangeability
  and Testing, 2017.

\bibitem{azdot_photocontrols}
{Arizona Department of Transportation}. 736 Photo Electric Controls Evaluation
  Table.
  \url{https://apps.azdot.gov/files/Planning/Research-Center/Evaluation-Tables/736-Photo-Electric-Controls-Evaluation-Table.pdf},
  accessed 12 November 2026.

\bibitem{ams_civiltwilight}
{American Meteorological Society}. Civil twilight. Glossary of Meteorology,
  \url{https://glossary.ametsoc.org/wiki/Civil_twilight}, accessed 12 November
  2026.

\bibitem{ieee1789}
{IEEE}. {IEEE} Recommended Practices for Modulating Current in High-Brightness
  {LEDs} for Mitigating Health Risks to Viewers. IEEE Std 1789-2015, Institute
  of Electrical and Electronics Engineers, 2015,
  \doi{10.1109/IEEESTD.2015.7118618}.

\bibitem{ghsl_ucdb2024}
Mari~Rivero I, Melchiorri M, Florio P, Schiavina M, Goch K, Politis P, Uhl JH,
  Pesaresi M, Maffenini L, Sulis P, Crippa M, Guizzardi D, Pisoni E, Belis C,
  Jacome Felix~Oom D, Branco A, Mwaniki D, Kochulem E, Githira D, Carioli A,
  Ehrlich D, Tommasi P, Kemper T, Dijkstra L. {GHS-UCDB R2024A} -- {GHS} Urban
  Centre Database 2025, version 1.2. Dataset, European Commission, Joint
  Research Centre (JRC), 2024,
  \doi{10.2905/1a338be6-7eaf-480c-9664-3a8ade88cbcd}, last updated 15 May 2026.

\bibitem{melchiorri2024statsinthecity}
Melchiorri M, Mari~Rivero I, Florio P, Schiavina M, Krasnodebska K, Politis P,
  Uhl J, Pesaresi M, Maffenini L, Sulis P, Crippa M, Guizzardi D, Pisoni E,
  Belis C, Oom D, Branco A, Mwaniki D, Githira D, Kochulem E, Tommasi P,
  Carioli A, Ehrlich D, Kemper T, Dijkstra L. Stats in the City -- the {GHSL}
  Urban Centre Database 2025. Technical Report JRC139768, Publications Office
  of the European Union, Luxembourg, 2024, \doi{10.2760/3046391}.

\bibitem{ghs_pop_2023}
Schiavina M, Freire S, Carioli A, MacManus K. {GHS-POP R2023A} -- {GHS}
  population grid multitemporal (1975--2030). European Commission, Joint
  Research Centre (JRC), 2023,
  \doi{10.2905/2FF68A52-5B5B-4A22-8F40-C41DA8332CFE}.

\bibitem{Zeng2025}
Zeng X, Sun W, Jia M, Xue Z, Zhou C, Sun L. Global high-resolution mapping of
  photovoltaic power plants from 2019 to 2025 using unsupervised index-based
  multi-source data fusion method. \emph{International Journal of Applied Earth
  Observation and Geoinformation}, 2025, 145: 105005,
  \doi{10.1016/j.jag.2025.105005}.

\bibitem{MantillaGuerra2026}
Mantilla-Guerra A, Mejia-Escobar C, Azorin-Lopez J, Garcia-Rodriguez J. Global
  Dataset of Solar Power Plants: Multidimensional Integration and Analysis.
  \emph{Eng}, 2026, 7(7): 343, \doi{10.3390/eng7070343}.

\bibitem{Stephens1978WaterClouds}
Stephens GL. Radiation profiles in extended water clouds. {II}:
  Parameterization schemes. \emph{Journal of the Atmospheric Sciences}, 1978,
  35(11): 2123--2132, \doi{10.1175/1520-0469(1978)035<2123:RPIEWC>2.0.CO;2}.

\bibitem{Bohren2006AtmosphericRadiation}
Bohren CF, Clothiaux EE. \emph{Fundamentals of Atmospheric Radiation: An
  Introduction with 400 Problems}. Weinheim: Wiley-VCH, 2006,
  \doi{10.1002/9783527618620}.

\bibitem{hersbach2023era5data}
Hersbach H, Bell B, Berrisford P, Biavati G, Hor{\'a}nyi A, Mu{\~n}oz~Sabater
  J, Nicolas J, Peubey C, Radu R, Rozum I, Schepers D, Simmons A, Soci C, Dee
  D, Th{\'e}paut JN. ERA5 hourly data on single levels from 1940 to present.
  Copernicus Climate Change Service (C3S) Climate Data Store (CDS), 2023,
  \doi{10.24381/cds.adbb2d47}, accessed 19 October 2026.

\bibitem{hersbach2020era5reanalysis}
Hersbach H, Bell B, Berrisford P, Hirahara S, Hor{\'a}nyi A, Mu{\~n}oz-Sabater
  J, Nicolas J, Peubey C, Radu R, Schepers D, Simmons A, Soci C, Abdalla S,
  Abellan X, Balsamo G, Bechtold P, Biavati G, Bidlot J, Bonavita M, De~Chiara
  G, Dahlgren P, Dee D, Diamantakis M, Dragani R, Flemming J, Forbes R, Fuentes
  M, Geer A, Haimberger L, Healy S, Hogan RJ, H{\'o}lm E, Janiskov{\'a} M,
  Keeley S, Laloyaux P, Lopez P, Lupu C, Radnoti G, de~Rosnay P, Rozum I,
  Vamborg F, Villaume S, Th{\'e}paut JN. The {ERA5} global reanalysis.
  \emph{Quarterly Journal of the Royal Meteorological Society}, 2020, 146(730):
  1999--2049, \doi{10.1002/qj.3803}.

\bibitem{icaoa14v1}
{ICAO}. Annex 14 to the Convention on International Civil Aviation -
  Aerodromes, Volume {I}: Aerodrome Design and Operations. Annex, International
  Civil Aviation Organization, Montr{\'e}al, 2018, 8th edition, \S 5.3.24,
  Apron floodlighting; and later amendments.

\bibitem{nfpa101}
{NFPA}. {NFPA} 101: Life Safety Code. Code, National Fire Protection
  Association, Quincy, MA, 2018, \S\,7.9.2, Performance of system.

\bibitem{mavromatakis2017lowirradiance}
Mavromatakis F, Vignola F, Marion B. Low irradiance losses of photovoltaic
  modules. \emph{Solar Energy}, 2017, 157: 496--506,
  \doi{10.1016/j.solener.2017.08.062}.

\bibitem{thimijan1983lightunits}
Thimijan RW, Heins RD. Photometric, radiometric, and quantum light units of
  measure: a review of procedures for interconversion. \emph{HortScience},
  1983, 18(6): 818--822, \doi{10.21273/HORTSCI.18.6.818}.

\bibitem{vaniersel2017adaptive}
van Iersel MW, Gianino D. An adaptive control approach for light-emitting diode
  lights can reduce the energy costs of supplemental lighting in greenhouses.
  \emph{HortScience}, 2017, 52(1): 72--77, \doi{10.21273/HORTSCI11385-16}.

\bibitem{pvgis53}
{European Commission, Joint Research Centre}. Photovoltaic Geographical
  Information System ({PVGIS}), version 5.3.
  \url{https://joint-research-centre.ec.europa.eu/photovoltaic-geographical-information-system-pvgis_en},
  2026, {PVcalc} tool, accessed 25 November 2026.

\bibitem{Turyshev2026Debris}
Turyshev SG. {Orbital debris in Earth orbit: operations, stability, control,
  and market formation}. \emph{Acta Astronautica}, 2026, 247: 652--668,
  \doi{10.1016/j.actaastro.2026.05.026}.

\bibitem{Lewis2020DebrisDynamics}
Lewis HG. {Understanding long-term orbital debris population dynamics}.
  \emph{Journal of Space Safety Engineering}, 2020, 7(3): 164--170,
  \doi{10.1016/j.jsse.2020.06.006}.

\bibitem{Kidder1990Molniya}
Kidder SQ, Vonder~Haar TH. {On the use of satellites in Molniya orbits for
  meteorological observation of middle and high latitudes}. \emph{Journal of
  Atmospheric and Oceanic Technology}, 1990, 7(3): 517--522,
  \doi{10.1175/1520-0426(1990)007<0517:OTUOSI>2.0.CO;2}.

\bibitem{gaston2013ecological}
Gaston KJ, Bennie J, Davies TW, Hopkins J. The ecological impacts of nighttime
  light pollution: a mechanistic appraisal. \emph{Biological Reviews}, 2013,
  88(4): 912--927, \doi{10.1111/brv.12036}.

\bibitem{czarnecka2025colours}
Czarnecka M, Grubisic M, Pilotto F, Jechow A, H{\"o}lker F. Colours of the
  Night: Spectrum-Specific Impacts of Light Pollution on Biota. \emph{Global
  Change Biology}, 2025, 31(10): e70569, \doi{10.1111/gcb.70569}.

\bibitem{vandoren2017migration}
Van~Doren BM, Horton KG, Dokter AM, Klinck H, Elbin SB, Farnsworth A.
  High-intensity urban light installation dramatically alters nocturnal bird
  migration. \emph{Proceedings of the National Academy of Sciences}, 2017,
  114(42): 11175--11180, \doi{10.1073/pnas.1708574114}.

\bibitem{cho2015alanhealth}
Cho Y, Ryu SH, Lee BR, Kim KH, Lee E, Choi J. Effects of artificial light at
  night on human health: A literature review of observational and experimental
  studies applied to exposure assessment. \emph{Chronobiology International},
  2015, 32(9): 1294--1310, \doi{10.3109/07420528.2015.1073158}.

\bibitem{brown2022melanopic}
Brown TM, Brainard GC, Cajochen C, Czeisler CA, Hanifin JP, Lockley SW, Lucas
  RJ, M{\"u}nch M, O'Hagan JB, Peirson SN, Price LLA, Roenneberg T, Schlangen
  LJM, Skene DJ, Spitschan M, Vetter C, Zee PC, Wright KP. Recommendations for
  daytime, evening, and nighttime indoor light exposure to best support
  physiology, sleep, and wakefulness in healthy adults. \emph{PLOS Biology},
  2022, 20(3): e3001571, \doi{10.1371/journal.pbio.3001571}.

\bibitem{tahkamo2019circadian}
T{\"a}hk{\"a}m{\"o} L, Partonen T, Pesonen AK. Systematic review of light
  exposure impact on human circadian rhythm. \emph{Chronobiology
  International}, 2019, 36(2): 151--170, \doi{10.1080/07420528.2018.1527773}.

\bibitem{icnirp2013visible}
{International Commission on Non-Ionizing Radiation Protection}. {ICNIRP}
  Guidelines on Limits of Exposure to Incoherent Visible and Infrared
  Radiation. \emph{Health Physics}, 2013, 105(1): 74--96,
  \doi{10.1097/HP.0b013e318289a611}.

\bibitem{hainaut2026constellations}
{Hainaut} OR. {Large or bright satellite constellations: Effects on
  observations, including background sky brightness}. \emph{Astronomy \&
  Astrophysics}, 2026, 712: A241, \doi{10.1051/0004-6361/202660006}.

\bibitem{walker2020satcon1}
Walker C, Hall J, Allen L, Green R, Seitzer P, Tyson T, Bauer A, Krafton K,
  Lowenthal J, Parriott J, Puxley P, Abbott T, Bakos G, Barentine J, Bassa C,
  Blakeslee J, Bradshaw A, Cooke J, Devost D, Galad{\'\i}-Enr{\'\i}quez D,
  Haase F, Hainaut O, Heathcote S, Jah M, Krantz H, Kucharski D, McDowell J,
  Mr{\'o}z P, Otarola A, Pearce E, Rawls M, Saunders C, Seaman R, Siminski J,
  Snyder A, Storrie-Lombardi L, Tregloan-Reed J, Wainscoat R, Williams A,
  Yoachim P. Impact of Satellite Constellations on Optical Astronomy and
  Recommendations Toward Mitigations. \emph{Bulletin of the AAS}, 2020, 52(2),
  \doi{10.3847/25c2cfeb.346793b8}, report of the SATCON1 workshop.

\bibitem{Ryan2022RocketOzone}
Ryan RG, Marais EA, Balhatchet CJ, Eastham SD. {Impact of rocket launch and
  space debris air pollutant emissions on stratospheric ozone and global
  climate}. \emph{Earth's Future}, 2022, 10(6): e2021EF002612,
  \doi{10.1029/2021EF002612}.

\bibitem{Barker2024LaunchReentryInventory}
Barker CR, Marais EA, McDowell JC. {Global 3D rocket launch and re-entry air
  pollutant and CO$_2$ emissions at the onset of the megaconstellation era}.
  \emph{Scientific Data}, 2024, 11: 1079, \doi{10.1038/s41597-024-03910-z}.

\bibitem{Barker2026MegaconstellationForcing}
Barker CR, Marais EA, Tan EYP, Eastham SD, Diskin GS, DiGangi JP, Choi Y,
  Rollins AW, Waxman E, Bui TP, Gatebe CK, Dean-Day J, Poudyal R. {Radiative
  forcing and ozone depletion of a decade of satellite megaconstellation
  missions}. \emph{Earth's Future}, 2026, 14(5): e2025EF007229,
  \doi{10.1029/2025EF007229}.

\bibitem{Schulz2021AnthropogenicInjection}
Schulz L, Glassmeier KH. {On the anthropogenic and natural injection of matter
  into Earth's atmosphere}. \emph{Advances in Space Research}, 2021, 67(3):
  1002--1025, \doi{10.1016/j.asr.2020.10.036}.

\bibitem{Murphy2023ReentryMetals}
Murphy DM, Abou-Ghanem M, Cziczo DJ, Froyd KD, Jacquot J, Lawler MJ, Maloney C,
  Plane JMC, Ross MN, Schill GP, Shen X. {Metals from spacecraft reentry in
  stratospheric aerosol particles}. \emph{Proceedings of the National Academy
  of Sciences}, 2023, 120(43): e2313374120, \doi{10.1073/pnas.2313374120}.

\bibitem{Ferreira2024ReentryOzone}
Ferreira JP, Huang Z, Nomura K, Wang J. {Potential ozone depletion from
  satellite demise during atmospheric reentry in the era of
  mega-constellations}. \emph{Geophysical Research Letters}, 2024, 51(11):
  e2024GL109280, \doi{10.1029/2024GL109280}.

\bibitem{crameri2020misuse}
Crameri F, Shephard GE, Heron PJ. The misuse of colour in science
  communication. \emph{Nature Communications}, 2020, 11: 5444,
  \doi{10.1038/s41467-020-19160-7}.

\end{thebibliography}

\subsection*{Author biography}
\makeatletter\def\@ADBIOhangdepth{1.25in}\makeatother
\begin{biography}[bio_timpe]{Miles Timpe}
received his Ph.D. in Theoretical Astrophysics and Cosmology from the University of Zurich in 2020. From 2025 to 2026, Dr.~Timpe held an Early-Career Fellowship at the Collegium Helveticum, where he led the project ``Under a False Moon: The Celestial Sphere in the Anthropocene''. He is currently a postdoctoral researcher at the Department of Evolutionary Biology and Environmental Studies of the University of Zurich. His research interests include computational astrophysics, dynamical astronomy, constellation design, and sustainable spaceflight. E-mail: miles.timpe@uzh.ch.
\end{biography}

\end{document}